\documentclass[nokeyword]{tlpreport}
\usepackage[utf8]{inputenc}
\usepackage[T1]{fontenc}
\usepackage{tlpstuffthm}
\usepackage{cwdefs}
\usepackage{pgfkeys}
\usepackage{plabels}
\usepackage{amssymb}
\usepackage{amsfonts}
\usepackage{amsmath}
\usepackage{bm}
\usepackage{multirow}
\usepackage{longtable}
\usepackage{booktabs}
\usepackage{bigdelim}
\usepackage{comment}
\usepackage{xspace}
\usepackage{booktabs}
\usepackage{graphicx}
\usepackage{upgreek}
\usepackage{enumitem}
\setlist[enumerate]{leftmargin=*, align=left}
\setlist[itemize]{leftmargin=*, align=left}
\usepackage{rotating}
\usepackage{array}
\usepackage{xcolor}
\usepackage{colortbl}
\usepackage[caption=false]{subfig}
\usepackage{pdfpages}
\usepackage{wrapfig}
\usepackage{float}
\usepackage{placeins} %
\usepackage{fancyvrb}
\usepackage{pgfplots}
\pgfplotsset{compat=1.18}
\usepackage{color}
\usepackage{hyperref}
\hypersetup{
hyperfootnotes=false,
breaklinks=true,
hidelinks,
linktoc=all,
colorlinks=false
}

\newcommand{\PIE}{\textit{PIE}\xspace}

\newcommand{\ProverN}{\textit{Prover9}\xspace}

\newcommand{\CMProver}{\textit{CMProver}\xspace}

\newcolumntype{A}{>{$}l<{$}}
\newcolumntype{B}{>{$}r<{$}}

\newcolumntype{K}{>{\mathrm\bgroup}r<{\egroup}}

\newcolumntype{L}[1]{>{\raggedright\let\newline\\\arraybackslash\hspace{0pt}}p{#1}}
\newcolumntype{C}[1]{>{\centering\let\newline\\\arraybackslash\hspace{0pt}}p{#1}}
\newcolumntype{R}[1]{>{\raggedleft\let\newline\\\arraybackslash\hspace{0pt}}p{#1}}
\newcolumntype{M}[1]{>{\raggedleft\let\newline\\\arraybackslash\hspace{0pt}$}p{#1}<$}
\newcolumntype{X}[1]{>{\raggedright\let\newline\\\arraybackslash\hspace{0pt}$}p{#1}<$}
\newcolumntype{Y}[1]{>{\centering\let\newline\\\arraybackslash\hspace{0pt}$}p{#1}<$}
\newcolumntype{Z}[1]{>{\raggedleft\let\newline\\\arraybackslash\hspace{0pt}$}p{#1}<$}

\newcommand{\h}{^\f{h}}
\renewcommand{\t}{^\f{t}}

\newcommand{\nh}{\f{nh}}

\newcommand{\xval}{\f{val}}
\newcommand{\xdirect}[2]{#1.#2}
\newcommand{\total}{\f{total}}

\newcommand{\HI}{I}
\newcommand{\HJ}{J}
\newcommand{\HK}{K}
\newcommand{\HL}{L}

\newcommand{\CI}{\mathfrak{I}}
\newcommand{\CJ}{\mathfrak{J}}
\newcommand{\CK}{\mathfrak{K}}

\newcommand{\CONS}{\mathit{Cons}}

\newcommand{\voc}{\mathrm{\Sigma}}
\newcommand{\vocht}{\mathrm{\Sigma}^{\f{ht}}}

\newcommand{\VocAll}{\mathrm{\Sigma}}
\newcommand{\VocAllHT}{\mathrm{\Sigma}^{\f{ht}}}

\newcommand{\cl}{\mathsf{cl}}
\newcommand{\lc}{\mathsf{lc}}

\newcommand{\tr}{\mathsf{tr}}
\newcommand{\rt}{\mathsf{rt}}

\newcommand{\entailsone}{\models_1}
\newcommand{\equivone}{\equiv_1}
\newcommand{\entailscons}{\entails_{\f{cons}}}
\newcommand{\equivcons}{\equiv_{\f{cons}}}

\newcommand{\ModelsToNHNNF}{\f{ViaModelsToNHNNF}}

\newcommand{\NHtoHT}{\f{NHtoHT}}
\newcommand{\boldNHtoHT}{\texorpdfstring{\bm{\f{NHtoHT}}}{NHtoHT}}
\newcommand{\NHtoHTD}{\f{NHtoHT\hyph D}}

\newcommand{\xweakest}{weakest HT-NH implicant\xspace}
\newcommand{\xweakests}{weakest HT-NH implicants\xspace}
\newcommand{\Xweakest}{Weakest HT-NH Implicant\xspace}

\newcommand{\Ystrongest}{Strongest NH-HT Implicate\xspace}
\newcommand{\ystrongest}{strongest NH-HT implicate\xspace}
\newcommand{\ystrongests}{strongest NH-HT implicates\xspace}
\newcommand{\ystrongestv}[1]{strongest NH-HT #1-implicate\xspace}
\newcommand{\ystrongestvs}[1]{strongest NH-HT #1-implicates\xspace}

\newcommand{\eref}[1]{\prefGlobalNumber{e:#1}}
\newcommand{\scref}[1]{(\prefGlobalNumber{sc:#1})}
\newcommand{\sdref}[1]{(\prefGlobalNumber{sd:#1})}

\newcommand{\cdirect}[2]{#1 \mods #2}
\newcommand{\cnotdirect}[2]{#1 \not \mods #2}
\newcommand{\modsdef}{\, \mods\hspace{-0.9em}
\raisebox{-0.1ex}[0mm]{$ \stackrel{\raisebox{-0.2ex}{\tiny 
\textnormal{def}}}{\rule{0pt}{0.5em}} $}\;}

\newcommand{\tvtrue}{\mathit{true}}
\newcommand{\tvfalse}{\mathit{false}}

\makeatletter
\newcommand{\leqnomode}{\tagsleft@true\let\veqno\@@leqno}
\newcommand{\reqnomode}{\tagsleft@false\let\veqno\@@eqno}
\makeatother

\newcommand{\qed}{}
\newcommand{\proofhead}[1]{Proof}
\newcommand{\firstsubproof}{\hspace{\parindent}}
\newcommand{\appref}[1]{\ref{#1}}
\newcommand{\citesic}[1]{\cite{#1}}

\newcommand{\Rpagebreak}{\pagebreak}
\newcommand{\RFloatBarrier}{\FloatBarrier}
\newcommand{\Rtoc}{\vspace{-15pt}\tableofcontents\vspace{-20pt}\clearpage}

\newcommand{\Tpagebreak}{}
\newcommand{\TFloatBarrier}{}
\newcommand{\Tenlargethispage}[1]{}
\newcommand{\Tvspace}[1]{}

\begin{document}

\lefttitle{C. Wernhard}

\jnlPage{}{}
\jnlDoiYr{}
\doival{}

\title[Interpolation in HT]{Interpolation in the Logic of Here and
   There\thanks{Funded by the Deutsche Forschungsgemeinschaft (DFG, German
     Research Foundation) -- Project-ID~457292495.}}

\begin{authgrp}
  \author{\gn{Christoph} \sn{Wernhard}}
  \affiliation{University of Potsdam, Germany}
\end{authgrp}

\history{December 2026}
  
\maketitle

\begin{abstract}
The logic of here and there (HT), or Gödel's $G_3$, is a three-valued
superintuitionistic logic that plays a central role in logic programming. We
prove Craig interpolation, right-uniform interpolation and left-uniform
interpolation for HT, with constructive proofs intended as foundation for
practical applications of interpolation in answer set programming. Our
technical framework is three-layered, bridging HT and classical logic with a
three-valued mediator logic, NHNNF. The interpolation theorems then specify
how to construct an interpolant at each layer from one at the layer below,
using classical logic as base where constructions are known and implemented.
The construction of an HT interpolant involves a formula transformation that
semantically strengthens the underlying NHNNF interpolant to an HT formula. We
investigate this in detail. A semantic characterization of NHNNF linked to
that of HT indicates that NHNNF is more than an ad-hoc tool. Semantically, it
generalizes HT. Its natural syntax is a negation normal form with a
straightforward correspondence to classical logic. The mediator logic enables
to address advanced reasoning tasks, such as interpolation, largely within a
three-valued nonclassical framework, while supporting the transfer of results
from classical logic and the use of implemented classical automated reasoning
tools.
\end{abstract}

\setcounter{tocdepth}{2}

\Rtoc

\section{Introduction}
\label{sec-introduction}

The \name{logic of here and there (HT)} is a three-valued superintuitionistic,
or intermediate, logic that plays an important role in logic programming
\citep{pearce:new:96,LifschitzEtAl2001}. Originally due to
\citesic{heyting:1930}, HT is also known as \name{Gödel's $G_3$} and as
\name{Smetanov logic}. The stable model semantics
\citep{gelfond:lifschitz:1988} for answer set programming can be characterized
on the basis of HT \citep{pearce:new:96}: The two-valued stable models
correspond to the \name{equilibrium models} of HT formulas, three-valued
models that satisfy a minimality criterion with respect to all three truth
values but assign only \name{true} or \name{false} to atoms, not the third
``middle'' value.
Among the many characterizations of stable models \citep{lifschitz:13:2010},
this one is distinguished in several respects: it situates logic programming
within the study of nonclassical logics, extends the notion of a stable model
from traditional rule-based programs to complex formulas -- thereby
encompassing common ad-hoc syntactic extensions as abbreviations -- and
provides the foundation for \name{strong equivalence}
\citep{LifschitzEtAl2001}.
Strong equivalence
expresses the relationship between two programs that allows to replace one
with the other within a larger program, while preserving the semantics (set of
stable or equilibrium models) of the larger program. As shown in
\citep{LifschitzEtAl2001}, logic programs are strongly equivalent with respect
to the stable model semantics if and only if -- when programs are read as HT
formulas -- they are equivalent in the three-valued logic HT.

Here we prove interpolation for HT, specifically \name{Craig interpolation},
\name{right-uniform interpolation} and \name{left-uniform interpolation}, with
constructive proofs intended as foundation for practical applications of
interpolation in answer set programming.
In this context, \name{interpolation} means the construction of
\name{interpolants}: formulas that satisfy certain semantic conditions
relative to given formulas, as well as syntactic conditions concerning the
\name{vocabulary} -- which, for a propositional formula, is the set of atoms
occurring in it.
\begin{itemize}
\item A \defname{Craig interpolant} for formulas $A, C$ such that $A$ entails
  $C$ is a formula $B$ such that $A$ entails $B$, $B$ entails $C$, and the
  vocabulary of $B$ is a subset of the common vocabulary of $A$ and $C$.
\end{itemize}
Let $S$ be a vocabulary.
\begin{itemize}
\item A \defname{right-uniform $S$-interpolant} for a formula $A$ is a formula
  $B$ such that $A$ entails $B$, the vocabulary of $B$ is a subset of $S$, and
  for all formulas $C$ such that $A$ entails $C$ and the vocabulary of $C$ is
  a subset of $S$ it holds that $B$ entails $C$.
\item A \defname{left-uniform $S$-interpolant} for a formula $A$ is a formula
  $B$ such that $B$ entails $A$, the vocabulary of $B$ is a subset of $S$, and
  for all formulas $C$ such that $C$ entails $A$ and the vocabulary of $C$ is
  a subset of $S$ it holds that $C$ entails $B$.\footnote{Precise variations
  of the notions of \name{interpolant} for specific logics will be given later
  on. For a general introduction to interpolation on the basis of classical
  propositional logic see \citep{taci:chapter:propositional}.}
\end{itemize}
While in classical logics right- and left-uniform interpolant can be
straightforwardly defined in terms of each other, this is not the case for HT,
making it necessary to treat these two kinds of uniform interpolation
separately.

As overviewed recently \citep{taci}, interpolation is the basis for numerous
applications in knowledge processing, notably: Craig interpolation is applied
to compute loop invariants in program verification
\citep{taci:chapter:verification}; Craig interpolation is used to express Beth
definability for database query rewriting \citep{taci:chapter:queryrewriting};
\name{Conservative extension} and \name{inseparability} for description logic
ontologies can be expressed as right-uniform interpolation and are applied to
ensure desired properties when knowledge bases are extended or combined
\citep{taci:chapter:kr}; right-uniform interpolation extracts reusable modules
from a description logic knowledge base \citep{taci:chapter:kr}; and Craig
interpolation for description logic concepts expresses Beth definability with
applications in concept learning, ontology construction as well as query
rewriting for ontology-mediated query answering \citep{taci:chapter:kr}.
Applications of interpolation in philosophy \citep{taci:chapter:philosophy}
suggest further unexplored uses of interpolation in knowledge representation.

In logic programming, many of the potential applications of interpolation have
yet to be realized. So far, variations of right-uniform interpolation were
extensively studied as \name{forgetting}
\citep{forgetting:delgrande,forgetting:survey}, with emphasis on the involved
non-monotonic reasoning. A special case of forgetting is the elimination of
application-irrelevant auxiliary atoms from answer sets, considered, e.g., in
\citep{forks:2019}. In \citep{gpv:interpolable:2011} various aspects and
applications of Craig interpolation as well as right-uniform interpolation
were investigated for answer set programming, taking HT and also non-monotonic
aspects into account. A concept of \name{synonymy} based on Beth definability
for HT (which can be expressed in terms of Craig interpolation for HT) was
introduced in \citep{pearce:valverde:synonymous:2012}. Beth definability and
Craig interpolation for HT was applied in \citep{hw:2024} to synthesize logic
programs with respect to strong equivalence, adapting the setting of
interpolation-based query rewriting from databases to logic programming.
Left-uniform interpolation, characterized as elimination of universal
second-order quantifiers \citep{soqe:book:2008}, can express forms of
abduction, as elaborated for logic programs in \citep{cw:abduction:2013}.

Existence of Craig interpolants in HT was shown in
\citep{maksimova:superintutionistic:1977,gabbay:maximova:book}.
In \citep[Section 4.1.1]{baaz:veith:fuzzy:1999} a construction of a
right-uniform $S$-interpolant\footnote{In the terminology of
\citep{baaz:veith:fuzzy:1999} a \name{right-uniform interpolant} is called
\name{left uniform interpolant}, i.e., the side indicator is switched and the
hyphen is dropped. We follow here \citep{taci}.} (which, if $S$ is chosen
appropriately, can also serve as Craig interpolant) in HT is presented. The
interpolant is the disjunction over the formulas obtained from the given HT
formula by substituting the atoms not in $S$ in all possible ways with truth
value constants (for \name{true} and \name{false}, as HT has no constant for
the third ``middle'' truth value) and the atoms occurring in the formula that
are not in~$S$.

Apparently, \citep{hw:2024} gave the first characterization of Craig
interpolation in HT that is suitable as basis for practical construction of
Craig interpolants. It utilizes an encoding of logic programs into classical
logic, which is conventionally applied to verify strong equivalence of given
programs with a classical theorem prover. The interpolant construction
proceeds in two stages: First, a \name{preliminary interpolant} is computed, a
classical Craig interpolant for classical encodings of the HT input
formulas.\footnote{For practical Craig interpolation techniques in classical
logic see, e.g., \citep{taci:chapter:automated}.} Second, the preliminary
interpolant is converted with a formula transformation to a possibly stronger
classical formula that is then decoded into the HT interpolant.
In \citep{cw:ht:2026}, this method was adapted to a purely nonclassical
setting, where interpolants are computed on the basis of a variation of Mints'
sequent system for HT \citep{mints}. Now, the preliminary interpolant is a
Craig interpolant in a three-valued logic that generalizes HT, extracted from
a sequent proof with Maehara's method, a common interpolation technique for
sequent systems.\footnote{For a presentation of Maehara's method, see, e.g.,
\citep{troelstra:schwichtenberg:2000}, or \citep{taci:chapter:prooftheory}, or
the brief summary in \citep{cw:ht:2026}.} In the second stage, it is converted
to a -- possibly stronger -- interpolant that is an HT formula.

A deeper investigation of this transition from the first to the second stage
actually forms the technical core of the present contribution. The
strengthening formula transformation from a three-valued generalization of HT
to HT is now called $\NHtoHT$ and its key properties are stated as the
\name{HT-NT Interpolation Theorem}. While these properties were shown in
\citep{hw:2024,cw:ht:2026} with ``proof theoretic'' means, i.e., based on
modifying an assumed proof in some calculus that leads from the first
interpolation input to the preliminary interpolant, we now show them on a
semantic basis. Moreover, as we will see, the transformation does not only
enable Craig interpolation in HT, but also left-uniform interpolation in HT,
and, in a different role, also right-uniform interpolation.

Our technical framework relates three logical layers: the top layer is HT, in
the middle is a three-valued ``mediator logic'' called \name{NHNNF}, and the
base layer is classical logic. The interpolation theorems specify how to
construct an interpolant at each layer from one at the layer below, using
classical logic as base where constructions are known and implemented. The
construction of an HT interpolant involves the mentioned $\NHtoHT$
transformation, which semantically strengthens the underlying NHNNF
interpolant to an HT formula.

The mediator logic NHNNF is semantically a generalization of HT by an
additional logic operator $\nh(A)$, which cannot be formulated in HT, and
expresses that $A$ is \name{not} true in the \name{here} world. Since
implication in HT can be expressed in terms of $\nh$, conjunction, disjunction
and negation, we can restrict formulas with the $\nh$ operator to negation
normal form with literals $p$, $\lnot p$, $\lnot \lnot p$ and $\nh(p)$, for
atoms $p$. This explains the name \name{NHNNF} for the mediator logic. NHNNF
formulas can be straightforwardly encoded to and decoded from classical
formulas over a duplicated vocabulary, for the \name{here} and the
\name{there} world, with equivalence on the classical side corresponding to a
weakened notion of equivalence on the NHNNF side that only compares with
respect to interpretations for which the formulas have value \name{true}, not
distinguishing between interpretations for which the value is \name{false} or
is the middle value. HT formulas are actually equivalent if and only if they
are equivalent in this weaker sense.

NHNNF as mediator logic enables to address advanced reasoning tasks, such as
interpolation, largely within a three-valued nonclassical framework, in the
spirit of modeling logic programming on the basis of nonclassical logics
\citep{pearce:new:96}. Nevertheless, the classical encoding, which is simple
since the ``real work'' is done within the mediator logic, is available to
transfer results and techniques from classical logic, and utilize implemented
classical automated reasoning tools. This includes formula simplifications,
normal forms, Craig interpolation, and, for uniform interpolation,
second-order quantifier elimination \citep{soqe:book:2008}. For logic programs
with first-order variables, this also concerns the transfer of syntactic
criteria that ensure notions of safety or the related domain-independence,
decidability, and successful second-order quantifier elimination.

Abstracting from classical encodings with the mediator logic \name{NHNNF} is
expected to be generally useful for meta-level investigations of logic
programming and also for specifying and implementing advanced reasoning tasks
other than interpolation. \name{NHNNF} is not just an ad-hoc syntactically
defined logic, but, as we will see, also has a purely semantic
characterization related to that of HT \citep{aguado:denotational:2015}: The
set of models of an NHNNF formula is characterized by a certain semantic
closure property that is strictly weaker than the semantic closure property
characterizing the models of an HT formula.

\paragraph{Structure of the Paper.}
Section~\ref{sec-ht-nhnnf} establishes our syntactic and semantic framework
for three-valued logics, generalizing HT and introducing the NHNNF formula
class, its semantic characterization, and clausal forms as practically
relevant special cases. Section~\ref{sec-nhtoht} presents and analyzes the
$\NHtoHT$ formula transformation, the primary mechanism for constructing HT
interpolants from NHNNF interpolants. Its properties are formalized by the
\name{HT-NT Interpolation Theorem}. In Section~\ref{sec-classically} our
three-valued framework is extended to encompass classical propositional logic,
with mappings between classical formulas over a duplicated vocabulary and
NHNNF formulas. In Section~\ref{sec-interpol}, we use these tools to construct
Craig, right-uniform, and left-uniform interpolants for HT in a layered
fashion: we begin with definitions for classical logic, construct interpolants
in NHNNF, and finally construct interpolants in HT. This section includes
discussions of prototypical applications and examples highlighting
construction subtleties. Section~\ref{sec-conclusion} concludes by discussing
potential generalizations and variations, as well as related work. Technical
results are stated as formal propositions, with the main results distinguished
as theorems. Detailed proofs are given whenever arguments are nontrivial.
\ref{app-nhtoht-d} contains a supplementary discussion of a further formula
transformation in the three-valued framework.

\section{HT and NHNNF}
\label{sec-ht-nhnnf}

We basically work with a three-valued non-classical logic that generalizes HT.
In Section~\ref{sec-classically}, we will add classical propositional logic
with mappings between the classical and the three-valued settings. If we speak
of just \name{atom}, \name{formula} or \name{interpretation}, we refer to the
three-valued setting. We name their classical counterparts \name{classical
  atom}, \name{classical formula} and \name{classical interpretation}, and
also distinguish both settings by using distinct symbols or fonts.
In this section, we establish the three-valued setting. A particular feature
are \name{NHNNF} formulas, which semantically generalize HT formulas. By
refining the semantic characterization of HT from
\citep{aguado:denotational:2015}, NHNNF formulas can be characterized
semantically (Theorem~\ref{thm-semnhnnf-iff-downclosed}), by a strictly weaker
closure condition on the set of models than that for HT. For HT it is
well-known that two notions of entailment are equivalent: \name{preservation
  of the designated value} and \name{comparative entailment} (see, e.g.,
\citep{bendova:2005}). Both notions are already equivalent under the weaker
precondition that an HT formula entails an \emph{NHNNF} formula
(Theorem~\ref{thm-deduction-total-down}).

Normal forms such as negation normal form (NNF), conjunctive normal form
(CNF), and disjunctive normal form (DNF) are very important in automated
reasoning, among other things because they allow to simplify formulas in
particular ways such as, for CNF, by elimination of tautological and subsumed
clauses. The syntactic shape of NHNNF formulas is a negation normal form, with
analogues to CNF and DNF as special cases. We conclude the section with
discussing these.

\subsection{Preliminaries: Generalizing HT}
\label{sec-prelim}

We indicate \defname{formulas} of nonclassical three-valued logics with the
letters $A,B,C$. In statements of definitions, theorems and propositions, we
use such type-indicating symbols with the convention that they are to be
considered under type-relativized universal quantification. That is, we
implicitly assume that statements are prefixed with quantifications such as
\name{``for all formulas $A$ it holds that''}, without writing them. Truth
values are $0$ (\name{false}), $1$ (\name{true}), and $0.5$ (\name{not
  false}). We assume a set $\VocAll$ of all propositional atoms.
\name{Formulas} are defined by the grammar,
\[A,B ::= p \mid \false \mid \true \mid \lnot
  A \mid \nh(A) \mid (A \lor B) \mid (A \land B) \mid (A \imp B),\] where $p$
  ranges over $\VocAll$. Logic operators are the well-known
  $\false,\true,\lnot,\lor,\land,\imp$ along with the unary operator $\nh$
  (``\name{not here}''). In addition, we write $A \equi B$ as shorthand for
  $(A \imp B) \land (B \imp A)$. The semantics of the logic operators is
  specified with the truth tables in Table~\ref{table-truth-tables}. For the
  well-known operators it is the same as in HT. Intuitively, $\nh(A)$ is true
  (i.e., $1$) if and only if $A$ is false in the \name{here} world,
  independently of its value in the \name{there} world, and false (i.e., $0$)
  otherwise.
\begin{table}
\caption{Truth tables for the considered logic operators. They extend the
  valuations for HT by the specification of $\nh(A)$.}
\label{table-truth-tables}
\centering
  \[\begin{array}[t]{c@{\hspace{1em}}c}
       \false & \true\\\midrule
       0    &  1
     \end{array}
     \hspace{2em}
     \begin{array}[t]{c|@{\hspace{1em}}c@{\hspace{1em}}c}
       A & \lnot A & \nh(A)\\\midrule
       0     & 1   &  1\\
       0.5    & 0   &  1\\
       1     & 0   &  0\\
     \end{array}
     \hspace{2em}
\begin{array}[t]{cc|@{\hspace{1em}}c@{\hspace{1em}}c@{\hspace{1em}}c}
  A & B  & A \lor B & A \land B & A \imp B\\\midrule
  0 & 0  &   0      &  0        & 1\\
  0 & 0.5 &   0.5     &  0        & 1\\
  0 & 1  &   1      &  0        & 1\\
  0.5 & 0 &   0.5     &  0        & 0\\
  0.5 & 0.5 &  0.5     & 0.5        & 1\\
  0.5 & 1 &   1      & 0.5        & 1\\
  1 & 0  &   1      &  0        & 0\\
  1 & 0.5 &   1      & 0.5        & 0.5\\
  1 & 1  &   1      &  1        & 1
\end{array}\]
\end{table}

An \defname{interpretation} is a function from $\VocAll$ into the set
$\{0,0.5,1\}$ of truth values. We indicate \defname{interpretations} with the
letters $\HI, \HJ, \HK$. We write the value of interpretation $\HI$ for atom
$p$ as $\xdirect{\HI}{p}$. The truth value of a formula $A$ under an
interpretation $\HI$, written $\xval(\HI, A)$, extends that assignment
according to the truth tables in Table~\ref{table-truth-tables}.

Another common way to represent these three-valued interpretations makes the
view as truth in two worlds, \name{here} and \name{there}, explicit: An
interpretation is a pair $\la H, T\ra$ of sets of atoms such that $H \subseteq
T$. Atoms in $H$ are those that are true in the \name{here} world, atoms in
$T$ are those that are true in the \name{there} world. The value of an atom is
1 if it is in $H$ (and, since $H \subseteq T$, also in $T$), it its 0 if it is
not in $T$ (and, since $H \subseteq T$, also not in $H$), and, otherwise, that
is, if it is in $T$ but not in $H$, it is 0.5.

We define a notion of validity, and two notions of entailment together with
respective notions of equivalence.

\begin{defn}[Notions of Validity, Entailment and Equivalence]
  \label{def-entailment}
  
  \subdef{def-valid-ab} $\valid A$ \txtiffdef for all $\HI$ it holds that
  $\xval(\HI, A) = 1$.
  
  \subdef{def-entails-ab}
  $A \entails B$ \txtiffdef for all $\HI$ it holds that $\xval(\HI, A) \leq
  \xval(\HI, B)$.

  \subdef{def-equiv-ab}
  $A \equiv B$ \txtiffdef for all $\HI$ it holds that $\xval(\HI, A) =
  \xval(\HI, B)$.

  \subdef{def-entails-one-ab}
  $A \entailsone B$ \txtiffdef for all $\HI$ such that $\xval(\HI, A) = 1$
  it holds that $\xval(\HI, B) = 1$.

  \subdef{def-equiv-one-ab} $A \equivone B$ \txtiffdef for all $\HI$ it holds that
  $\xval(\HI, A) = 1$ if and only if $\xval(\HI, B) = 1$.

\end{defn}

We express that $\valid A$ holds also as $A$ \defname{is valid}. We refer to
$\entails_1$ as \defname{1-entailment}, and to $\equiv_1$ as
\defname{1-equivalence}. Our basic notion of entailment is \name{comparative}
or \name{order-based}, while 1-entailment is based on \name{preservation of
  the designated value}. We note the following consequences of 
our definitions.

\begin{prop}
  \subprop{prop-entails-imp}
  $A \entails B$ iff $\valid A \imp B$.

  \subprop{prop-equiv-entails}
  $A \equiv B$ iff ($A \entails B$ and $B \entails A$).

  \subprop{prop-equivone-entailsone}
  $A \equivone B$ iff ($A \entailsone B$ and $B \entailsone A$).

  \subprop{prop-entails-entailsone}
  If $A \entails B$ then $A \entailsone B$.

  \subprop{prop-equiv-equivone}  
  If $A \equiv B$ then $A \equivone B$.
\end{prop}

\begin{proof}
  Easy to see from the respective definitions in Def.~\ref{def-entailment}
  and, for~Prop.~\ref{prop-entails-imp}, the truth table for implication
  (Tab.~\ref{table-truth-tables}).
\end{proof}

The $\nh$ operator respects congruence only with respect to 1-entailment,
differently from the other operators specified in
Table~\ref{table-truth-tables}.
\begin{prop}
  \subprop{prop-nh-noncong}
  $A \equi B\; \not\entails\; \nh(A) \equi \nh(B)$.
  
  \subprop{prop-nh-congone}  
  $A \equi B\; \entailsone\; \nh(A) \equi \nh(B)$.
\end{prop}

\begin{proof}
  \firstsubproof
  (\ref{prop-nh-noncong})
  Let $A = \fp$ and let $B = \fq$. Assume $\xdirect{\HI}{\fp} = 0.5$ and
  $\xdirect{\HI}{\fq} = 1$. Then $\val(I, (\fp \equi \fq)) = 0.5$,
  but $\val(I, (\nh(\fp) \equi \nh(\fq))) = 0$.

  \smallskip
  (\ref{prop-nh-congone})
  Easy to see.
\end{proof}

Table~\ref{tab-equivalences} shows a collection of equivalences between
formulas. References to subsets of these will be made later in the text in
different contexts.

\begin{table}[p]
  \caption{Equivalences between formulas.}
  \label{tab-equivalences}
\prlpReset{e}{EQ~}  
\[
\begin{array}{@{\hspace{2em}}r@{\hspace{1em}}c@{\hspace{1em}}l@{\hspace{1em}}K}
 A \imp (B \imp C) & \equiv & A \land B \imp C. & \prlp{eix1}\\
 A \imp (B \lor C) & \equiv & (A \imp B) \lor (A \imp C). & \prlp{eix2}\\
 A \imp (B \land C) & \equiv & (A \imp B) \land (A \imp C). & \prlp{eix3}\\
 A \imp \lnot B & \equiv & \lnot A \lor \lnot B. & \prlp{eix4}\\
 A \imp \false & \equiv & \lnot A. & \prlp{eix5}\\
 A \imp \true & \equiv & \true. & \prlp{eix6}\\[2ex]

 (A \imp B) \imp C & \equiv & (\lnot A \imp C) \land (A \lor \lnot B \lor C) \land (B \imp C). & \prlp{exi1}\\
 (A \lor B) \imp C & \equiv & (A \imp C) \land (B \imp C). & \prlp{exi2}\\
 (A \land B) \imp C & \equiv & (A \imp C) \lor (B \imp C). & \prlp{exi3}\\
 \lnot A \imp B & \equiv & \lnot \lnot A \lor B. & \prlp{exi4}\\
 \false \imp A & \equiv & \true. & \prlp{exi5}\\
 \true \imp A & \equiv & A. & \prlp{exi6}\\[2ex]

 \lnot (A \imp B) & \equiv & \lnot \lnot A \land \lnot B. & \prlp{en1}\\
 \lnot (A \lor B) & \equiv & \lnot A \land \lnot B. & \prlp{en2}\\
 \lnot (A \land B) & \equiv & \lnot A \lor \lnot B. & \prlp{en3}\\
 \lnot \lnot \lnot A & \equiv & \lnot A. & \prlp{en4}\\
 \lnot \false & \equiv & \true. & \prlp{en5}\\
 \lnot \true & \equiv & \false. & \prlp{en6}\\[2ex]

 A \lor (B \land C) & \equiv & (A \lor B) \land (A \lor C). & \prlp{edistcnf}\\
 A \land (B \lor C) & \equiv & (A \land B) \lor (A \land C). & \prlp{edistdnf}\\[2ex]

 A \lor \false & \equiv & A. & \prlp{eoa1}\\
 A \lor \true & \equiv & \true. & \prlp{eoa2}\\
 A \land \false & \equiv & \false. & \prlp{eoa3}\\
 A \land \true & \equiv & A. & \prlp{eoa4}\\[2ex]

 A \imp B & \equiv & (\nh(A) \lor B) \land (\lnot A \lor \lnot \lnot B). & \prlp{eimpc}\\
 A \imp B & \equiv & \lnot A \lor B \lor (\nh(A) \land \lnot \lnot B). & \prlp{eimpd}\\[2ex]

 \nh(A \lor B) & \equiv & \nh(A) \land \nh(B). & \prlp{enh1}\\
 \nh(A \land B) & \equiv & \nh(A) \lor \nh(B). & \prlp{enh2}\\
 \nh(\lnot A) & \equiv & \lnot \lnot A. & \prlp{enh3}\\
 \nh(\false) & \equiv & \true. & \prlp{enh4}\\
 \nh(\true) & \equiv & \false. & \prlp{enh5}\\[2ex]

 A \lor \lnot \lnot A & \equiv & \lnot \lnot A. & \prlp{esc1}\\
 A \lor \nh(A) & \equiv & \true. & \prlp{esc2}\\
 \lnot A \lor \lnot \lnot A & \equiv & \true. & \prlp{esc3}\\
 \lnot A \lor \nh(A) & \equiv & \nh(A). & \prlp{esc4}\\
 \lnot \lnot A \lor \nh(A) & \equiv & \true. & \prlp{esc5}\\[2ex]

 A \land \lnot A & \equiv & \false. & \prlp{esd1}\\
 A \land \lnot \lnot A & \equiv & A. & \prlp{esd2}\\
 \lnot A \land \lnot \lnot A & \equiv & \false. & \prlp{esd3}\\
 \lnot A \land \nh(A) & \equiv & \lnot A. & \prlp{esd4}\\
\end{array}
\]

\end{table}

We define $\voc(A)$ to denote the set of atoms occurring in $A$. We use the
letter $S$ to indicate a set of atoms. We note the following observation about
the ``middle'' truth value 0.5.

\begin{prop}
  \label{prop-i-nf}
  If $\val(I, A) = 0.5$, then there must exists a $p \in \voc(A)$
  such that $\xdirect{I}{p} = 0.5$.
\end{prop}

\begin{proof}
  Easy to see from the truth tables in Table~\ref{table-truth-tables}.
\end{proof}

\RFloatBarrier

HT and NHNNF are formula classes, defined as follows.

\begin{defn}[HT Formula, NHNNF Formula]
  \subdef{def-ht} HT formula: \[A,B ::= p \mid \false \mid \true \mid \lnot A \mid (A
  \lor B) \mid (A \land B) \mid (A \imp B),\]
  where $p$ ranges over $\VocAll$.

  \subdef{def-nhnnf} NHNNF formula: \[A,B ::= p\mid \lnot p\mid \lnot\lnot p\mid \nh(p)
  \mid \false \mid \true \mid (A \lor B)\mid (A \land B),\]
  where $p$ ranges over $\VocAll$.
\end{defn}

We express that $A$ is an HT formula briefly as \defname{$A$ is HT}, and do
this analogously also for other formula classes. The following notions provide
``semantic'' versions of HT and NHNNF, specified in terms of equivalence to a
formula in the respective syntactic class.

\begin{defn}[SEMHT Formula, SEMNHNNF Formula]
  \subdef{def-semht} $A$ is SEMHT \txtiffdef there exists an HT $B$ such that $\voc(B)
  \subseteq \voc(A)$ and $B \equiv A$.

  \subdef{def-semnhnnf} $A$ is SEMNHNNF \txtiffdef there exists an NHNNF $B$ such that
  $\voc(B) \subseteq \voc(A)$ and $B \equiv A$.
\end{defn}

\TFloatBarrier

The following proposition states that SEMHT specializes SEMNHNNF.
Proposition~\ref{prop-ht-semnhnnf} provides a syntactic perspective: its proof
shows how an HT formula can be converted to an equivalent NHNNF in the same
vocabulary.

\begin{prop}
  \label{prop-xht-semnhnnf}
  \subprop{prop-ht-semnhnnf}
  If $A$ is HT, then $A$ is SEMNHNNF.

  \subprop{prop-semht-semnhnnf}
  If $A$ is SEMHT, then $A$ is SEMNHNNF.
\end{prop}

\begin{proof}[\proofhead{prop-xht-semnhnnf}]
  \firstsubproof (\ref{prop-ht-semnhnnf}) Rewrite $A$ to an equivalent NHNNF
  with equivalences~\eref{eix1}--\eref{eix6}, \eref{exi1}--\eref{exi6},
  \eref{en1}--\eref{en6}, and either \eref{eimpc} or \eref{eimpd}. By applying
  \eref{exi1}--\eref{exi6} before \eref{eimpc} (or \eref{eimpd}), it suffices
  to apply \eref{eimpc} (or \eref{eimpd}) only on instances where $A$ is an
  atom, so that formulas $\nh(A)$ where $A$ is not an atom never occur during
  the rewriting.\qed

  \smallskip
  (\ref{prop-semht-semnhnnf}) Follows from Prop.~\ref{prop-ht-semnhnnf}.
  
  \qed
\end{proof}

\subsection{Characterizing NHNNF Semantically}
\label{sec-sem-nhnnf}

Following \citep{aguado:denotational:2015}, we define an ordering relation on
interpretations.
\begin{defn}[$\leq$ for Interpretations]
$\HI \leq \HJ$ \txtiffdef for all $p \in \VocAll$ it holds that $\xval(\HI,p)
  \leq \xval(\HJ,p)$, and if $\xval(\HI,p) = 0$, then $\xval(\HJ, p) = 0$.
\end{defn}
Intuitively, $\HI \leq \HJ$ \txtiffdef $\HJ$ can be obtained from $\HI$ by switching
some 0.5's into 1's.
On the basis of $\leq$, we can now define the property that characterizes
NHNNF formulas semantically, as we will see with
Theorem~\ref{thm-semnhnnf-iff-downclosed} below.

\Rpagebreak

\begin{defn}[Down-Closed Formula]
  \label{def-down-closed}
  $A$ is \defname{down-closed} \txtiffdef for all $\HI, \HJ$ such that $\xval(\HI, A)
  \geq 0.5$ and $\HJ \leq \HI$ it holds that $\xval(\HJ, A) \geq 0.5$.
\end{defn}

The following proposition shows that if a formula is SEMNHNNF, then is
down-closed, that is, one direction of the characterization claim made in
Theorem~\ref{thm-semnhnnf-iff-downclosed} below.
\begin{prop}
  \label{prop-downclosed-nh}
  If $A$ is SEMNHNNF, then $A$ is down-closed.
\end{prop}

\begin{proof}[\proofhead{\ref{prop-downclosed-nh}}]
  By induction on the structure of NHNNF $A$.

  \paragraph{Base Cases for Literals.} Assume $A$ is a literal.
  The following table shows for each possible form of $A$ and $I, J$ such
  $\xval(\HI, A) \geq 0.5$ and $\HJ \leq \HI$ the value $\xval(\HJ, A)$, which
  is indeed greater than or equal to 0.5 in all cases.
  
\[
\begin{array}{c@{\hspace{0.5em}}c@{\hspace{0.5em}}c@{\hspace{0.5em}}c@{\hspace{0.5em}}c}
  A  & \xval(\HI, A) & \xdirect{\HI}{p} & \xdirect{\HJ}{p} & \xval(\HJ, A)\\\toprule
p                & 0.5 & 0.5 & 0.5 & 0.5\\
p                & 1   & 1   & 0.5 & 0.5\\
p                & 1   & 1   &   1 & 1\\
\lnot p          & 1   & 0   &   0 & 1\\
\lnot \lnot p    & 1   & 0.5 & 0.5 & 1\\
\lnot \lnot p    & 1   & 1   & 0.5 & 1\\
\lnot \lnot p    & 1   & 1   &   1 & 1\\
\nh(p)           & 1   & 0   &   0 & 1\\
\nh(p)           & 1   & 0.5 & 0.5 & 1
\end{array}
\]

\paragraph{Base Cases for Truth Value Constants.} 
Follows since for all $I$ it holds that $\xval(I, \false) = 0$ and $\xval(I,
\true) = 1$.

\paragraph{Induction Step for Conjunction.}
 Assume $A$ is a conjunction $B \land C$. The induction hypothesis is
 \begin{enumerate}
 \item  For all $\HK,\HL$: $\text{if } \xval(\HK, B) \geq 0.5 \text{ and } \HL \leq \HK, \text{then }\xval(\HL, B) \geq 0.5$.
 \item  For all $\HK,\HL$: $\text{if } \xval(\HK, C) \geq 0.5 \text{ and } \HL \leq \HK, \text{then }\xval(\HL, C) \geq 0.5$.
 \end{enumerate}
 The induction step can then be derived as follows.

 \smallskip
 \prlReset{prdcnh}%

 \noindent
 \begin{tabular}{rL{17em}l}
   \prl{1} & $\xval(\HI, (B \land C)) \geq 0.5$. & assumption\\
   \prl{2} & $\HJ \leq \HI$. & assumption\\
   \prl{3} & $\xval(\HI, B) \geq 0.5$ and $\xval(\HI, C) \geq 0.5$. & by \pref{1} and Table~\ref{table-truth-tables}\\
   \prl{4} & $\xval(\HJ, B) \geq 0.5$ and $\xval(\HJ, C) \geq 0.5$. & by \pref{3},
   \pref{2} and the induction hypothesis\\
   \prl{5} & $\xval(\HJ, (B \land C)) \geq 0.5$. & by \pref{4} and Table~\ref{table-truth-tables}\\
 \end{tabular}

\paragraph{Induction Step for Disjunction.} Analogous to the induction step for conjunction.
\qed
\end{proof}

\Rpagebreak

We now turn to the converse direction of characterization claim made in
Theorem~\ref{thm-semnhnnf-iff-downclosed} below: if a formula is down-closed,
then it is SEMNHNNF. To this end, we define the construction of an NHNNF
formula for a given formula $A$ on the basis of the $\voc(A)$-restrictions of
all interpretations whose value for $A$ is 0.5 or 1.

\begin{defn}[$\ModelsToNHNNF$ Formula Transformation]
  \label{def-via-models-to_nhnnf}
  For formulas $A$ define
  \[\ModelsToNHNNF(A) \eqdef \bigvee_{\HI \text{ s.th. } \xval(\HI,A) =
    1} \hspace{-2em} D_\HI \hspace{1em} \lor
  \bigvee_{\HI \text{ s.th. } \xval(\HI,A) = 0.5} \hspace{-2em} E_\HI,\] where $D_\HI,
  E_\HI$ are defined as follows. For $i \in \{0, 0.5, 1\}$, let $P_i \eqdef
  \{p \mid p \in \voc(A), \xdirect{\HI}{p} = i\}$.
  \[
  \begin{array}{rcl}
  D_\HI & \eqdef &
  \displaystyle\bigwedge_{p \in P_0} \lnot p \land \bigwedge_{p \in P_1} p \land
  \bigwedge_{p \in P_{0.5}} (\lnot \lnot p \land \nh(p)).\\[5ex]
  E_\HI & \eqdef &
  \displaystyle\bigwedge_{p \in P_0} \lnot p \land \bigwedge_{p \in P_1} p \land
  \bigwedge_{p \in P_{0.5}} (p \land \nh(p)).
  \end{array}\]
\end{defn}

\medskip

\Tpagebreak
The key property of the $\ModelsToNHNNF$ construction is a fixpoint property
for down-closed formulas:
\begin{prop}
  \label{prop-downclosed-to-nhnnf}
  If $A$ is down-closed, then $\ModelsToNHNNF(A) \equiv A$.
\end{prop}
\begin{proof}[\proofhead{\ref{prop-downclosed-to-nhnnf}}]
  We assume w.l.o.g. that $\VocAll = \voc(A)$. The proposition follows from the
  following three statements, which hold for all interpretations $I$.
  
  \begin{itemize}
    \item $\xval(\HI, D_\HI) = 1$. This follows since for all $p \in P_0$:
      $\xval(\HI, D_\HI) = \xval(\HI, \lnot p) = 1$; for all $p \in P_1$:
      $\xval(\HI, D_\HI) = \xval(\HI, p) = 1$; and for all $p \in P_{0.5}$:
      $\xval(\HI, D_\HI) = \xval(\HI, (\lnot \lnot p \land \nh(p)) = 1$.

    \item If $\xval(\HI, A) = 0.5$, then $\xval(\HI, E_\HI) = 0.5$. This can
      be shown as follows. By Prop.~\ref{prop-downclosed-to-nhnnf}, if
      $\xval(\HI, A) = 0.5$, then $P_{0.5} \neq \emptyset$. The statement then
      follows since for all $p \in P_0$: $\xval(\HI, D_\HI) = \xval(\HI, \lnot
      p) = 1$; for all $p \in P_1$: $\xval(\HI, D_\HI) = \xval(\HI, p) = 1$;
      and for all $p \in P_{0.5}$: $\xval(\HI, D_\HI) = \xval(\HI, (p \land
      \nh(p)) = 0.5$.

    \item For all $\HJ$ such that $\xval(\HJ, D_\HI) \geq 0.5$ or $\xval(\HJ,
      D_\HI) \geq 0.5$ it holds that $\HJ \leq \HI$. This can be shown as
      follows. Let $\HJ$ be such that $\xval(\HJ, D_\HI) \geq 0.5$ or
      $\xval(\HJ, E_\HI) \geq 0.5$. Let $p \in \VocAll$. In the case $p \in
      P_0$ it holds that $\xval(\HJ, \lnot p) \geq 0.5$, thus
      $\xdirect{\HJ}{p} = 0 = \xdirect{\HJ}{p}$. In the case $p \in P_1$ it
      holds that $\xval(\HJ, p) \geq 0.5$, thus $\xdirect{\HJ}{p} \leq 1 =
      \xdirect{\HI}{p}$. In the remaining case $p \in P_{0.5}$ it holds that
      $\xval(\HJ, \lnot \lnot p \land \nh(p)) \geq 0.5$ (for assumption
      $\xval(\HJ, D_\HI) \geq 0.5$), or $\xval(\HJ, p \land \nh(p)) \geq 0.5$
      (for assumption $\xval(\HJ, E_\HI) \geq 0.5$). In both subcases, this
      implies $\xdirect{\HJ}{p} = 0.5 = \xdirect{\HI}{p}$. \qed
  \end{itemize}
\end{proof}

We can now combine the two directions about the semantic characterization of
NHNNF to our characterization theorem.

\begin{thm}[Semantic Characterization of NHNNF]
  \label{thm-semnhnnf-iff-downclosed}
  $A$ is SEMNHNNF iff $A$ is down-closed.
\end{thm}

\begin{proof}[\proofhead{\ref{thm-semnhnnf-iff-downclosed}}]
  Left-to-right is stated as Prop.~\ref{prop-downclosed-nh}. Right-to-left
  follows since by Prop.~\ref{prop-downclosed-to-nhnnf} $\ModelsToNHNNF(A)$ is
  NHNNF and by the definition of $\ModelsToNHNNF$
  (Def.~\ref{def-via-models-to_nhnnf}) $\voc(\ModelsToNHNNF(A)) \subseteq
  \voc(A)$. \qed
\end{proof}

We conclude this subsection with some examples.

\begin{examp}[The Down-Closed Property]
  \label{examp-down}

  In the following examples, each table row represents an interpretation. The
  final cell gives the value of a formula under the interpretation specified
  by the preceding cells. The tables display exactly those interpretations for
  which the formula's truth value is greater than~$0$. Rows are ordered so
  that if $\HI < \HJ$, then $\HI$ is below~$\HJ$.

  \smallskip
  \subexamp{examp-down-imp} Formula $\fp \imp \fq$ is syntactically HT. The
  down-closed property is evident from the table of interpretations. Hence, by
  Theorem~\ref{thm-semnhnnf-iff-downclosed}, the formula is SEMNHNNF.
  \vspace{-3ex}
\[
\begin{array}{r@{\hspace{1em}}cc@{\hspace{1em}}c}\\
  & \fp & \fq & \fp \imp \fq\\\midrule
1. & 1 & 1 & 1\\
2. & 1 & 0.5 & 0.5\\
3. & 0.5 & 1 & 1\\
4. & 0.5 & 0.5 & 1\\
5. & 0 & 1 & 1\\
6. & 0 & 0.5 & 1\\
7. & 0 & 0 & 1\\
\end{array}
\]

\smallskip
\subexamp{examp-down-nh} The down-closed property is evident from the table of
interpretations:
\vspace{-3ex}
\[
\begin{array}{r@{\hspace{1em}}c@{\hspace{1em}}c}\\
   & \fp & \nh(\fp)\\\midrule
1. & 0.5 & 1\\
2. & 0 & 1
\end{array}
\]

\smallskip
\subexamp{examp-down-p-nh} The down-closed property is evident from the table
of interpretations:
\vspace{-3ex}
\[
\begin{array}{r@{\hspace{1em}}c@{\hspace{1em}}c}\\
   & \fp & \fp \land \nh(\fp)\\\midrule  
1. & 0.5 & 0.5
\end{array}
\]

\smallskip
\subexamp{examp-down-np-nh} The down-closed property is evident from the table
of interpretations:
\vspace{-3ex}
\[
\begin{array}{r@{\hspace{1em}}c@{\hspace{1em}}c}\\
   & \fp & \lnot \lnot \fp \land \nh(\fp)\\\midrule
1. & 0.5 & 1
\end{array}
\]

\smallskip

\subexamp{examp-down-05-1} Let $A = (\lnot \fp\land\fq\land\fr\land \nh(\fr))
\lor (\lnot \fp\land\lnot \lnot \fq\land\nh(\fq)\land\lnot \lnot
\fr\land\nh(\fr))$. The down-closed property is evident from the table of
interpretations. Interpretation (2.) where $A$ has value 1 is $<$ than
interpretation (1.) where $A$ has value 0.5.
\vspace{-3ex}
\[
\begin{array}{r@{\hspace{1em}}ccc@{\hspace{1em}}c}\\
  & \fp & \fq & \fr & A\\\midrule
1. &  0 & 1 & 0.5 & 0.5\\
2. & 0 & 0.5 & 0.5 & 1\\
\end{array}
\]

\smallskip
\Rpagebreak

\subexamp{examp-down-notnh} Formula $\lnot \nh(\fp)$ is not down-closed, as
evident from the table of interpretations. Hence, by
Theorem~\ref{thm-semnhnnf-iff-downclosed}, it is not SEMNHNNF.
\vspace{-3ex}
\[
\begin{array}{r@{\hspace{1em}}c@{\hspace{1em}}c}\\
   & \fp & \lnot \nh(\fp)\\\midrule
1. & 1 & 1
\end{array}
\]
\end{examp}

\subsection{Characterizing HT Semantically}
\label{sec-sem-ht}

Following \citep{aguado:denotational:2015}, we define:
\begin{defn}[$\total$ Function on Interpretations]
  Define $\total(I)$ as the $J$ such that if $I.p = 0.5$, then $J.p = 1$,
  else $J.p = I.p$.
\end{defn}
Intuitively, $\total(I)$ is $I$ after replacing all 0.5's with
1's.\footnote{In \citep{aguado:denotational:2015} the letter $v$ is used for
three-valued interpretations, and $\total(v)$ is written as~$v_t$.} We note
some straightforward relationships between $\leq$ and $\total$ that will be
useful as lemmas.

\begin{prop}
  \subprop{prop-topping-leq}
  $\HI \leq \total(\HI)$.

  \subprop{prop-topping-same}
  If $\HI \leq \HJ$, then $\total(\HI) = \total(\HJ)$.
\end{prop}

\begin{proof}
  Easy to see from the respective definitions.
\end{proof}

\begin{prop}
  \label{prop-fromtotal-ht}
  If $A$ is SEMHT, then for all $\HI$ such that $\xval(\total(\HI), A) = 1$
  it holds that $\xval(\HI, A) \geq 0.5$.
\end{prop}

\begin{proof}[\proofhead{\ref{prop-fromtotal-ht}}]
  This proposition is \citep[Theorem~1 (ii),
    right-to-left]{aguado:denotational:2015}. \qed
\end{proof}

We continue to follow \citep{aguado:denotational:2015} and define:
\begin{defn}[Total-Closed Formula]  
  \label{def-total-closed}
   $A$ is \defname{total-closed} \txtiffdef for all $\HI$ such that $\xval(\HI, A) \geq
  0.5$ it holds that $\xval(\total(\HI), A) = 1$.
\end{defn}

\begin{examp}[The Total-Closed Property]
  Consider Example~\ref{examp-down} again, where the displayed interpretations
  also allow to check for the \name{total-closed} property: Only
  \ref{examp-down-imp} and~\ref{examp-down-notnh} are total-closed. Although
  total-closed, example~\ref{examp-down-notnh} is not down-closed.
\end{examp}

The following proposition relates the total-closed and the down-closed properties.

\begin{prop}
  \label{prop-down-equi}
  If $A$ is total-closed, then the following statements are equivalent.
  \begin{enumerate}
  \item $A$ is down-closed.
  \item If $\xval(\total(\HI), A) = 1$, then $\xval(\HI, A) \geq 0.5$.
  \end{enumerate}
\end{prop}

\begin{proof}[\proofhead{\ref{prop-down-equi}}]
  Left-to-right: Assume $A$ is down-closed and $\xval(\total(\HI), A) = 1$. By
  Prop.~\ref{prop-topping-leq} it holds that $\HI \leq \total(\HI)$. With the
  definition of \name{down-closed} (Def.~\ref{def-down-closed}) it follows
  that $\xval(\HI, A) \geq 0.5$. The left-to-right direction of the
  proposition is independent of the precondition that $A$ is total-closed.

  Right-to-left: Assume $\HI,\HJ$ satisfy the preconditions of
  \name{down-closed} (Def.~\ref{def-down-closed}), i.e., $\xval(\HI, A) \geq
  0.5$ and $\HJ \leq \HI$. By the precondition that $A$ is total-closed with
  the definition of \name{total-closed} (Def.~\ref{def-total-closed}) it
  follows from $\xval(\HI, A) \geq 0.5$ that $\xval(\total(\HI), A) = 1$.
  Since $\HJ \leq \HI$, by Prop.~\ref{prop-topping-same} it follows that
  $\xval(\total(\HJ), A) = 1$. From the right side of the proposition
  statement it follows that $\xval(\HJ, A) \geq 0.5$, i.e., the consequent of
  the \name{down-closed} property.\qed
\end{proof}

HT can be semantically characterized by having both the total-closed and
down-closed properties simultaneously. This is broken down in the following
Props.~\ref{prop-topdownclosed-ht} and~\ref{prop-semht-topdownclosed} to
lemmas that can be later referenced in proofs.
  
\begin{prop}
  \label{prop-topdownclosed-ht}
  \subprop{prop-totalclosed-ht}  If $A$ is SEMHT, then $A$ is total-closed.
  
  \subprop{prop-downclosed-ht} If $A$ is SEMHT, then $A$ is down-closed.
\end{prop}

\begin{proof}[\proofhead{\ref{prop-topdownclosed-ht}}]
  \firstsubproof (\ref{prop-totalclosed-ht}) This proposition is \citep[Theorem~1 (ii),
    left-to-right]{aguado:denotational:2015}.

  (\ref{prop-downclosed-ht})
  Follows from Props.~\ref{prop-fromtotal-ht} and~\ref{prop-down-equi}.\qed
\end{proof}

\begin{prop}
  \label{prop-semht-topdownclosed}
  If $A$ is SEMNHNNF and total-closed, then $A$ is SEMHT.
\end{prop}

\begin{proof}[\proofhead{\ref{prop-semht-topdownclosed}}]
  Shown as Prop.~\ref{prop-nh-total-ht-appendix} in \appref{app-nhtoht-d}.
  Also implied by \citep[Theorem 2]{cabalar:ferraris:propositional:2007} (see
  \citep[Section~4]{aguado:denotational:2015}). \qed
\end{proof}

It is well-known (e.g., \citep{bendova:2005}) that if $A$, $B$ are HT, then
plain entailment (``comparative'' or ``order-based'' entailment) and
1-entailment (``preservation of the designated value'') are equivalent. The
following theorem generalizes this by weakening the precondition for the
equivalence: $A$ has just to be total-closed, and $B$ just to be down-closed.
\begin{thm}[Precondition for Equivalence of 1-Entailment and Entailment]
  \label{thm-deduction-total-down}
  If $A$ is total-closed and $B$ is down-closed, then
  \[A \entailsone B  \text{ iff } A \entails B.\]
\end{thm}

\begin{proof}[\proofhead{\ref{thm-deduction-total-down}}]
  Left-to-right: Assume the preconditions of the theorem, i.e., $A$ is
  total-closed and $B$ is down-closed, and the left side $A \entailsone B$. We
  have show that for an arbitrary interpretation $\HI$ it holds that
  $\xval(\HI, A) \leq \xval(\HI, B)$. In the case $\xval(\HI,A) = 0$ this must
  be clearly the case. In the case $\xval(\HI,A) = 1$ this follows from the
  assumption $A \entailsone B$. It remains to consider the case $\xval(\HI,A)
  = 0.5$. With the assumption that $A$ is total-closed
  (Def.~\ref{def-total-closed}) this case condition implies
  $\xval(\total(\HI),A) = 1$. From the assumption $A \entailsone B$ it then
  follows that $\xval(\total(\HI),B) = 1$. With the assumption that $B$ is
  down-closed (Def.~\ref{def-down-closed}), it follows from
  Prop.~\ref{prop-topping-leq} that $\xval(\HI, B) \geq 0.5$.

  Right-to-left: Stated as Prop.~\ref{prop-entails-entailsone}.
  \qed
\end{proof}

By the following consequence of Theorem~\ref{thm-deduction-total-down}, for
formulas that are both \name{total-closed} and \name{down-closed}, such as HT
formulas, the set of the 1-valued interpretations \emph{determines} the values
of \emph{all} interpretations. That is, which of the other interpretations
have value 0.5 and which have value 0 is uniquely determined from just the
1-valued interpretations.

\begin{prop}
  \label{prop-deduction-determinacy}
  If each of $A,B$ is both total-closed and down-closed, then
  \[A \equivone B \text{ iff } A \equiv B.\]
\end{prop}

\begin{proof}[\proofhead{\ref{prop-deduction-determinacy}}]
  Follows from Theorem~\ref{thm-deduction-total-down}.\qed
\end{proof}

We conclude this subsection with some consequences of
Theorem~\ref{thm-deduction-total-down}, expressed in term of the formula
classes SEMHT and SEMNHNNF, for reference as lemmas in proofs.

\begin{prop}
  \subprop{prop-deduction-ht-nh}
  If $A$ is SEMHT and $B$ is SEMNHNNF, then
  \[A \entailsone B  \text{ iff } A \entails B.\]

  \subprop{prop-deduction-ht-ht}
  If $A, B$ are SEMHT, then
  \[A \entailsone B  \text{ iff } A \entails B.\]

  \subprop{prop-deduction-determinacy-ht}
  If $A,B$ are SEMHT, then
  \[A \equivone B \text{ iff } A \equiv B.\]
\end{prop}

\begin{proof}
  \firstsubproof
  (\ref{prop-deduction-ht-nh}) Follows from
  Theorem~\ref{thm-deduction-total-down}, Props.~\ref{prop-downclosed-nh} and
  \ref{prop-totalclosed-ht}.

  (\ref{prop-deduction-ht-ht}) Follows from Props.~\ref{prop-deduction-ht-nh}
  and~\ref{prop-semht-semnhnnf}.
  
  (\ref{prop-deduction-determinacy-ht}) Follows from
  Theorem~\ref{thm-deduction-total-down}, Props.~\ref{prop-totalclosed-ht}
  and~\ref{prop-downclosed-ht}.

  \qed
\end{proof}

\subsection{NHCNF and NHDNF: Clausal Forms and Formula Simplifications}
\label{sec-nhcdnf}

Conjunctive and disjunctive normal form (CNF and DNF) are important tools in
automated reasoning with classical logic. Often these clausal forms are easier
to grasp for human intuition than nested formulas. Each of the two normal
forms supports specific operations that can be performed efficiently, in
particular formula simplifications. Since interpolants are characterized just
by semantic properties and vocabulary constraints, which permits absurdly
large formulas with lots of redundancies, the involvement of formula
simplifications is essential for any practical application of interpolation.
In this subsection, we discuss the analogues to CNF and DNF for NHNNF.

By distributing disjunction over conjunction, i.e., rewriting with
equivalence~\eref{edistcnf}, we can convert an NHNNF to an \defname{NHCNF}, as
we call an NHNNF formulas in conjunctive normal form. We can simplify the
clauses of an NHCNF formula by rewriting with equivalences
\eref{esc1}--\eref{esc5}. A clause where literals can be rewritten to~$\true$
can be removed, which preserves equivalence, just as the removal of a
tautological clause to simplify a classical CNF.

Since $(A \lor B) \land A \equiv A$, a clause whose set of literals is a
superset of the set of literals of another clause in the formula can be
removed, which preserves equivalence, just as the removal of a subsumed clause
in a classical CNF.
The number of clauses that are removed in this subsumption simplification for
NHCNF can be increased through extending the clauses beforehand by rewriting
with equations~\eref{esc1} and~\eref{esc4} from right to left. After removing
the subsumed clauses, rewriting with these equations from left to right
shortens the remaining clauses again, to at most their original length. Here
is an example:

\Tpagebreak
\begin{examp}[NHCNF Simplification]
  In this example, the number of clauses removed by subsumption simplification
  for NHCNF is increased by first extending clauses. To make the clausal form
  evident, we write single-literal clauses in parentheses.
  \setlength{\arraycolsep}{2.5pt}
  \[\begin{array}{cll}
   & (\lnot \lnot \fp)  \land  (\fp)  \land (\nh(\fq)) \land (\lnot \fq) \land (\lnot \lnot \fr)\\
   \equiv & (\fp \lor \lnot \lnot \fp)  \land  (\fp)  \land (\lnot(\fq) \lor \nh(\fq)) \land (\lnot \fq) \land (\fr \lor \lnot \lnot \fr) & \text{ by \eref{esc1}, \eref{esc4} right-to-left}\\
   \equiv & (\fp) \land (\lnot \fq) \land (\fr \lor \lnot \lnot \fr) & \text{ by subsumption}\\
   \equiv & (\fp) \land (\lnot \fq) \land (\lnot \lnot \fr). & \text{ by
     \eref{esc1} left-to-right}
  \end{array}\]
\end{examp}

\medskip

A RED-NHCNF is an NHCNF that has no multiple occurrences of the same literal in
a clause and is reduced with respect to equations~\eref{esc1}--\eref{esc5},
\eref{eoa2}, and~\eref{eoa4}, i.e., none of these equivalences can be applied
from right to left. Any atom $p$ can occur in a clause of a RED-NHCNF in one
of five possible ways:
\begin{center}
1. $p$ \hspace{2em} 2. $\lnot p$ \hspace{2em} 3. $\lnot \lnot p$ \hspace{2em}
4. $\nh(p)$ \hspace{2em} 5. $p \lor \lnot p$
\end{center}
That is, $p$ occurs either just in a single literal (forms 1--4), or in two
literals (form~5, where we represent the two occurrences as a disjunction, a
subformula of the clause modulo associativity and commutativity).

Form~1 is actually dispensable as it can be expressed in terms of forms~3
and~5, justified by the following equivalence.
\[A \lor B\; \equiv\; (A \lor \lnot A \lor B) \land (\lnot \lnot A \lor B).\]
If atom occurrences are restricted to forms~3--5, a RED-NHCNF clause is
equivalent to an HT rule representing countermodel(s) of an interpretation
according to \citep[Definition~3]{cabalar:ferraris:propositional:2007}. The
following equivalence shows this. Its left side matches
\citep[Definition~3]{cabalar:ferraris:propositional:2007}, and its right side
is a RED-NHCNF clause with only components of forms~3--5.
\[(\bigwedge_{i=1}^k B_i \land \bigwedge_{i=1}^l \lnot C_i) \imp
\bigvee_{i=1}^m (A_i \lor \lnot A_i)\; \equiv\;
\bigvee_{i=1}^k \nh(B_i)
\lor \bigvee_{i=1}^l \lnot \lnot C_i
\lor \bigvee_{i=1}^m (A_i \lor \lnot A_i).\]

By distributing conjunction over disjunction, i.e., rewriting with
equivalence~\eref{edistdnf}, we can convert an NHNNF to an \defname{NHDNF}, as
we call an NHNNF formulas in disjunctive normal form. We can simplify the
conjunctive clauses of an NHDNF formula by rewriting with equivalences
\eref{esd1}--\eref{esd4}. A conjunctive clause where literals can be rewritten
to~$\false$ can be removed, which preserves equivalence. If only 1-equivalence
is to be preserved, a further equivalence can be applied to identify
such contradicting conjunctive clauses:
\prlpReset{e}{EQ~}\setcounter{prlabcounter}{40}
\begin{equation}
  \tag*{\prlp{especialone}}
  \begin{array}{r@{\hspace{1em}}c@{\hspace{1em}}l}
    A \land \nh(A) & \equivone & \false.
  \end{array}
\end{equation}

Since $(A \land B) \lor A \equiv A$, a conjunctive clause whose set of
literals is a superset of the set of literals of another conjunctive clause in
the formula can be removed, which preserves equivalence.
The number of conjunctive clauses that are removed in this subsumption
simplification for NHDNF can be increased through extending the clauses
beforehand by rewriting with equations~\eref{esd2} and~\eref{esd4} from right
to left. After removing the subsumed conjunctive clauses, rewriting with these
equations from left to right shortens the remaining conjunctive clauses again,
to at most their original length. Here is an example:

\begin{examp}[NHDNF Simplification]
  In this example, the number of clauses removed by subsumption simplification
  for NHDNF is increased by first extending conjunctive clauses. To make the
  clausal form evident, we write single-literal conjunctive clauses in
  parentheses.
  \setlength{\arraycolsep}{1pt}
  \[\begin{array}{cll}
  & (\fp)  \lor  (\lnot \lnot \fp)  \lor (\lnot \fq) \lor (\nh(\fq)) \lor (\fr)\\
  \equiv & (\fp \land \lnot \lnot \fp)  \lor  (\lnot \lnot \fp)  \lor (\lnot \fq \land \nh(\fq)) \lor (\nh(\fq)) \lor (\fr \land \lnot \lnot \fr) & \text{ by \eref{esd2}, \eref{esd4} right-to-left}\\
  \equiv &  (\lnot \lnot \fp)  \lor (\nh(\fq)) \lor (\fr \land \lnot \lnot \fr) & \text{ by subsumption}\\
  \equiv &  (\lnot \lnot \fp)  \lor (\nh(\fq)) \lor (\fr). & \text{
    by \eref{esd2} left-to-right}\\  
  \end{array}\]
\end{examp}

\medskip
A RED-NHDNF is an NHDNF that has no multiple occurrences of the same literal in
a conjunctive clause and is reduced with respect to
equations~\eref{esd1}--\eref{esd4}, \eref{eoa1}, and~\eref{eoa3}, i.e., none
of these equivalences can be applied from right to left. Any atom $p$ can
occur in a conjunctive clause of a RED-NHDNF in exactly one of six possible
ways:
\begin{center}
1. $p$\hspace{1.5em}
2. $\lnot p$\hspace{1.5em}
3. $\lnot \lnot p$\hspace{1.5em}
4. $\nh(p)$\hspace{1.5em}
5. $p \land \nh(p)$\hspace{1.5em}
6. $\lnot \lnot p \land \nh(p)$
\end{center}
That is, $p$ occurs either just in a single literal (forms 1--4), or in two
literals (form~5 and~6, where we represent the two occurrences as a
conjunction, a subformula of the conjunctive clause modulo associativity and
commutativity).

Forms~3 and~4 are dispensable as they can be expressed in terms of form~5, and
form~1 or~2, respectively. This is justified by the following equivalences.
\[
\begin{array}{rcl}
\lnot \lnot A \land B & \;\equiv\; & (A \land B) \lor (\lnot \lnot A \land \nh(A)
\land B).\\
\nh(A) \land B & \;\equiv\; & (\lnot A \land B) \lor (\lnot \lnot A \land \nh(A)
\land B).
\end{array}
\]
Define a \defname{STD-NHDNF} formula as a RED-NHDNF formula without any
occurrences of the dispensable forms~3 and~4, i.e., a RED-NHDNF formula where
all atom occurrences in the conjunctive clauses are of forms 1,2,5 or 6.

\section{From NHNNF to HT by Strengthening: The $\boldNHtoHT$ Transformation}
\label{sec-nhtoht}

In this section, we introduce the formula transformation $\NHtoHT$, which will
be applied to link between interpolant constructions for HT and the underlying
NHNNF interpolants. Its key properties are expressed as a special
interpolation theorem, which we call \name{HT-NH Interpolation Theorem}
(Theorem~\ref{thm-nhtoht}). Although $\NHtoHT$ is a syntactic construction,
its value can be characterized semantically
(Theorem~\ref{thm-xweakest-construction}).

\begin{defn}[$\NHtoHT$ Formula Transformation]
  \label{def-strengthen-to-ht}
  For NHNNF $A$ define $\NHtoHT(A)$ as an HT $B$ constructed as
  follows: Convert $A$ to an equivalent formula
  \[\bigwedge_{i=1}^{m} (\bigvee_{j=1}^{n_i} \nh(p_{ij}) \lor C_i),\]
  were the $n_i \geq 0$ and the $C_i$ have no occurrences of $\nh$. (This can
  be performed in essence by well-known rewritings of NNF into CNF for
  propositional logic. See also Section~\ref{sec-nhcdnf}.) As $B$ return the HT
  \[\bigwedge_{i=1}^{m} (\bigwedge_{j=1}^{n_i} p_{ij} \imp C_i).\]
\end{defn}

\medskip
In the analysis of the $\NHtoHT$ transformation we apply the following
equivalence, which generalizes \eref{eimpc} (Table~\ref{tab-equivalences}).
\prlpReset{e}{EQ~}\setcounter{prlabcounter}{41}
\begin{equation}
  \tag*{\prlp{eq-fold-cnf-into-ht}}
\begin{array}{r@{\hspace{1em}}c@{\hspace{1em}}l}
  (\displaystyle\bigwedge_{i=1}^n \nh(A_i) \lor B) \land
  (\bigwedge_{i=1}^n \lnot A_i \lor \lnot \lnot B) & \equiv &
  \displaystyle\bigwedge_{i=1}^n A_i \imp B.
\end{array}
\end{equation}

The following properties of $\NHtoHT$ are easy to show. Although they will be
restated in the \name{HT-NH Interpolation Theorem} (Theorem~\ref{thm-nhtoht})
below, we present them first by dedicated propositions that can be referenced
individually in proofs.

\begin{prop}
  \label{prop-nhtoht}
  \subprop{prop-nhtoht-entails}
  If $A$ is NHNNF, then $\NHtoHT(A) \entails A$.

  \subprop{prop-nhtoht-voc}  
  If $A$ is NHNNF, then $\voc(\NHtoHT(A)) \subseteq \voc(A)$.
\end{prop}  

\begin{proof}[\proofhead{\ref{prop-nhtoht}}]

  \ref{prop-nhtoht-entails}
  In the construction of $\NHtoHT(A)$ (Def.~\ref{def-strengthen-to-ht}) the
  NHNNF $A$ is normalized such that that
  \[
  A \equiv \bigwedge_{i=1}^{m}
  (\bigvee_{j=1}^{n_i} \nh(p_{ij}) \lor C_i),\]
  where the $C_i$ have no
  occurrences of $\nh$. Define
  \[
  A' \eqdef \bigwedge_{i=1}^{m}
  (\bigvee_{j=1}^{n_i} \lnot p_{ij} \lor \lnot \lnot C_i).
  \]
  With equivalence~\eref{eq-fold-cnf-into-ht} it follows that
  \[
  A \land A' \equiv \bigwedge_{i=1}^{m} (\bigwedge_{j=1}^{n_i} p_{ij} \imp
  C_i) = \NHtoHT(A).
  \]
  Hence $\NHtoHT(A) \entails A$.\qed

  \medskip
  
  \ref{prop-nhtoht-voc} Immediate by the construction of $\NHtoHT(A)$. \qed
  
\end{proof}

To prove the \name{HT-NH Interpolation Theorem} (Theorem~\ref{thm-nhtoht}), we
need an auxiliary concept, \name{under negation}, defined as follows.
\begin{defn}[Under Negation Property of Formula]
  \label{def-under-negation}
  A formula is called \defname{under negation} \txtiffdef it is equivalent to an NHNNF
  with no atoms as literals, i.e., only literals of the forms $\lnot p$,
  $\lnot \lnot p$ and $\nh(p)$.
\end{defn}

As evident from \eref{en1}--\eref{en6} (Table~\ref{tab-equivalences}), if $A$
is HT, then $\lnot A$ and $\lnot\lnot A$ are under negation, actually, in a
special case of \name{under negation}, where also literals $\nh(p)$ are
excluded. We note the following properties of formulas under negation.

\begin{prop} If $A, B$ are under negation, then

  \subprop{prop-neg-zero-one} $\xval(\HI, A) \in \{0, 1\}$.

  \subprop{prop-neg-mods-flip} $\xval(\HI, \lnot A) = 1$ iff $\xval(\HI, A) = 0$.
  
  \subprop{prop-neg-double} $A \equiv \lnot \lnot A$.
    
  \subprop{prop-neg-entailment-flip} $A \entails B$ iff $\lnot B \entails
  \lnot A$.
\end{prop}

\begin{proof}
  Easy to see from the truth tables in Table~\ref{table-truth-tables} and the
  definitions of $\xval$, $\equiv$ and $\entails$.
\end{proof}

We are now ready to state and prove the \name{HT-NH Interpolation Theorem}.

\begin{thm}[HT-NH Interpolation Theorem]
  \label{thm-nhtoht}
  If $A$ is SEMHT, $C$ is NHNNF and $A \entails_1 C$, then $B = \NHtoHT(C)$ is
  an HT such that
  \begin{enumerate}
  \item \label{item-ter-ab} $A \entails B$.
  \item \label{item-ter-bc} $B \entails C$.
  \item \label{item-ter-voc} $\voc(B) \subseteq \voc(C)$.    
  \end{enumerate}
\end{thm}

\begin{proof}%
  Items~\ref{item-ter-bc} and~\ref{item-ter-voc} of the theorem statement
  follow from Prop.~\ref{prop-nhtoht-entails} and~\ref{prop-nhtoht-voc},
  respectively. It remains to show $A \entails B$, item~\ref{item-ter-ab} of
  the theorem statement. In the construction of $\NHtoHT(C)$
  (Def.~\ref{def-strengthen-to-ht}) the NHNNF $C$ is normalized such that that
  \[
  C \equiv \bigwedge_{i=1}^{m}
  (\bigvee_{j=1}^{n_i} \nh(p_{ij}) \lor C_i),\]
  where the $C_i$ have no
  occurrences of $\nh$. Define
  \[
  C' \eqdef \bigwedge_{i=1}^{m}
  (\bigvee_{j=1}^{n_i} \lnot p_{ij} \lor \lnot \lnot C_i).
  \]
  With equivalence~\eref{eq-fold-cnf-into-ht} it follows that
  \[
  C \land C' \equiv \bigwedge_{i=1}^{m} (\bigwedge_{j=1}^{n_i} p_{ij} \imp
  C_i) = \NHtoHT(A) = B.
  \]
  Define
  \[C'' \eqdef \bigwedge_{i=1}^{m}
  (\bigvee_{j=1}^{n_i} \nh(p_{ij}) \lor \lnot \lnot C_i).\]
  Observe that $C'' \equiv \lnot \lnot C$. Assume w.l.o.g. that $\lnot \lnot
  A$, $C'$ and $C''$ are syntactically in NHNNF. (This makes it easier to see
  the effect of particular values of atoms in interpretations on the truth
  value of the formula.)

  Because $A$ is SEMHT and $C$ is NHNNF, by Prop.~\ref{prop-deduction-ht-nh}
  our precondition $A \entails_1 C$ is equivalent to $A \entails C$. From $A
  \entails C$ it follows that $\lnot \lnot A \entails \lnot \lnot C$, and thus
  \begin{equation}\tag{*}
    \label{eq-prhti-1}
    \lnot \lnot A \entails C''.
  \end{equation}
  We are now going to prove the following lemma.
  \begin{equation}\tag{**}
    \label{eq-prhti-lemma}
    C'' \land \lnot C' \entails \lnot A.
  \end{equation}
  Let $\HI$ be such that $\xval(\HI, C'') = 1$ and $\xval(\HI, C') = 0$. If
  this implies $\xval(\HI, \lnot A) = 1$, lemma~(\ref{eq-prhti-lemma}) follows
  since $C'', C', \lnot A$ are closed under negation by
  Prop.~\ref{prop-neg-zero-one}.
  Observe that $C'$ is obtained from $C''$ by replacing all literals $\nh(p)$
  with $\lnot p$. Let $P$ be the set of atoms $p$ such that $\xval(\HI, \lnot
  p) \neq \xval(\HI, \nh(p))$. This set must be nonempty and for all $p \in P$
  it must hold that $\xdirect{\HI}{p} = 0.5$, as can be seen from
  Table~\ref{tab-truthtable-for-lits}.
  \begin{table}[t]
    \caption{Truth table for literals.}
    \label{tab-truthtable-for-lits}
  \[
  \begin{array}{c@{\hspace{0.5em}}c@{\hspace{0.5em}}c@{\hspace{0.5em}}c}
    p & \nh(p) & \lnot p & \lnot \lnot p \\\midrule
    0 &       1 & 1 & 0\\
    0.5 &     1 & 0 & 1\\
    1 &       0 & 0 & 1\
  \end{array}
  \]
  \end{table}%
  Let $\HJ$ be like $\HI$, except that $\xdirect{\HI}{p} = 1$, for all $p \in
  P$. As can be seen from Table~\ref{tab-truthtable-for-lits}, for all
  literals $L$ of the form $\lnot p$ and $\lnot \lnot p$ it holds that
  $\xval(\HJ,L) = \xval(\HI, L)$. For all literals $\nh(p)$, if $\xval(\HI,
  \nh(p)) = \xval(\HI, \lnot p)$, then $\xval(\HJ, \lnot p) = \xval(\HI, \lnot
  p)$. Otherwise, if $\xval(\HI, \nh(p)) \neq \xval(\HI, \lnot p)$, it holds
  that $p \in P$ and $\xval(\HJ, \nh(p)) = 0 = \xval(\HI, \lnot p)$. Thus
  $\xval(\HJ, C'') = \xval(\HI, C') = 0$.
  
  Since $C''$ is under negation, by Prop.~\ref{prop-neg-mods-flip}, we can
  conclude from $\xval(\HJ, C'') = 0$ that $\xval(\HJ, \lnot C'') = 1$. Since
  $\lnot \lnot A$ and $C''$ are under negation and $\lnot \lnot A \entails
  C''$ (\ref{eq-prhti-1}) it follows by Prop.~\ref{prop-neg-entailment-flip}
  that $\lnot C'' \entails \lnot A$. Hence $\xval(\HJ, \lnot A) = 1$. Because
  $A$ is SEMHT, also $\lnot A$ is SEMHT, and thus $\lnot A$ is down-closed
  (Prop.~\ref{prop-downclosed-ht}). Hence, since $\HI \leq \HJ$, from
  $\xval(\HJ, \lnot A) = 1$ we can conclude that $\xval(\HI, \lnot A) \geq
  0.5$, and, because $\lnot A$ is under negation, by
  Prop.~\ref{prop-neg-zero-one} that $\xval(\HI, \lnot A) = 1$, which
  completes the proof of lemma~(\ref{eq-prhti-lemma}).
  
  Since $\lnot A$ and $C'$ are under negation, lemma~(\ref{eq-prhti-lemma})
  implies $\lnot \lnot A \land C'' \entails C'$. With (\ref{eq-prhti-1}), we
  can conclude $\lnot \lnot A \entails C'$, and thus, since $A \entails \lnot
  \lnot A$, also $A \entails C'$. Since our precondition $A \entails_1 C$ is
  equivalent to $A \entails C$, we thus have shown $A \entails C \land C'$,
  where $C \land C' \equiv B$.
  \qed
\end{proof}

By the HT-NH Interpolation Theorem, for a given NHNNF $C$ that is entailed by
a some HT $A$, we can construct an HT $B = \NHtoHT(C)$ that is ``between'' $A$
and $C$, i.e., entailed by $A$ and entailing $C$, and has a vocabulary
included in that of $C$. We will see applications of the theorem in the
interpolation theorems for HT, for Craig interpolation
(Theorem~\ref{thm-ht-ci}), for right-uniform interpolation
(Theorems~\ref{thm-ht-rui} and~\ref{thm-ht-rui-strong}), and left-uniform
interpolation (Theorem~\ref{thm-ht-lui}), with examples that are illustrated
by Figures~\ref{fig-examp-ht-ci}, \ref{fig-examp-ht-rui-diverge} and
\ref{fig-examp-ht-lui}, respectively.
Applied to Craig interpolation, the theorem can be already found as
\citep[Theorem 4]{cw:ht:2026} and, expressed in a logical frameworks that
directly incorporates classical encodings of logic programs, as \citep[Theorem
  11]{hw:2024}. In both references it is proven by ``proof theoretic'' means,
essentially by modifying an assumed proof of $A \entails C$ in some calculus
to a proof of $A \entails \NHtoHT(C)$. In contrast, the theorem is proven here
semantically.

Theorem~\ref{thm-nhtoht}, the NH-HT Interpolation Theorem, is sufficient as
basis for all three considered forms of interpolation. Nevertheless, the
central role of the $\NHtoHT$ formula transformation for interpolation in HT
suggests to investigate it in more depth. We are going show that, although
$\NHtoHT$ is a syntactic formula transformation, its value is semantically
unique, independent of the particular syntactic form of the given argument
formula, and, moreover, its value has a semantic characterization.
Specifically, we will show that $\NHtoHT(A)$ is the unique \name{\xweakest}
for an NHNNF~$A$, defined as follows.

\begin{defn}[\Xweakest]
  \label{def-xweakest}
  Let $A$ be NHNNF. A \defname{\xweakest for $A$} is an HT $B$ such that
  \begin{enumerate}
  \item \label{item-twhie-ba} $B \entails A$,
  \item \label{item-twhie-voc} $\voc(B) \subseteq \voc(A)$,
  \item \label{item-twhie-ca} If $C$ is HT and $C \entails A$,
    then $C \entails B$.
  \end{enumerate}
\end{defn}

Semantic uniqueness of \xweakests is expressed by the following proposition.

\begin{prop}%
  \label{prop-xweakest-uniqueness}
  If $A$ is NHNNF, and $B, B'$ are both \xweakests for $A$, then $B \equiv
  B'$.
\end{prop}

\begin{proof}%
  With items \ref{item-twhie-ba} and \ref{item-twhie-ca} of
  Def.~\ref{def-xweakest}, the preconditions of the proposition imply $B
  \equiv_1 B'$. Since $B, B'$ are HT, by
  Prop.~\ref{prop-deduction-determinacy-ht} it follows that $B \equiv B'$.
  \qed
\end{proof}

Justified by Proposition~\ref{prop-xweakest-uniqueness}, we may speak of
\emph{the} \xweakest. To prove that $\NHtoHT(A)$ is the \xweakest of
NHNNF~$A$, we make use of the auxiliary concept of \name{restriction} of an
interpretation.

\begin{defn}[Restriction of an Interpretation]
  For a set $S \subseteq \VocAll$ let $\HI|_S$ denote the
  \defname{restriction} of interpretation~$\HI$ to $S$, i.e., $\HI|_S$ is
  the function from $S$ into $\{0, 0.5, 1\}$ such that $\xdirect{\HI|_S}{p} =
  \xdirect{\HI}{p}$ for all $p \in S$.
\end{defn}

We note the following properties of restrictions of interpolations so that
they can be referenced in proofs.

\begin{prop}
  \subprop{prop-rest-val}
  If $\HI|_{\voc(A)} = \HJ|_{\voc(A)}$, then $\val(\HI, A) = \val(\HJ, A)$.

  \subprop{prop-rest-top}
  If $\HI|_{\voc(A)} = \HJ|_{\voc(A)}$, then $\total(\HI)|_{\voc(A)} = \total(\HJ)|_{\voc(A)}$.
\end{prop}

\begin{proof}
  Easy to see from the respective definitions.
\end{proof}

The following proposition is a key lemma in the proof of the semantic
characterization of $\NHtoHT(A)$ in Theorem~\ref{thm-xweakest-construction}
below. It uses semantic techniques to show the \emph{existence} of a
\xweakest.
\begin{prop}%
  \label{prop-xweakest-ex}
  If $A$ is NHNNF, then there exists a \xweakest for $A$.
\end{prop}

\begin{proof}%
  Characterize the \xweakest $B$ for $A$ (up to equivalence) as the HT
  formula such that $\val(I, B) = 1$ iff ($\val(I, A) = 1$ and
  $\val(\total(I), A) = 1$). From the characterization of $B$ it is immediate
  that $B$ is total-closed. Since it is also down-closed as argued below, by
  Prop.~\ref{thm-semnhnnf-iff-downclosed} it is SEMNHNNF, and thus by
  Prop.~\ref{prop-semht-topdownclosed} it is SEMHT.

  The down-closed property is inherited from $A$ as follows. Consider the set
  of all interpretations $I$ for which $\val(I,B) \geq 0$ as obtained from the
  set of all interpretations $I$ for which $\val(I,A) \geq 0$ by removing
  interpretations $J$ for which $\val(\total(J), A) \neq 1$ one-by-one for a
  $J$ that is $\leq$-maximal in the current set. Such a removal step clearly
  preserves the down-closed property in the set of interpretations and does
  not alter the subset of interpretations $K$ for which $\total(K)$ is not in
  the set, with the exception that $J$ is removed. By
  item~\ref{item-twhie-voc} of Def.~\ref{def-xweakest} (proven below) it is
  sufficient to perform this iteration on the finite set of representations of
  interpretations for a finite vocabulary.

  Item~\ref{item-twhie-ba} of Def.~\ref{def-xweakest} follows
  immediately from the characterization of $B$.
  
  We prove item~\ref{item-twhie-voc} of Def.~\ref{def-xweakest} by
  showing that if $\HI|_{\voc(A)} = \HJ|_{\voc(A)}$, then $\xval(\HI, B) =
  \xval(\HJ, B)$. Let $\HI, \HI$ be such that $\HI|_{\voc(A)} =
  \HJ|_{\voc(A)}$. By Prop.~\ref{prop-rest-val} it holds that $\xval(\HI, A) =
  \xval(\HJ, A)$. In the case $\xval(\HI, A) = \xval(\HJ, A) \leq 0.5$ it
  follows from the characterization of $B$ with
  Prop.~\ref{prop-deduction-determinacy} that $\xval(\HI, B) = \xval(\HJ, B)
  \leq 0.5$. It remains to consider the case $\val(\HI, A) = \val(\HJ, A) =
  1$. By Prop.~\ref{prop-rest-top} it holds that $\total(\HI)|_{\voc(A)} =
  \total(\HJ)|_{\voc(A)}$ and thus $\val(\total(\HI), A) = \val(\total(\HJ),
  A)$. Now, there are two possible cases: If $\val(\total(\HI), A) =
  \val(\total(\HJ), A) = 0$, then, by the characterization of $B$, it follows
  that $\val(\HI, B) = \val(\HJ, B) = 0$. Otherwise, $\val(\total(\HI), A) =
  \val(\total(\HJ), A) = 1$ and $\val(\HI, B) = \val(\HJ, B) = 1$. In both
  cases it follows $\val(\HI, B) = \val(\HJ, B)$.

  Item~\ref{item-twhie-ca} of Def.~\ref{def-xweakest} can be shown as
  follows. Assume $C \entails A$, $C$ is HT and, contrary to the statement to
  show, $C \not \entails B$. Justified by Prop.~\ref{prop-deduction-ht-nh}, we
  rephrase our assumptions as $C \entails_1 A$, $C$ is HT and $C \not
  \entails_1 B$. Then there is an $\HI$ such that $\xval(\HI,C) = 1$,
  $\xval(\HI,A) = 1$ and $\xval(\HI,B) \neq 1$. By the characterization of $B$
  it then holds that $\xval(\total(\HI),A) = 0$, and thus, since $C \entails_1
  A$ also $\xval(\total(\HI),C) = 0$. But, if $\xval(\HI,C) = 1$ and
  $\xval(\total(\HI),C) = 0$, then $C$ cannot be total-closed, and thus, by
  Prop.~\ref{prop-totalclosed-ht} not be HT, contradicting our assumption that
  $C$ is HT. \qed
\end{proof}  

The HT-NH interpolation theorem, Theorem~\ref{thm-nhtoht}, lets us move from
the \emph{existence} of the \xweakest, established in
Proposition~\ref{prop-xweakest-ex}, to its \emph{construction} with the
$\NHtoHT$ formula transformation.

\begin{thm}[$\NHtoHT$ Constructs the \Xweakest]
  \label{thm-xweakest-construction}
  If $A$ is NHNNF, then $\NHtoHT(A)$ is the \xweakest for $A$.
\end{thm}

\begin{proof}%
  \prlReset{twhic}%
  Since $A$ is NHNNF, by Prop~\ref{prop-xweakest-ex} there
  exists an HT $B'$ for $A$. That is, $B'$ is HT and:

  \smallskip
  \noindent
  \begin{tabular}{r@{\hspace{0.5em}}l@{\hspace{1em}}l}
    \prl{1} & $B' \entails A$.\\    
    \prl{2} & $\voc(B') \subseteq \voc(A)$.\\
    \prl{3} & If $C$ is HT and $C \entails A$, then $C \entails B'$.\\
  \end{tabular}
  \smallskip

  Item~\pref{1} implies $B' \entails_1 A$, matching the precondition of
  Theorem~\ref{thm-nhtoht}, which lets us deduce the following, for $B =
  \NHtoHT(A)$.

  \smallskip
  \noindent
  \begin{tabular}{r@{\hspace{0.5em}}l@{\hspace{1em}}l}
    \prl{6} & $B' \entails B$.\\
    \prl{5} & $B \entails A$.\\
    \prl{4} & $\voc(B) \subseteq \voc(A)$.\\    
  \end{tabular}
  \smallskip

  We can infer:
  \smallskip  

  \noindent
  \begin{tabular}{r@{\hspace{0.5em}}l@{\hspace{1em}}l}
    \prl{9} & If $C$ is HT and $C \entails A$, then $C \entails B$. & by
    \pref{3} and \pref{6}\\
  \end{tabular}
  \smallskip

  Folding \pref{5}, \pref{4} and \pref{9} into Def.~\ref{def-xweakest} lets
  us conclude that $B = \NHtoHT(A)$ is the \xweakest for $A$. \qed
\end{proof}

By Theorem~\ref{thm-xweakest-construction}, the value of $\NHtoHT$ has a
\emph{semantic} characterization as the \xweakest.

The proof of Theorem~\ref{thm-xweakest-construction} involves a special
interplay of semantic and constructive arguments: For proving the HT
interpolation theorems, Theorems~\ref{thm-ht-ci}, \ref{thm-ht-rui},
\ref{thm-ht-rui-strong}, and~\ref{thm-ht-lui}, the Theorem~\ref{thm-nhtoht} is
applied with SEMHT $A$ in its statement instantiated by a concrete given
formula or an assumed formula. In contrast, for
Theorem~\ref{thm-xweakest-construction}, it is applied to a SEMHT~$A$ that is
instantiated by a formula that is just known to \emph{exist} by the semantic
arguments of Proposition~\ref{prop-xweakest-ex}.

We conclude this section with noting a congruence property and a fixpoint
property of $\NHtoHT$.

\begin{prop}
  \label{prop-nhtoht-semanticity}
  If $A,B$ are NHNNF such that $A \equiv_1 B$, then $\NHtoHT(A) \equiv
  \NHtoHT(B)$.
\end{prop}

\begin{proof}[\proofhead{\ref{prop-nhtoht-semanticity}}]
  From $A \equiv_1 B$ it follows that $A \entails_1 B$, and by
  Prop.~\ref{thm-xweakest-construction} and Def.~\ref{def-xweakest} it
  follows that $\NHtoHT(A) \entails A$. With Prop.~\ref{prop-deduction-ht-nh}
  we can conclude $\NHtoHT(A) \entails B$. By
  Prop.~\ref{thm-xweakest-construction} and Def.~\ref{def-xweakest} it
  follows that if $C$ is HT and $C \entails B$, then $C \entails \NHtoHT(B)$.
  Instantiating $C$ with $\NHtoHT(A)$, we can conclude $\NHtoHT(A) \entails
  \NHtoHT(B)$. The same arguments apply if $A,B$ are switched, so that we can
  finally conclude $\NHtoHT(A) \equiv \NHtoHT(B)$. \qed
\end{proof}

\begin{prop}
  \label{prop-nhtoht-fixpoint}
  If $A$ is SEMHT, then $\NHtoHT(A) \equiv A$.
\end{prop}

\begin{proof}[\proofhead{\ref{prop-htoht-fixpoint}}]
  Follows from Prop.~\ref{thm-xweakest-construction} and
  Def.~\ref{def-xweakest}. $\NHtoHT(A) \entails A$ is obtained as instance
  of item~1 of Def.~\ref{thm-xweakest-construction}, and 
  $A \entails \NHtoHT(A)$ as instance of item~3.
  \qed
\end{proof}

\section{Encoding NHNNF Classically}
\label{sec-classically}

NHNNF is intended as a mediator layer between HT and classical logic. So far,
we have considered it from the perspective of HT. We now adopt the perspective
of classical logic to transfer established results and make use of existing
tools. Section~\ref{sec-interpol} elaborates on such transfers for
interpolation.

We relate NHNNF and the three-valued semantic setting developed in
Section~\ref{sec-prelim} to \emph{classical propositional logic}, over the set
$\VocAllHT \eqdef \{p\h \mid p \in \VocAll\} \cup \{p\t \mid p \in \VocAll\}$
of all \defname{classical atoms}. Informally, the \name{classical atom} $p\h$
represents atom $p$ in the \name{here} world, while $p\t$ represents $p$ in
the \name{there} world.
We indicate \name{classical formulas} by the letters $F,G,H$ and classical
interpretations by the letters $\CI, \CJ, \CK$. A \defname{classical
  interpretation} is a function from $\VocAllHT$ into the set $\{\tvtrue,
\tvfalse\}$ of \name{classical truth values}. That the value of the classical
interpretation $\CI$ for the classical atom $p^w$ is $\tvtrue$ is written
$\cdirect{\CI}{p^w}$, that the value is $\tvfalse$ is written
$\cnotdirect{\CI}{p^w}$. We extend this notation to the \name{models}
relationship $\mods$ for complex classical formulas, i.e., $\CI \mods F$
expresses that $\CI$ is a model of $F$, or, in other words, that if the truth
values of atoms are their values under $\CI$, then $F$ has value $\tvtrue$. As
usual, $\valid F$ expresses that $F$ is valid (for all $\CI$ it holds that
$\CI \mods F$), $F \entails G$ expresses that $F$ entails $G$ (for all $\CI$
such that $\CI \mods F$ it holds that $\CI \mods G$), and $F \equiv G$ that
$F$ and $G$ are equivalent (for all $\CI$ it holds that $\CI \mods F$ iff $\CI
\mods G$).
We write $\vocht(F)$ for the set of all classical atoms occurring in $F$, and
overload $\voc$ by defining it for classical formulas as \[\voc(F) \eqdef \{p
\mid p\h \in \vocht(F)\} \cup \{p \mid p\t \in \vocht(F)\}.\] If $S$ is a
finite set of atoms, we write $\CONS_S$ for $\bigwedge_{p \in S} (\lnot p\h
\lor p\t)$. We use $\CONS_{F_1,\ldots,F_n}$ as shorthand for $\CONS_S$, where
$S = \bigcup_i^n\, \voc(F_i)$. We express $I \mods \lnot p\h \lor p\t$ for all
$p \in \VocAll$ as $I \mods \CONS$.
Formula $\CONS_S$ expresses in the classical setting a fundamental consistency
criterion that is implicit in the three-valued setting of
Section~\ref{sec-prelim}: atoms true in the \name{here} world are also true in
the \name{there} world.

\begin{defn}[Classical Entailment and Equivalence Modulo $\CONS$]
  \subdef{def-entailscons}  
  $F \entailscons G$ $\;\mathiffdef\;$
  $\CONS_{F,G} \land F \entails G$.

  \subdef{def-equivcons} $F \equivcons G$ $\;\mathiffdef\;$ $F
  \entailscons G$ and $G \entailscons F$.
\end{defn}
We state the following consequences of these definitions as propositions, so
that they can be referenced in proofs.
\begin{prop}
  \subprop{prop-entails-entailscons}  
  If $F \entails G$, then $F \entailscons G$.

  \subprop{prop-eequiv-equivcons}  
  If $F \equiv G$, then $F \equivcons G$.
\end{prop}

\begin{proof}
  Easy to see from the respective definitions.
\end{proof}

We map between three-valued and classical interpretations with the functions
$\cl$ and $\lc$, defined as follows.

\begin{defn}[Mapping Between Three-Valued and Classical Interpretations]
  \label{def-htc-cht}
  \subdef{def-htc}
  Define the classical interpretation $\cl(\HI)$ as
  \[\begin{array}{l@{\hspace{1em}}c@{\hspace{1em}}l}
  \cl(\HI) \modsdef p\h & \text{\txtiffdef} & \xdirect{\HI}{p} = 1,\\
  \cl(\HI) \modsdef p\t & \text{\txtiffdef} & \xdirect{\HI}{p} \geq 0.5.\\
  \end{array}\]

  \subdef{def-cht}
  For $\CI$ such that $\CI \mods \CONS$ define the interpretation $\lc(\CI)$
    as
    \[
    \begin{array}{l@{\hspace{1em}}c@{\hspace{1em}}l}
      \xdirect{\lc(\CI)}{p} \eqdef 0 & \text{\txtiffdef}
      & \cnotdirect{\CI}{p\h} \text{ and } \cnotdirect{\CI}{p\t},\\
      \xdirect{\lc(\CI)}{p} \eqdef 0.5 & \text{\txtiffdef} &
      \cnotdirect{\CI}{p\h} \text{ and } \cdirect{\CI}{p\t},\\
      \xdirect{\lc(\CI)}{p} \eqdef 1 & \text{\txtiffdef} &
      \cdirect{\CI}{p\h} \text{ and } \cdirect{\CI}{p\t}.\\
    \end{array}
    \]
\end{defn}
We note the following consequences of these definitions.

\Rpagebreak

\begin{prop}
  \subprop{prop-ch-cons}
  $\cl(\HI) \mods \CONS$.

  \subprop{prop-ch-hc}
  $\lc(\cl(\HI)) = \HI$.

  \subprop{prop-hc-ch}
  If $\CI \mods \CONS$, then $\cl(\lc(\CI)) = \CI$.
\end{prop}

\begin{proof}
  Easy to see from the respective definitions.
\end{proof}

The mappings $\cl$ and $\lc$ provide us with a representation of a
three-valued interpretation $\HI$ over $\VocAll$ by a classical interpretation
$\CI$ over $\VocAllHT$.
The representation of a three-valued interpretation as a pair $\la H, T\ra$ of
sets of atoms such that $H \subseteq T$ corresponds as follows: $H = \{p \mid
\cdirect{\CI}{p\h}\} = \{p \mid \xdirect{\HI}{p} = 1\}$, and $T = \{p \mid
\cdirect{\CI}{p\t}\} = \{p \mid \xdirect{\HI}{p} \geq 0.5\}$. The constraint
$H \subseteq T$ is expressed by $\CI \mods \CONS$.

The functions $\tr,\rt$, defined as follows, map between NHNNF formulas and
classical propositional formulas in negation normal form (NNF).

\Tpagebreak
\begin{defn}[Mapping Between Formulas and Classical Formulas]
  For NHNNFs $A$ define the classical NNF formula $\tr(A)$, and for classical
  NNF formulas $F$ define the NHNNF $\rt(F)$ as follows.
\[
\begin{array}{rcl}
  \tr(p) & \eqdef & p\h\\
  \tr(\lnot p) & \eqdef & \lnot p\t\\
  \tr(\lnot \lnot p) & \eqdef & p\t\\
  \tr(\nh(p)) & \eqdef & \lnot p\h\\
  \tr(\false) & \eqdef & \false\\
  \tr(\true) & \eqdef & \true\\
  \tr(A \land B) & \eqdef & \tr(A) \land \tr(B)\\
  \tr(A \lor B) & \eqdef & \tr(A) \lor \tr(B)\\
\end{array}
\hspace{2em}
\begin{array}{rcl}
  \rt(p\h) & \eqdef & p\\
  \rt(\lnot p\t) & \eqdef & \lnot p\\
  \rt(p\t) & \eqdef & \lnot \lnot p\\
  \rt(\lnot p\h) & \eqdef & \nh(p)\\
  \rt(\false) & \eqdef & \false\\
  \rt(\true) & \eqdef & \true\\
  \rt(F \land G) & \eqdef & \rt(F) \land \rt(G)\\
  \rt(F \lor G) & \eqdef & \rt(F) \lor \rt(G)\\
\end{array}
\]
\end{defn}

Vocabularies are preserved by these translation in the following sense.
\begin{prop}
  \subprop{prop-voc-tr}
  $\voc(\tr(A)) = \voc(A)$.

  \subprop{prop-voc-rt}
  $\voc(\rt(F)) = \voc(F)$.
\end{prop}

\begin{proof}
  Immediate from the definitions of $\tr$ and $\rt$.
\end{proof}

The following proposition relates the syntactic formula translations $\tr,\rt$
with semantic properties, based on the conversions $\cl$ and $\lc$ between
three-valued and classical interpretations.

\begin{prop}
  \label{prop-ch-tr-rt}
  \subprop{prop-ch-tr}
  If $\CI \mods \CONS_{\tr(A)}$, then ($\CI \mods \tr(A)$ iff $\val(\lc(\CI), A) = 1$).

  \subprop{prop-ch-rt}
  If $\CI \mods \CONS_F$, then ($\CI \mods F$ iff $\val(\lc(\CI), \rt(F)) = 1$).
  
  \subprop{prop-hc-tr}
  $\cl(\HI) \mods \tr(A)\;$ iff $\;\val(\HI, A) = 1$.
  
  \subprop{prop-hc-rt}
  $\cl(\HI) \mods F\;$ iff $\;\val(\HI, \rt(F)) = 1$.

  \subprop{prop-entailsone-tr}
  If $A \entailsone B$, then $\tr(A) \entailscons \tr(B)$.

  \subprop{prop-equivone-tr}
  If $A \equivone B$, then $\tr(A) \equivcons \tr(B)$.

  \subprop{prop-entailscons-rt}  
  If $F \entailscons G$, then $\rt(F) \entailsone \rt(G)$.

  \subprop{prop-equivcons-rt}
  If $F \equivcons G$, then $\rt(F) \equivone \rt(G)$.
  
  \subprop{prop-rttr}
  $\rt(\tr(A)) \equivone A$.
  
  \subprop{prop-trrt}
  $\tr(\rt(F)) \equivcons F$.
    
\end{prop}
\begin{proof}%

  (\ref{prop-ch-tr}) By induction on the structure of $A$. Assume $I \mods
  \CONS_{\tr(A)}$. The base cases for literals and truth value constants can
  be shown as follows.
  \begin{itemize}
    \item $\CI \mods \tr(p)$ iff $\CI \mods p\h$ iff $\CI \mods p\h \land p\t$ iff
      $\xdirect{\lc(\CI)}{p} = 1$ iff $\xval(\lc(\CI), p) = 1$.
      
    \item $\CI \mods \tr(\lnot p)$ iff $\CI \mods \lnot p\t$ iff $\CI \mods \lnot
      p\h \land \lnot p\t$ iff $\xdirect{\lc(\CI)}{p} = 0$ iff
      $\xval(\lc(\CI), \lnot p) = 1$.

    \item $\CI \mods \tr(\lnot \lnot p)$ iff $\CI \mods p\t$ iff
      ($\CI \mods \lnot p\h \land p\t$ or $\CI \mods p\h \land p\t$)
      iff ($\xdirect{\lc(\CI)}{p} = 0.5$ or $\xdirect{\lc(\CI)}{p} = 1$)
      iff $\xval(\lc(\CI), \lnot \lnot p) = 1$.

    \item $\CI \mods \tr(\nh(p))$ iff $\CI \mods \lnot p\h$ iff ($\CI \mods \lnot
      p\h \land \lnot p\t$ or $\CI \mods \lnot p\h \land p\t$) iff
      ($\xdirect{\lc(\CI)}{p} = 0$ or $\xdirect{\lc(\CI)}{p} = 0.5$) iff
      $\xval(\lc(\CI), \nh(p)) = 1$.

    \item $\CI \mods \tr(\false)$ iff $\CI \mods \false$ iff $\xval(\lc(\CI),
      \false ) = 1$. This holds since $\CI \not \mods \false$ and
      $\xval(\lc(\CI), \false ) = 0$.

    \item  $\CI \mods
      \tr(\true)$ iff $\CI \mods \true$ iff $\xval(\lc(\CI), \true) = 1$.
      This holds since $\CI \mods \true$ and $\xval(\lc(\CI), \true ) = 1$.
  \end{itemize}
  The induction step, for $\land$ and $\lor$, can be shown as follows.
  \begin{itemize}
  \item $\CI \mods \tr(A \land B)$ iff $\CI \mods \tr(A) \land \tr(B)$ iff ($\CI
    \mods \tr(A)$ and $\CI \mods \tr(B)$) iff, by the induction hypothesis,
    ($\xval(\lc(\CI), A) = 1$ and $\xval(\lc(\CI), B) = 1$) iff
    $\xval(\lc(\CI), A \land B) = 1$.
  \item
    $\CI \mods \tr(A \lor B)$ iff $\CI \mods \tr(A) \lor \tr(B)$ iff ($\CI \mods
    \tr(A)$ or $\CI \mods \tr(B)$) iff, by the induction hypothesis,
    ($\xval(\lc(\CI), A) = 1$ or $\xval(\lc(\CI), B) = 1$) iff
    $\xval(\lc(\CI), A \lor B) = 1$.\qed
  \end{itemize}

  (\ref{prop-ch-rt}) By induction on the structure of $F$. Assume $I \mods
  \CONS_{F}$. The base cases for literals and truth value constants can
  be shown as follows.
  \begin{itemize}
    \item $\CI \mods p\h$ iff $\CI \mods p\h \land p\t$ iff
      $\xdirect{\lc(\CI)}{p} = 1$ iff $\xval(\lc(\CI), \rt(p\h)) = 1$.
      
    \item $\CI \mods \lnot p\t$ iff $\CI \mods \lnot p\h \land \lnot p\t$ iff
      $\xdirect{\lc(\CI)}{p} = 0$ iff $\xval(\lc(\CI), \lnot p) = 1$ iff
      \linebreak $\xval(\lc(\CI), \rt(\lnot p\t)) = 1$.

    \item $\CI \mods p\t$ iff
      ($\CI \mods \lnot p\h \land p\t$ or $\CI \mods p\h \land p\t$)
      iff ($\xdirect{\lc(\CI)}{p} = 0.5$ or $\xdirect{\lc(\CI)}{p} = 1$)
      iff $\xval(\lc(\CI), \lnot \lnot p) = 1$
      iff $\xval(\lc(\CI), \rt(p\t)) = 1$.

    \item $\CI \mods \lnot p\h$ iff ($\CI \mods \lnot p\h \land \lnot p\t$ or $\CI
      \mods \lnot p\h \land p\t$) iff ($\xdirect{\lc(\CI)}{p} = 0$ or
      $\xdirect{\lc(\CI)}{p} = 0.5$) iff $\xval(\lc(\CI), \nh(p)) = 1$ iff
      $\xval(\lc(\CI), \rt(p\h)) = 1$.

    \item $\CI \mods \false$ iff $\xval(\lc(\CI), \false ) = 1$ iff
      $\xval(\lc(\CI), \rt(\false)) = 1$. This holds since $\CI \not \mods
      \false$ and $\xval(\lc(\CI), \false ) = 0$.

    \item $\CI \mods \true$ iff $\xval(\lc(\CI), \true) = 1$ iff
      $\xval(\lc(\CI), \rt(\true)) = 1$. This holds since $\CI \mods \true$
      and $\xval(\lc(\CI), \true ) = 1$.
  \end{itemize}
  The induction step, for $\land$ and $\lor$, can be shown as follows.
  \begin{itemize}
  \item $\CI \mods F \land G$ iff ($\CI \mods F$ and $\CI \mods G$) iff, by the
    induction hypothesis, ($\xval(\lc(\CI), \rt(F) = 1$ and
    $\xval(\lc(\CI), \rt(G)) = 1$) iff
    $\xval(\lc(\CI), \rt(F) \land \rt(G)) = 1$ iff
    $\xval(\lc(\CI), \rt(F \land G)) = 1$.
  \item $\CI \mods F \lor G$ iff ($\CI \mods F$ or $\CI \mods G$) iff, by the
    induction hypothesis,\linebreak ($\xval(\lc(\CI), \rt(F) = 1$ or
    $\xval(\lc(\CI), \rt(G)) = 1$) iff
    $\xval(\lc(\CI), \rt(F) \lor \rt(G)) = 1$ iff
    $\xval(\lc(\CI), \rt(F \lor G)) = 1$.\qed
  \end{itemize}

  (\ref{prop-hc-tr}) Follows from Props.~\ref{prop-ch-tr}, \ref{prop-ch-cons},
  and~\ref{prop-ch-hc}. \qed

  \smallskip

  (\ref{prop-hc-rt}) Follows from Props.~\ref{prop-ch-rt},
  \ref{prop-ch-cons}, and~\ref{prop-ch-hc}. \qed

  \smallskip
  \Rpagebreak
  (\ref{prop-entailsone-tr})\prlReset{prpet}%
  Can be shown in the following steps.

  \smallskip
  \noindent
  \begin{tabular}{L{1.3em}@{\hspace{0.5em}}L{20em}@{\hspace{1em}}l}
    \prl{pet1} & $A \entailsone B$. & assumption\\
    \prl{pet2} & $\CI \mods \CONS_{\tr(A),\tr(B)} \land \tr(A)$. & assumption\\
    \prl{pet4} & $\xval(\lc(\CI), A) = 1$. &
    by \pref{pet2} and Prop.~\ref{prop-ch-tr}\\
    \prl{pet6} & $\xval(\lc(\CI), B) = 1$. &  by \pref{pet4} and \pref{pet1}\\
    \prl{pet7} & $\CI \mods \tr(B)$. & by \pref{pet6}, \pref{pet2} and Prop.~\ref{prop-ch-tr}
  \end{tabular}

  \smallskip
  
  (\ref{prop-equivone-tr})
  Follows from Props.~\ref{prop-entailsone-tr} and~\ref{prop-equivone-entailsone}.\qed

  \smallskip

  (\ref{prop-entailscons-rt})
  \prlReset{prpec}%
  Can be shown in the following
  steps.
  
  \smallskip
  \noindent
  \begin{tabular}{L{1.3em}@{\hspace{0.5em}}L{20em}@{\hspace{1em}}l}  
    \prl{pec1} & $F \entailscons G$. & assumption\\
    \prl{pec2} & $\xval(\HI, \rt(F)) = 1$. & assumption\\
    \prl{pec3} & $\cl(\HI) \mods F$. & by \pref{pec2} and Prop.~\ref{prop-hc-rt}\\
    \prl{pec4} & $\cl(\HI) \mods G$. & by \pref{pec3}, \pref{pec1} and Prop.~\ref{prop-ch-cons}\\
    \prl{pec5} & $\xval(\HI, \rt(G)) = 1$. & by \pref{pec4} and, Prop.~\ref{prop-hc-rt}
  \end{tabular}

  \smallskip

  (\ref{prop-equivcons-rt})
  Follows from Props.~\ref{prop-entailscons-rt}
  and~\ref{prop-equivone-entailsone}.
  \qed

  \smallskip

  \Tpagebreak
  (\ref{prop-rttr}) Can be shown in the following steps.

  \smallskip

  \noindent
  $\begin{array}{X{1.12em}@{\hspace{0.5em}}X{20em}@{\hspace{1em}}l}
    & \xval(\HI, \rt(\tr(A))) = 1 \\
    \text{iff} & \cl(\HI) \entails \tr(A)
    & \text{by Prop.~\ref{prop-hc-rt}}\\
    \text{iff} & \xval(\lc(\cl(\HI)), A) = 1 & \text{by
  Props.~\ref{prop-ch-tr} and~\ref{prop-ch-cons}}\\
    \text{iff} & \xval(\HI, A) = 1. &  \text{by Prop.~\ref{prop-ch-hc}}.\\
  \end{array}$
  \qed

  \smallskip
  
  (\ref{prop-trrt}) 
  Assuming $\CI \mods \CONS$, the following
  equivalences hold:

  \smallskip

  \noindent
  $\begin{array}{X{1.12em}@{\hspace{0.5em}}X{20em}@{\hspace{1em}}l}
    & \CI \mods \tr(\rt(F))\\
    \text{iff} & \cl(\lc(\CI)) \mods \tr(\rt(F))
    & \text{by Prop.~\ref{prop-hc-ch}, since } \CI \mods \CONS\\
    \text{iff} & \xval(\lc(\CI), \rt(F)) = 1
    & \text{by Prop.~\ref{prop-hc-tr}}\\
    \text{iff} & \CI \mods F. & \text{by Prop.~\ref{prop-ch-rt}, since }
    \CI \mods \CONS
  \end{array}$

  \smallskip
  Thus, we have shown that if $\CI \mods \CONS$, then ($\CI \mods \tr(\rt(F))$
  iff $\CI \mods F$). This holds also if we restrict the precondition $\CI
  \mods \CONS$ to atoms occurring in $\tr(\rt(F))$ or in $F$. We obtain that
  if $\CI \mods \CONS_{\tr(\rt(F)), F} $, then ($\CI \mods \tr(\rt(F))$ iff
  $\CI \mods F$), i.e., the proposition statement $\tr(\rt(F)) \equivcons
  F$.\qed
\end{proof}

The following proposition gives a syntactic precondition under which
Proposition~\ref{prop-entailscons-rt} strengthens to conclude plain
entailment, not just 1-entailment.

\begin{prop}
  \label{prop-dnf-tautred}
  If $F \entailscons G$, then there exists an $F'$ such that $F' \equivcons
  F$, $\voc(F') \subseteq \voc(F)$ and $\rt(F') \entails \rt(G)$. Moreover, if
  $F'$ is in DNF with no contradicting conjunctive clauses (i.e., no
  conjunctive clause contains a classical atom and its negation) such that $F'
  \equivcons F$ and $\voc(F') \subseteq \voc(F)$, then $F'$ meets the stated
  requirements.
\end{prop}

\begin{proof}
  Assume $F \entailscons G$ and that $F' \equivcons F$. By
  Prop.~\ref{prop-entailscons-rt} this implies $\rt(F') \entailsone \rt(G)$.
  It remains to show that if $\val(\HI, \rt(F')) = 0.5$, then $\val(\HI,
  \rt(G)) \geq 0.5$. Assume that $F'$ is in DNF with no contradicting
  conjunctive clauses. If $\val(\HI, \rt(F)) = 0.5$, then there must be a
  conjunctive clause $C$ in $F'$ such that $\val(\HI, \rt(C)) = 0.5$. This
  implies that there are atomic literals $p\h_i$ in $C$ with
  $\xdirect{\HI}{p_i}=0.5$, for $i \in \{1,\ldots,n\}$ with $n > 0$.
  Membership of both $p\h$ and $\lnot p\t$ in $C$ would imply that the value
  of $\rt(C)$ is under all interpretations 0. Hence, none of the $\lnot
  p\t_i$, for $i \in \{1,\ldots,n\}$, can be a literal in $C$. Let $\HJ$ be
  like $\HI$ except that it assigns $1$ to all $p_i$, for $i \in
  \{1,\ldots,n\}$. Then $\xval(\HJ, \rt(C)) = 1$, and thus $\xval(\HJ,
  \rt(F')) = 1$. Since $\rt(F') \entailsone \rt(G)$, this implies $\xval(\HJ,
  \rt(G))$. By construction with $\rt$, formula $G$ is NHNNF, and thus by
  Prop.~\ref{prop-downclosed-nh} down-closed (Def.~\ref{def-down-closed}).
  Since $\HI < \HJ$ it follows that $\val(\HI, G) \geq 0.5$.
\end{proof}

Some examples illustrate the mapping between NHNNF and classical formulas with
$\tr$ and $\rt$.

\begin{examp}[Classical Encoding of NHNNF]
  \subexamp{examp-trrt-one}
  Let $A = \fp \lor \lnot \fp$ and let $F = \fp\h \lor \lnot \fp\t$. Then
  \[
  \begin{array}{l}
  \tr(A) \; = \; F.\\
  A = \rt(F).\\
  F \; \equivcons \; (\fp\h \land \fp\t) \lor (\lnot \fp\h \land \lnot \fp\t).\\  
  \rt(((\fp\h \land \fp\t) \lor (\lnot \fp\h \land \lnot \fp\t))) \; = \;
  (\fp \land \lnot \lnot \fp) \lor (\nh(\fp) \land
  \lnot \fp) \equiv A.
  \end{array}\]

  \smallskip
  \subexamp{examp-trrt-two} Let $A = \fp \land \nh(\fp)$.
  The following table shows the truth value of $A$ depending on the truth
  value of $\fp$.
  \[\begin{array}{c@{\hspace{1em}}c}
    \fp & A\\\midrule
    0        & 0\\
    0.5      & 0.5\\
    1        & 0
  \end{array}\]
  While $A \not \equiv \false$, it holds that $A \equivone \false$. Now, let
  $F = \fp\h \land \lnot \fp\h$. Then
  \[
  \begin{array}{l}
    \tr(A) \; = \; F \; \equiv \; \false.\\
    \rt(F) = A.\\
    \rt(\false) = \false.
  \end{array}
  \]

  \smallskip
  \subexamp{examp-rule}
  Consider the following three formulas:
  \[
  \begin{array}{lcl}
    A & = & (\fp \land \lnot \fq) \imp (\fr \lor \lnot \fs),\\
    A' & = & (\nh(\fp)\lor\lnot \lnot \fq\lor\fr\lor\lnot \fs) \land (\lnot \fp\lor\lnot
    \lnot \fq\lor\lnot \lnot \fr\lor\lnot \fs),\\
    A'' & = & \lnot \fp \lor
  \lnot \lnot \fq\lor \fr \lor \lnot \fs \lor (\nh(\fp) \land \lnot \lnot
  \fr).
  \end{array}
  \]
  All three are equivalent: $A \equiv A' \equiv A''$. Formula $A$ is HT, while
  $A'$ and $A''$ are NHNNF, specifically NHCNF and NHDNF, respectively.
  It holds that
  \[
  \begin{array}{lcl}
  \tr(A') & = & (\lnot
  \fp\h\lor\fq\t\lor\fr\h\lor\lnot \fs\t) \land (\lnot
  \fp\t\lor\fq\t\lor\fr\t\lor\lnot \fs\t).\\
  \tr(A'') & = & \lnot \fp\t\lor\fq\t\lor\fr\h\lor\lnot
  \fs\t\lor (\lnot \fp\h \land \fr\t).
  \end{array}
  \]
  If $A$ is viewed as a rule, then $\tr(A')$ yields the familiar
  classical encoding of a rule for testing strong equivalence, e.g.,
  \citep{lin:equivalence:2002}. This observation generalizes to logic programs
  as a conjunction of rules with an arbitrary number of atoms and negated
  atoms in the body and in the head.
\end{examp}

Propositions~\ref{prop-equivone-tr} and~\ref{prop-equivcons-rt} show that our
encoding/decoding of NHNNF formulas in classical logic via $\tr$ and $\rt$
preserves 1-equivalence ($\equivone$) of the NHNNF formula by preserving
equivalence under $\CONS$ ($\equivcons$) of the classical formula.
Obviously equivalence-preserving simplifications for classical formulas (such
as, for CNF, the well-known removal of tautological clauses, removal of
subsumed clauses, or subsumption resolution, and for DNF the dual analogues)
also preserve equivalence under $\CONS$, and may thus be applied without
restriction to classical formulas that encode a NHNNF. Moreover, also
simplifications that utilize the weaker requirement of equivalence under
$\CONS$ can be applied. For CNF and DNF such simplifications can based on the
following proposition.
\begin{prop}\label{prop-simp-classical}%

  \smallskip
  
{\centering $\prlpReset{sc}{SC~}%
\begin{array}{K@{\hspace{1em}}r@{\hspace{1em}}c@{\hspace{1em}}l}
\prlp{sc1} & p\h \lor p\t & \equivcons & p\t.\\
\prlp{sc2} & \lnot p\h \lor \lnot p\t & \equivcons & \lnot p\h.\\
\prlp{sc3} & \lnot p\h \lor p\t & \equivcons & \true.\\
\end{array}
\hspace{3em}
\prlpReset{sd}{SD~}  
\begin{array}{K@{\hspace{1em}}r@{\hspace{1em}}c@{\hspace{1em}}l}
\prlp{sd1} & p\h \land p\t & \equivcons & p\h.\\
\prlp{sd2} & \lnot p\h \land \lnot p\t & \equivcons & \lnot p\t.\\
\prlp{sd3}  & p\h \land \lnot p\t & \equivcons & \false.\\
\end{array}$\par}
\end{prop}

\begin{proof}
  Easy to see.
\end{proof}

A convenient way to utilize \scref{sc1} and \scref{sc2} for CNF simplification
on the basis of equivalence-preserving conventional CNF simplifications is
provided by the following workflow: Extend the clauses by rewriting with
\scref{sc1} and \scref{sc2} applied from right to left; perform conventional
equivalence-preserving CNF simplifications; shorten the resulting clauses by
rewriting with \scref{sc1} and \scref{sc2}, now applied from left to right.
Equivalence~\scref{sc3} is not required in this workflow, as its effect would
be obtained by conventional elimination of tautological clauses on the
expanded clauses. For DNF simplification, \sdref{sd1} and \sdref{sd2} can be
utilized analogously.

\section{Interpolation in HT by Layered Constructions}
\label{sec-interpol}

We develop Craig interpolation, right-uniform interpolation and left-uniform
interpolation for HT, proceeding in three layers, with interpolation theorems
that state an interpolant construction in terms of an interpolant at the next
lower layer.
The base layer is interpolation in classical propositional logic, which is
well known and offers several methods for constructing interpolants
\citep{taci:chapter:propositional}, so that for this layer we just fix
definitions of \name{interpolant} but do not provide interpolation theorems.
The middle layer is interpolation in NHNNF and the top layer is interpolation
in HT. Our notions of interpolant for NHNNF are (with one exception) with
respect to 1-entailment. In the classical layer this corresponds to entailment
relativized by $\CONS$ (i.e., $\entailscons$), and for HT it is equivalent to
plain entailment.

Each of our HT interpolation theorems specifies a construction in terms of an
NHNNF interpolant, which in turn is specified by an NHNNF interpolation
theorem as a construction in terms of an interpolant for classical logic. All
involved constructions can be easily implemented, so that our layered approach
specifies a method to implement HT interpolation on the basis of existing
tools for interpolation in classical logic.

\subsection{Interpolation in Classical Logic}

Interpolants for the three considered forms of interpolation in classical
propositional logic can be defined as follows.

\Rpagebreak
\begin{defn}[Notions of Interpolant for Classical Logic]
  \subdef{def-classical-ci}
  If $F \entails H$, then a \defname{classical Craig interpolant for $F, H$} is a
  $G$ such that
  \begin{enumerate}
  \item $F \entails G$,
  \item $G \entails H$,
  \item $\vocht(G) \subseteq \vocht(F) \cap \vocht(H)$.
  \end{enumerate}

  \smallskip
  \subdef{def-classical-rui}
  If $S \subseteq \voc(F)$, then a \defname{classical right-uniform $S$-interpolant for
    $F$} is a $G$ such that
  \begin{enumerate}
  \item $F \entails G$,
  \item $\vocht(G) \subseteq S$,
  \item If $F \entails H$ and $\vocht(H) \subseteq S$, then $G \entails H$.
  \end{enumerate}

  \subdef{def-classical-lui}
  If $S \subseteq \voc(F)$, then a \defname{classical left-uniform $S$-interpolant for
    $F$} is a $G$ such that
  \begin{enumerate}
  \item $G \entails F$,
  \item $\vocht(G) \subseteq S$,
  \item If $H \entails F$ and $\vocht(H) \subseteq S$, then $H \entails G$.
  \end{enumerate}    
\end{defn}

In classical propositional logic, and also more generally in classical
first-order logic (where the vocabulary contains predicate symbols, function
symbols and free variables), if $F \entails H$, then there exists a Craig
interpolant for $F,H$ \citep{craig:linear,craig:uses}. Moreover, Craig
interpolants can be constructed from proofs of $F \entails H$ in suitable
calculi with a variety of methods
\citep{taci:chapter:propositional,taci:chapter:firstorder,taci:chapter:automated}.

Uniform interpolants in classical logic are semantically unique:

\begin{prop}
  \label{prop-classical-unique}
  \subprop{prop-classical-unique-rui}
  If $S \subseteq F$ and $G, G'$ are both classical
  right-uniform $S$-interpolants for $F$, then $G \equiv G'$.

  \subprop{prop-classical-unique-lui} If $S \subseteq F$ and $G, G'$ are both
  classical left-uniform $S$-interpolants for $F$, then $G \equiv G'$.
\end{prop}

\begin{proof}
  Easy to see from the respective definitions, Defs.~\ref{def-classical-rui}
  and~\ref{def-classical-lui}.
\end{proof}

By Proposition~\ref{prop-classical-unique}, we may speak of \name{the}
classical right-uniform and \name{the} classical left-uniform $S$-interpolant.
Moreover, if $\{p_1,\ldots,p_n\} = \vocht(F) \setminus S$, the classical
right-uniform $S$-inter\-po\-lant for $F$ is equivalent to the quantified
Boolean formula (QBF) $\exists p_1\, \ldots \exists p_n\, F$ and the classical
left-uniform $S$-interpolant to the QBF $\forall p_1\, \ldots \forall p_n\,
F$.

Boolean quantification over atoms of propositional formulas is a special case
of predicate quantification. From this point of view, computing uniform
interpolants is \name{second-order quantifier elimination (SOQE)}
\citep{soqe:book:2008,taci:chapter:automated}. That is, computing for a given
formula with second-order quantifiers an equivalent formula without the
second-order quantifiers, i.e., in our case a formula of classical
propositional logic. A method to perform SOQE on QBF for the price of an
exponential increase of formula size is expanding quantifiers, innermost
first: $\exists p\, F \equiv F[p \mapsto \true] \lor F[p \mapsto \false]$, and
$\forall p\, F \equiv F[p \mapsto \true] \land F[p \mapsto \false]$, where
$F[p \mapsto \true]$ ($F[p \mapsto \false]$, respectively) denotes $F$ with
all occurrences of $p$ replaced by the truth value constant $\true$ ($\false$,
respectively). On the basis of first-order logic, SOQE is not guaranteed to
succeed in general. Nevertheless, automated reasoning methods for SOQE on the
basis of classical first-order logic \citep{soqe:book:2008} succeed for
specific formula classes or application problems.

In classical logic, either of both predicate quantifiers can be expressed in
terms of the other: $\exists p\, F \equiv \lnot \forall p\, \lnot F$ and
$\forall p\, F \equiv \lnot \exists p\, \lnot F$. Hence, also classical
left-uniform interpolation can be expressed in terms of classical
right-uniform interpolation. Since this does not hold in general for
non-classical logics, in particular not for HT, we have to treat right- and
left-uniform interpolation independently.

\subsection{Interpolation in NHNNF}

We now define notions of interpolants in NHNNF for the three considered forms
of interpolation, for the purpose of mediating between interpolation in
classical logic and interpolation in HT. The NHNNF interpolants are based on
1-entailment, except for right-uniform interpolation, where we also give a
second variation that involves the stronger plain entailment. As we will see
in Section~\ref{sec-rui-ht}, both variations result in slightly different
construction methods for right-uniform HT interpolants.

\Tpagebreak
\begin{defn}[Notions of Interpolant for NHNNF]
  \label{def-ipol-nh}
  \subdef{def-nh-ci}
  If $A, C$ are NHNNF and $A \entails_1 C$, then
  an \defname{NHNNF Craig interpolant} for $A, C$ is an NHNNF
  $B$ such that
  \begin{enumerate}
  \item $A \entails_1 B$,
  \item $B \entails_1 C$,
  \item $\voc(B) \subseteq \voc(A) \cap \voc(C)$.
  \end{enumerate}

  \subdef{def-nh-rui}  
  If $A$ is NHNNF and $S \subseteq \voc(A)$, then a \defname{right-uniform
    NHNNF $S$-interpolant for $A$} is an NHNNF $B$ such that
  \begin{enumerate}
  \item $A \entails_1 B$,
  \item $\voc(B) \subseteq S$,
  \item If $C$ is NHNNF, $A \entails_1 C$ and $\voc(C) \subseteq S$, then $B
    \entails_1 C$.
  \end{enumerate}

  \subdef{def-nh-rui-strong}  
  If $A$ is NHNNF and $S \subseteq \voc(A)$, then a \defname{strong right-uniform
    NHNNF $S$-interpolant for $A$} is an NHNNF $B$ such that
  \begin{enumerate}
  \item $A \entails_1 B$,
  \item $\voc(B) \subseteq S$,
  \item If $C$ is NHNNF, $A \entails_1 C$ and $\voc(C) \subseteq S$, then $B
    \entails C$.
  \end{enumerate}

  \subdef{def-nh-lui}  
  If $A$ is NHNNF and $S \subseteq \voc(A)$, then a \defname{left-uniform
    NHNNF $S$-interpolant for $A$} is an NHNNF $B$ such that
  \begin{enumerate}
  \item $B \entails_1 A$,
  \item $\voc(B) \subseteq S$,
  \item If $C$ is NHNNF, $C \entails_1 A$ and $\voc(C) \subseteq S$, then $C
    \entails_1 B$.
  \end{enumerate}
\end{defn}

Uniform-right NHNNF interpolants and uniform-left NHNNF interpolants are
semantically unique up to 1-equivalence, while \emph{strong} uniform-right
NHNNF interpolants semantically unique:

\Rpagebreak

\begin{prop}
  \subprop{prop-nhnnf-unique-rui} If $A$ is NHNNF, $S \subseteq A$ and
  $B, B'$ are both right-uniform NHNNF $S$-interpolants for $A$, then $B
  \equiv_1 B'$.

  \subprop{prop-nhnnf-unique-rui-equiv} If $A$ is NHNNF, $S \subseteq A$ and
  $B, B'$ are both strong right-uniform NHNNF $S$-interpolants for $A$, then
  $B \equiv B'$.

  \subprop{prop-nhnnf-unique-lui} If $A$ is NHNNF, $S \subseteq A$ and $B, B'$
  are both left-uniform NHNNF $S$-interpolants for $A$, then $B \equiv_1 B'$.
\end{prop}

\begin{proof}
  Easy to see from the respective definitions, Defs.~\ref{def-nh-rui},
  \ref{def-nh-rui-strong} and~\ref{def-nh-lui}.
\end{proof}

By Proposition~\ref{prop-nhnnf-unique-rui-equiv}, we may speak of \name{the}
strong right-uniform NHNNF $S$-interpolant.
The following theorems claim, for each of the four forms considered in
Definition~\ref{def-ipol-nh}, the existence of NHNNF interpolants by giving a
construction of an interpolant in terms of an interpolant for classical logic.

\Tpagebreak
\begin{thm}[Interpolation in NHNNF]
  \subthm{thm-nh-ci} Let $A, C$ be as in Definition~\ref{def-nh-ci}. If $G'$
  is a classical Craig interpolant (Definition~\ref{def-classical-ci}) for
  \vspace{-5pt}
  \[(\CONS_{\tr(A)} \land \tr(A)),\; (\lnot \CONS_{\tr(C)} \lor \tr(C)),\]
  and $G$ is in NNF, $G \equivcons G'$, and $\voc(G) \subseteq \voc(G')$, then
  $B = \rt(G)$ is an NHNNF Craig interpolant (Definition~\ref{def-nh-ci}) for $A,C$.

  \smallskip  
  \subthm{thm-nh-rui} Let $A, S$ be as in Definition~\ref{def-nh-rui} and let $S' =
  \{p\h \mid p \in S\} \cup \{p\t \mid p \in S\}$. If $G'$ is a classical
  right-uniform $S'$-interpolant (Definition~\ref{def-classical-rui}) for
  \[\CONS_{\tr(A)} \land \tr(A),\]
  and $G$ is in NNF, $G \equivcons G'$, and $\voc(G) \subseteq \voc(G')$, then
  $B = \rt(G)$ is a right-uniform NHNNF $S$-interpolant
  (Definition~\ref{def-nh-rui}) for $A$.

  \smallskip
  \subthm{thm-nh-rui-strong} Let $A, S$ be as in Definition~\ref{def-nh-rui-strong}
  and let $S' = \{p\h \mid p \in S\} \cup \{p\t \mid p \in S\}$.
  If $G'$ is a classical
  right-uniform $S'$-interpolant (Definition~\ref{def-classical-rui}) for
  \[\CONS_{\tr(A)} \land \tr(A),\]
  and $G$ is in DNF with no contradicting conjunctive clauses, $G \equivcons G'$,
  and $\voc(G) \subseteq \voc(G')$, then $B = \rt(G)$ is a strong
  right-uniform NHNNF $S$-interpolant (Definition~\ref{def-nh-rui}) for~$A$.

  \smallskip
  \subthm{thm-nh-lui} Let $A, S$ be as in Definition~\ref{def-nh-lui} and let $S' =
  \{p\h \mid p \in S\} \cup \{p\t \mid p \in S\}$. If $G'$ is a classical
  left-uniform $S'$-interpolant (Definition~\ref{def-classical-lui}) for
  \[\lnot \CONS_{\tr(A)} \lor \tr(A),\]
  and $G$ is in NNF, $G \equivcons G'$, and $\voc(G) \subseteq \voc(G')$, then
  $B = \rt(G)$ is a left-uniform NHNNF $S$-interpolant (Definition~\ref{def-nh-lui})
  for $A$.
\end{thm}

\begin{proof}

  (Theorem~\ref{thm-nh-ci})  
  Can be shown in the following steps.
  \vspace{-5pt}
  
  \prlReset{prnhci}%
  \noindent
  \begin{longtable}[l]{r@{\hspace{0.5em}}L{23.5em}@{\hspace{1em}}l}
    \prl{1} & $A \entails_1 C$. & assumption\\
    \prl{2} & $\CONS_{\tr(A)} \land \tr(A) \entails G'.$ & assumption\\
    \prl{3} & $G' \entails \lnot \CONS_{\tr(C)} \lor \tr(C).$ & assumption\\
     \prl{4} & \multicolumn{2}{l}{$\vocht(G') \subseteq \vocht(\CONS_{\tr(A)} \land \tr(A)) \cap
       \vocht(\lnot \CONS_{\tr(C)} \lor \tr(C))$. assumption}\\
    \prl{Gsem} & $G \equivcons G'$. & assumption\\
    \prl{Gvoc} & $\voc(G) \subseteq \voc(G')$. & assumption\\
    \prl{5} & $\voc(G') \subseteq \voc(A) \cap \voc(C)$. &
    by \pref{4} and Prop.~\ref{prop-voc-tr}\\
    \prl{5G} & $\voc(G) \subseteq \voc(A) \cap \voc(C)$. &
    by \pref{5} and \pref{Gvoc}\\
    \prl{7} & $\tr(A) \entailscons G'$. &
    by \pref{5} and \pref{2}\\
    \prl{7G} & $\tr(A) \entailscons G$. &
    by \pref{7} and \pref{Gsem}\\
    \prl{71} & $\rt(\tr(A)) \entails_1 \rt(G)$. &
    by \pref{7G} and Prop.~\ref{prop-entailscons-rt}\\
    \prl{8} & $G' \entailscons \tr(C)$. &
    by \pref{5} and \pref{3}\\
    \prl{8G} & $G \entailscons \tr(C)$. &
    by \pref{8} and \pref{Gsem}\\
    \prl{81} & $\rt(G) \entails_1 \rt(\tr(C))$. &
    by \pref{8G} and Prop.~\ref{prop-entailscons-rt}\\
    \prl{i1} & $A \entails_1 \rt(G)$. &
    by \pref{71} and Prop.~\ref{prop-rttr}\\
    \prl{i1} & $\rt(G) \entails_1 C$. &
    by \pref{81} and Prop.~\ref{prop-rttr}\\    
    \prl{i3} & $\voc(\rt(G')) \subseteq \voc(A) \cap \voc(C)$. &
    by \pref{5G} and Prop.~\ref{prop-voc-rt}
  \end{longtable}

  \prlReset{prnhrui}%

  \smallskip
  (Theorem~\ref{thm-nh-rui})
  Can be shown in the following steps.

  \noindent
  \begin{longtable}[l]{r@{\hspace{0.5em}}L{23.5em}@{\hspace{1em}}l}
    \prl{1} & $S \subseteq \voc(A)$. & assumption\\
    \prl{2} & $A \entails_1 C$. & assumption\\
    \prl{3} & $\voc(C) \subseteq S$. & assumption\\
    \prl{4} & $\CONS_{\tr(A)} \land \tr(A) \entails G'$. & assumption\\
    \prl{5} & $\vocht(G') \subseteq S'$. & assumption\\
    \prl{6} & \multicolumn{2}{l}{If $\CONS_{\tr(A)} \land \tr(A) \entails H$ and
    $\vocht(H) \subseteq S'$,
    then $G' \entails H$. assumption}\\
    \prl{Gsem} & $G \equivcons G'$. & assumption\\
    \prl{Gvoc} & $\voc(G) \subseteq \voc(G')$. & assumption\\
    \prl{7} & $\voc(G') \subseteq S$. & by \pref{5}\\
    \prl{7G} & $\voc(G) \subseteq S$. & by \pref{7} and \pref{Gvoc}\\    
    \prl{8} & $\voc(G') \subseteq \voc(\tr(A))$. & by \pref{7}, \pref{1} and
    Prop.\ref{prop-voc-tr}\\
    \prl{9} & $\tr(A) \entailscons G'$. & by \pref{8} and \pref{4}\\
    \prl{9G} & $\tr(A) \entailscons G$. & by \pref{9} and \pref{Gsem}\\    
    \prl{10} & $\rt(\tr(A)) \entails_1 \rt(G)$. & by \pref{9G} and
    Prop.~\ref{prop-entailscons-rt}\\
    \prl{11} & $\tr(A) \entailscons \tr(C)$. & by
    \pref{2} and Prop.~\ref{prop-entailsone-tr}\\
    \prl{12} & $\CONS_{\tr(A)} \land \tr(A) \entails \tr(C)$. &
    by \pref{11}, \pref{3} and \pref{1}\\
    \prl{13} & $\vocht(\tr(C)) \subseteq S'$. & by \pref{3} and Prop.~\ref{prop-voc-tr}\\
    \prl{14} & $G' \entails \tr(C)$. & by \pref{6}, \pref{12} and \pref{13}\\
    \prl{14A} & $G' \entailscons \tr(C)$. & by \pref{14} and Prop.~\ref{prop-entails-entailscons}\\
    \prl{15} & $G \entailscons \tr(C)$. & by \pref{14A} and \pref{Gvoc}\\
    \prl{16} & $\rt(G) \entails_1 \rt(\tr(C))$. & by \pref{15} and Prop.~\ref{prop-entailscons-rt}\\
    \prl{i1} & $A \entails_1 \rt(G)$. & by \pref{10} and
    Prop.~\ref{prop-rttr}\\
    \prl{i2} & $\voc(\rt(G)) \subseteq S$. & by \pref{7G} and Prop.\ref{prop-voc-rt}.\\
    \prl{i3} & $\rt(G) \entails_1 C$. & by \pref{16} and Prop.~\ref{prop-rttr}
  \end{longtable}

  \smallskip
  \Rpagebreak
  
  (Theorem~\ref{thm-nh-rui-strong}) Can be shown in the same steps as
  Theorem~\ref{thm-nh-rui}, after replacing steps \pref{16} and \pref{i3} as
  follows.
  
  \noindent
  \begin{longtable}[l]{r@{\hspace{0.5em}}L{23.5em}@{\hspace{1em}}l}
    \pref{16} & $\rt(G) \entails \rt(\tr(C))$. & by \pref{15} and Prop.~\ref{prop-dnf-tautred}\\
    \pref{i3} & $\rt(G) \entails C$. & by \pref{16} and Prop.~\ref{prop-rttr}\\    
  \end{longtable}

  \smallskip

  (Theorem~\ref{thm-nh-lui})
  Can be shown in the following steps.

  \prlReset{prnhlui}%
  
  \noindent
  \begin{longtable}[l]{r@{\hspace{0.5em}}L{23.5em}@{\hspace{1em}}l}
    \prl{1} & $S \subseteq \voc(A)$. & assumption\\
    \prl{2} & $C \entails_1 A$. & assumption\\
    \prl{3} & $\voc(C) \subseteq S$. & assumption\\
    \prl{4} & $G' \entails \lnot \CONS_{\tr(A)} \lor \tr(A)$. & assumption\\
    \prl{5} & $\vocht(G') \subseteq S'$. & assumption\\
    \prl{6} & \multicolumn{2}{l}{If $H \entails \lnot \CONS_{\tr(A)} \lor \tr(A)$ and
    $\vocht(H) \subseteq S'$, then $H \entails G'$. assumption}\\
    \prl{Gsem} & $G \equivcons G'$. & assumption\\
    \prl{Gvoc} & $\voc(G) \subseteq \voc(G')$. & assumption\\
    \prl{7} & $\voc(G') \subseteq S$. & by \pref{5}\\
    \prl{7G} & $\voc(G) \subseteq S$. & by \pref{7} and \pref{Gvoc}\\    
    \prl{8} & $\voc(G') \subseteq \voc(\tr(A))$. & by \pref{7}, \pref{1} and
    Prop.\ref{prop-voc-tr}\\
    \prl{9} & $G' \entailscons \tr(A)$. & by \pref{8} and \pref{4}\\
    \prl{9G} & $G \entailscons \tr(A)$. & by \pref{9} and \pref{Gsem}\\    
    \prl{10} & $\rt(G) \entails_1 \rt(\tr(A))$. & by \pref{9G} and
    Prop.~\ref{prop-entailscons-rt}\\
    \prl{11} & $\tr(C) \entailscons \tr(A)$. & by
    \pref{2} and Prop.~\ref{prop-entailsone-tr}\\
    \prl{12} & $\tr(C) \entails \lnot \CONS_{\tr(A)} \lor \tr(A)$. &
    by \pref{11}, \pref{3} and \pref{1}\\
    \prl{13} & $\vocht(\tr(C)) \subseteq S'$. & by \pref{3} and Prop.~\ref{prop-voc-tr}\\
    \prl{14} & $\tr(C) \entails G'$. & by \pref{6}, \pref{12} and \pref{13}\\
    \prl{15} & $\tr(C) \entailscons G'$. & by \pref{14} and Prop.~\ref{prop-entails-entailscons}\\
    \prl{15G} & $\tr(C) \entailscons G$. & by \pref{15} and \pref{Gsem}\\
    \prl{16} & $\rt(\tr(C)) \entails_1 \rt(G)$. & by \pref{15G} and Prop.~\ref{prop-entailscons-rt}\\
    \prl{i1} & $\rt(G) \entails_1 A$. & by \pref{10} and
    Prop.~\ref{prop-rttr}\\
    \prl{i2} & $\voc(\rt(G)) \subseteq S$. & by \pref{7G} and Prop.\ref{prop-voc-rt}.\\
    \prl{i3} & $C \entails_1 \rt(G)$. & by \pref{16} and Prop.~\ref{prop-rttr}
  \end{longtable}
\end{proof}

\subsection{Craig Interpolation in HT}

For HT, the notion of \name{Craig interpolant} can be straightforwardly
defined as follows.

\begin{defn}[HT Craig Interpolant]
  \label{def-ht-ci}
  If $A, C$ are HT and $A \entails C$, then
  an \defname{HT Craig interpolant} for $A, C$ is an HT
  $B$ such that
  \begin{enumerate}
  \item $A \entails B$,
  \item $B \entails C$,
  \item $\voc(B) \subseteq \voc(A) \cap \voc(C)$.
  \end{enumerate}
\end{defn}

The following theorem gives a construction of an HT Craig interpolant in terms
of an NHNNF Craig interpolant and the $\NHtoHT$ formula transformation.

\begin{thm}[Craig Interpolation in HT]
  \label{thm-ht-ci}
  Let $A,C$ be as in Definition~\ref{def-ht-ci}. Let $A',C'$ be NHNNF such that $A'
  \equiv A$, $\voc(A') \subseteq \voc(A)$, $C' \equiv C$, and $\voc(C')
  \subseteq \voc(C)$. If $B'$ is an NHNNF Craig interpolant
  (Definition~\ref{def-nh-ci}) for $A',C'$, then $B = \NHtoHT(B')$ is an HT Craig
  interpolant (Definition~\ref{def-ht-ci}) for $A, C$.
\end{thm}

\begin{proof}
  We verify the three items of Def.~\ref{def-ht-ci}. By Def.~\ref{def-nh-ci}
  $A' \entails_1 B'$, hence $A \entails_1 B'$, which, by
  Theorem~\ref{thm-nhtoht} implies $A \entails B$ (item 1). By
  Def.~\ref{def-nh-ci} it holds that $B' \entails_1 C'$, hence by
  Prop.~\ref{prop-nhtoht-entails} $B \entails_1 C$, hence, since $B,C$ are HT
  by Prop.~\ref{prop-deduction-ht-ht} $B \entails C$ (item~2). By
  Def.~\ref{def-nh-ci} $\voc(B') \subseteq \voc(A') \cap \voc(C')$. With
  Prop.~\ref{prop-nhtoht-voc} it follows that $\voc(B) \subseteq \voc(A) \cap
  \voc(C)$ (item 3).
  \qed
\end{proof}

The following example illustrates the relationship of the underlying NHNNF
interpolation to the HT interpolant.

\begin{examp}[Craig Interpolation in HT]
  \label{examp-ht-ci}
  Let \[\begin{array}{ccc}
  A = \lnot \fp \land \fq &\text{ and let } &
  C = \fp \imp (\fr \lor \lnot \fr).
  \end{array}\]
  Both formulas are HT. Formula $A$ is also NHNNF. Formula $C$ can be
  converted to an equivalent NHNNF $C' = \nh(\fp) \lor \fr \lor \lnot \fr$ in
  the same vocabulary. The NHNNF $B' = \nh(\fp)$ is an NHNNF Craig interpolant
  for $A,C'$. However, $B'$ is not HT and not even SEMHT. Now, $B =
  \NHtoHT(B')$ is the HT $\lnot \fp$ and is an HT Craig interpolant for $A,C$,
  according to Theorem~\ref{thm-ht-ci}. The HT interpolant $B$ is strictly
  stronger than the NHNNF interpolant $B'$: $\lnot \fp \entails \nh(\fp)$ but
  $\nh(\fp) \not\entails \lnot \fp$, and even $\nh(\fp) \not\entails_1 \lnot
  \fp$. Figure~\ref{fig-examp-ht-ci} depicts the entailment relationships
  between the involved formulas.

  The formulas of the underlying classical layer to construct the NHNNF Craig
  interpolant $B'$ are as follows.
  \[
  \begin{array}{rcl}
    \tr(A) & = & \lnot \fp\t \land \fq\h.\\
    \tr(C') & = & \lnot \fp\h \lor \fr\h  \lor \lnot \fr\t.\\
    \CONS_{\tr(A)} & = & (\lnot \fp\h \lor \fp\t) \land (\lnot \fq\h \lor \fq\t).\\
    \CONS_{\tr(C')} & = & (\lnot \fp\h \lor \fp\t) \land (\lnot \fr\h \lor \fr\t).\\      
  \end{array}
  \]
  Each of $\lnot \fp\h$ and $\lnot \fp\t$ are classical Craig interpolants for
  $(\CONS_{\tr(A)} \land \tr(A))$, $(\lnot \CONS_{\tr(C')} \lor \tr(C'))$. The
  NHNNF Craig interpolants obtained from these classical interpolants are
  $\rt(\lnot \fp\h) = \nh(\fp) = B'$ and $\rt(\lnot \fp\t) = \lnot \fp$.
\end{examp}

\begin{figure}

  \fbox{%
    \begin{minipage}{\dimexpr\textwidth-2\fboxsep-2\fboxrule\relax}
      \centering
      \begin{tabular}{c@{\hspace{1em}}c@{\hspace{1em}}c@{\hspace{1em}}c@{\hspace{1em}}c@{\hspace{1em}}c@{\hspace{1em}}c}
        $\lnot \fp \land \fq$ & $\entails$ & $\nh(\fp)$ & $\entails$  & $\lnot \fp$
        & $\entails$ & $\fp \imp (\fr \lor \lnot \fr)$\\[1ex]
        && \textit{NHNNF} && \textit{HT}\\
        && \textit{interpolant} && \textit{interpolant}
      \end{tabular}
    \end{minipage}%
  }
\caption{Craig interpolation in HT: Entailment relationships between formulas of
  Example~\ref{examp-ht-ci}.}
\label{fig-examp-ht-ci}
\end{figure}

\prlpReset{e}{EQ~}\setcounter{prlabcounter}{42}%

An immediate application of Craig interpolation is the construction of
definitions, according to Beth definability \citep{beth:1953,craig:uses},
which applies in our three-valued setting. For all formulas (in the sense of
Sect.~\ref{sec-prelim}) $A,B,C$ it holds that
\prlpReset{e}{EQ~}\setcounter{prlabcounter}{41}
\begin{equation}
  \tag*{\prlp{underlyingbeth}}
\begin{array}{K@{\hspace{1em}}r@{\hspace{1em}}c@{\hspace{1em}}l}
  A \imp (B \equi C) & \equiv & ((A \land B) \imp C) \land (C \imp (A \imp B)),
\end{array}
\end{equation}
and also that $A \entails B$ iff $\valid A \imp B$
(Prop.~\ref{prop-entails-imp}). Assume
\label{page-beth-entailment}
\begin{equation}
  \tag{\textit{Definable}}
  \label{eq-definable}
  A \land B \entails A' \imp B',
\end{equation}
where $A',B'$ are $A,B$, respectively, with all atoms not in $S$
systematically replaced by fresh atoms. Then \name{$S$-definitions $C$} of $B$
within $A$, i.e., formulas $C$ such that $A \entails B \equi C$ and $\voc(C)
\subseteq S$, are exactly the Craig interpolants for
\[(A \land B),\; (A' \imp B').\]
Definability, i.e., the semantic relationship expressed by the entailment
(\ref{eq-definable}), can be tested by determining the validity of $(A \land
B) \imp (A' \imp B')$. If it fails, there cannot be an $S$-definition $C$ of
$B$ within $A$.

Craig interpolation in HT can be directly applied in this way to test
definability and construct definitions. From the view of logic programming,
the construction of definitions in HT is synthesis of logic programs with
respect to strong equivalence, as elaborated and illustrated with examples in
\citep{hw:2024}.

From the perspective of our Craig interpolation theorem for HT,
Theorem~\ref{thm-ht-ci}, the earlier constructions of Craig interpolants for
HT from \citep{hw:2024,cw:ht:2026} appear as follows: In \citep{hw:2024}, HT
interpolation is directly mapped into classical interpolation and performing
the equivalent to $\NHtoHT$ on classical formulas, skipping or ``inlining''
the mediator layer. In \citep{cw:ht:2026} there is no classical layer. A
sequent calculus that starts with the entailment of the two interpolated HT
formulas as root introduces in the proof the $\nh$ operator. This introduction
of $\nh$ is necessary to enable interpolant extraction with Maehara's method.
The extracted interpolant is an NHNNF formula that is subjected to $\NHtoHT$
to yield the HT interpolant.

\subsection{Right-Uniform Interpolation in HT}
\label{sec-rui-ht}

Like the notion of \name{Craig interpolant}, also the notion of
\name{right-uniform interpolant} can be straightforwardly defined for HT.

\begin{defn}[Right-Uniform HT Interpolant]
  \subdef{def-ht-rui}  
  If $A$ is HT and $S \subseteq \voc(A)$, then a \defname{right-uniform
    HT $S$-interpolant for $A$} is an HT $B$ such that
  \begin{enumerate}
  \item $A \entails B$,
  \item $\voc(B) \subseteq S$,
  \item If $C$ is HT, $A \entails C$ and $\voc(C) \subseteq S$, then $B
    \entails C$.
  \end{enumerate}
\end{defn}

Right-uniform HT interpolants are semantically unique:

\begin{prop}
  \label{prop-ht-rui-unique} If $A$ is HT, $S \subseteq A$ and $B,
  B'$ are both right-uniform HT $S$-interpolants for $A$, then $B \equiv B'$.
\end{prop}

\begin{proof}
  Easy to see from Def.~\ref{def-ht-rui}.
\end{proof}

By Proposition~\ref{prop-ht-rui-unique}, we may speak of \name{the}
right-uniform HT $S$-interpolant.
For right-uniform interpolation in HT we show two slightly different
construction paths, on the basis of a right-uniform NHNNF interpolant
(Definition~\ref{def-nh-rui}), and on the basis of the \name{strong} right-uniform
NHNNF interpolant (Definition~\ref{def-nh-rui-strong}). Each construction path is
now given as a theorem. Their differences will be discussed in
Example~\ref{examp-ht-rui-diverge}.

\begin{thm}[Right-Uniform Interpolation in HT]
  \label{thm-ht-rui}
  Let $A,S$ be as in Definition~\ref{def-ht-rui}. Let $A'$ be NHNNF such that $A'
  \equiv A$ and $\voc(A') \subseteq \voc(A)$. If $B'$ is a right-uniform NHNNF
  $S$-interpolant (Definition~\ref{def-nh-rui}) for $A'$, then $B = \NHtoHT(B')$ is
  the right-uniform HT $S$-interpolant (Definition~\ref{def-ht-rui}) for $A$.
  Moreover $B =\linebreak \NHtoHT(B') \equiv_1 B'$.
\end{thm}

\begin{proof}%
  We first verify the three items of Def.~\ref{def-ht-rui}. By
  Def.~\ref{def-nh-rui}, $A' \entails_1 B'$, hence $A \entails_1 B'$. By
  Theorem~\ref{thm-nhtoht}, this implies $A \entails B$ (item~1). By
  Def.~\ref{def-nh-rui}, $\voc(B') \subseteq S$. Hence, by
  Prop.~\ref{prop-nhtoht-voc} $\voc(B) \subseteq S$ (item~2). To show item~3,
  we assume $C$ is HT, $A \entails C$, and $\voc(C) \subseteq S$. Since $C$ is
  HT, by Prop.~\ref{prop-ht-semnhnnf}, there is an NHNNF $C'$ such that $C'
  \equiv C$ and $\voc(C) \subseteq S$. With
  Prop.~\ref{prop-entails-entailsone} and item~3 of Def.~\ref{def-nh-rui} we
  can conclude $B' \entails_1 C'$, and thus $B' \entails_1 C$. Since, by
  Prop.~\ref{prop-nhtoht-entails}, $B \entails B'$ it follows that $B
  \entails_1 C$. Since $B,C$ are HT, by Prop.~\ref{prop-deduction-ht-ht} this
  implies $B \entails C$, which concludes the proof of item~3 of
  Def.~\ref{def-ht-rui}.

  It remains to show the \name{moreover} claim at the end of the theorem
  statement. Since $B$ is HT, by Prop.~\ref{prop-ht-semnhnnf}, there is an
  NHNNF $B''$ such that $B'' \equiv B$ and $\voc(B'') \subseteq S$. With
  item~3 of (Def.~\ref{def-nh-rui}) we can conclude $B' \entails_1 B$. Since
  $B \entails B'$ it follows that $B \equiv_1 B'$. \qed
\end{proof}

\begin{thm}[Right-Uniform Interpolation in HT Via Strong NHNNF Interpolation]
  \label{thm-ht-rui-strong}
  Let $A,S$ be as in Definition~\ref{def-ht-rui}. Let $A'$ be NHNNF such that $A'
  \equiv A$ and $\voc(A') \subseteq \voc(A)$. If $B$ is the strong
  right-uniform NHNNF $S$-interpolant (Definition~\ref{def-nh-rui}) for $A'$, then
  $B$ is the right-uniform HT $S$-interpolant (Definition~\ref{def-ht-rui}) for $A$.
\end{thm}

\begin{proof}%
  By Theorem~\ref{thm-ht-rui}, if $B'$ is a right-uniform NHNNF
  $S$-interpolant (Def.~\ref{def-nh-rui}) for $A'$, then $B = \NHtoHT(B')$ is
  the right-uniform HT $S$-interpolant (Def.~\ref{def-ht-rui}) for $A$, and
  $\NHtoHT(B') \equiv_1 B'$. This holds also if $B'$ is the \emph{strong}
  right-uniform NHNNF $S$-interpolant for $A$. Moreover, in this case, with
  item~3 of (Def.~\ref{def-nh-rui-strong}) we can conclude $B' \entails B$.
  Since $B \entails B'$ it follows that $B \equiv B'$.\qed
\end{proof}

The following example demonstrates the interplay between the three layers in
right-uniform HT interpolation for a simple forgetting task.

\begin{examp}[Right-Uniform HT Interpolation: Through the Layers]
  \label{examp-rui-layers}
  Let \[\begin{array}{ccc}
  A = (\fp \imp \fq) \land (\fq \imp \fr) & \text{ and let } & S =
  \{\fp,\fr\}.\end{array}
  \]
  Converting $A$ into an equivalent NHCNF with equivalences from
  Table~\ref{tab-equivalences} yields
  \[A' = (\nh(\fp) \lor \fq) \land (\lnot \fp \lor \lnot \lnot \fq) \land
         (\nh(\fq) \lor \fr) \land (\lnot \fq \lor \lnot \lnot \fr).\]
  Its classical encoding is
  \[\tr(A') = (\lnot \fp\h \lor \fq\h) \land (\lnot \fp\t \lor \fq\t) \land
  (\lnot \fq\h \lor \fr\h) \land (\lnot \fq\t \lor \fr\t).\]
  The ``consistency condition'' for the vocabulary of $A'$ is
  \[\CONS_{A'} = (\lnot \fp\h \lor \fp\t) \land (\lnot \fq\h \lor \fq\t) \land
  (\lnot \fr\h \lor \fr\t).\]
  As classical right-uniform interpolant we obtain
  \[\exists \fq\h \exists \fq\t\, (\CONS_{A'} \land A') \equiv
  (\lnot \fp\h \lor \fp\t) \land
  (\lnot \fr\h \lor \fr\t) \land
  (\lnot \fp\h \lor \fr\h) \land
  (\lnot \fp\t \lor \fr\t) \land
  (\lnot \fp\h \lor \fr\t).\]
  Applying the rewritings suggested below
  Proposition~\ref{prop-simp-classical} to simplify this CNF while preserving
  $\equivcons$ gives
  \[G = (\lnot \fp\h \lor \fr\h) \land
  (\lnot \fp\t \lor \fr\t),\]
  which decodes into the right-uniform NHNNF $S$-interpolant for $A$
  \[B' = \tr(G) = (\nh(\fp) \lor \fr) \land (\lnot \fp \lor \lnot \lnot \fr).\]
  The HT interpolant is
  \[B = \NHtoHT(B') = (\fp \imp \fr) \land (\lnot \fp \lor \lnot \lnot \fr),\]
  which is equivalent to the shorter HT formula
  \[B = \NHtoHT(B') \equiv \fp \imp \fr.\]
  In this example $B'$ happens to be already SEMHT such that $\NHtoHT(B')$ has
  only the effect of syntactic conversion to HT, i.e., it holds
  that $\NHtoHT(B') \equiv B'$.
\end{examp}

\begin{figure}

  \fbox{%
    \begin{minipage}{\dimexpr\textwidth-2\fboxsep-2\fboxrule\relax}
      \centering  
      \begin{tabular}{c@{\hspace{1em}}c@{\hspace{1em}}c@{\hspace{1em}}c@{\hspace{1em}}c}
        $(\fp \imp \fq) \land (\fq \imp \fr)$
        & $\entails$
        & $\fp \imp \fr$
        & $\equiv_1$
        & $(\nh(\fp) \lor \fr) \land (\lnot \fp \lor \lnot  \lnot \fr \lor
        \fp)$\\[1ex]
        &&  \textit{HT} && \textit{NHNNF}\\
        && \textit{interpolant} && \textit{interpolant}
      \end{tabular}
    \end{minipage}%
  }

\caption{Right-uniform interpolation in HT: Semantic relationships between
  formulas of Example~\ref{examp-ht-rui-diverge}.}
\label{fig-examp-ht-rui-diverge}
\end{figure}

The following example illustrates the general role of the $\NHtoHT$
transformation for right-uniform HT interpolation, which differs from the role
in Craig interpolation and in left-uniform interpolation. The example also
explains the difference between plain and strong NHNNF interpolation as basis,
i.e., Theorem~\ref{thm-ht-rui} versus Theorem~\ref{thm-ht-rui-strong}.

\begin{examp}[Right-Uniform HT Interpolation: Role of $\NHtoHT$]
  \label{examp-ht-rui-diverge}
  Let us stay with the setting of Example~\ref{examp-rui-layers} but assume
  that instead of $G$ we have obtained the following equivalent formula, in
  the same vocabulary.
  \[G^* = (\lnot \fp\h \lor \fr\h) \land (\lnot \fp\t \lor \fr\t \lor \fp\h) \land
  (\lnot \fp\t \lor \fr\t \lor \lnot \fp\h).\]
  Then
  \[\tr(G^*) = (\nh(\fp) \lor \fr) \land (\lnot \fp \lor \lnot  \lnot \fr \lor
  \fp) \land (\lnot \fp \lor \lnot \lnot \fr \lor \nh(\fp)).\]
  Equivalence-preserving NHCNF simplifications as suggested in
  Section~\ref{sec-nhcdnf} yield as NHNNF interpolant
  \[B^{*\prime} = (\nh(\fp) \lor \fr) \land (\lnot \fp \lor \lnot  \lnot \fr \lor
  \fp)\; \equiv\; \tr(G^*).\] $\NHtoHT$ then yields the HT interpolant.
  \[\NHtoHT(B^{*\prime}) =  (\fp \imp \fr) \land (\lnot \fp \lor \lnot  \lnot \fr \lor
  \fp)\; \equiv\; \fp \imp \fr\; \equiv\; B.\] The intermediate formula
  $B^{*\prime}$ is not equivalent to the corresponding $B'$ in
  Example~\ref{examp-rui-layers}. The following table compares their truth
  values. Each interpretation under which the value of at least one of
  $B^{*\prime}$ or $B'$ is greater than $0$ is represented by a row.
  \[\begin{array}{r@{\hspace{1em}}cc@{\hspace{1em}}cc}
    & \fp & \fr & B^{*\prime} & B'\\\midrule
    1. & 1 & 1 & 1 & 1\\
    2. & 1 & 0.5 & 0.5 & 0.5\\
    3. & 0.5 & 1 & 1 & 1\\
    4. & 0.5 & 0.5 & 1 & 1\\
    5. & 0.5 & 0 & 0.5 & 0\\
    6. & 0 & 1 & 1 & 1\\
    7. & 0 & 0.5 & 1 & 1\\
    8. & 0 & 0 & 1 & 1
  \end{array}\]
  We note that that the only interpretation under which the values of
  $B^{*\prime}$ or $B'$ differ is (5.), where $B^{*\prime}$ has value 0.5 and
  $B'$ has value 0. It follows that $B^{*\prime} \equiv_1 B'$. We also note
  that for interpretation (5.) as $I$ the interpretation $\total(I)$ does not
  appear in the table. Hence, $B^{*\prime}$ is not total-closed, and thus not
  SEMHT. $\NHtoHT(B^{*\prime})$ effects not just the syntactic conversion to
  HT, but also the required semantic strengthening to SEMHT, however with
  preserving 1-equivalence.

  Figure~\ref{fig-examp-ht-rui-diverge} depicts the semantic relationships
  between the involved formulas.

  Basing right-uniform HT interpolation according to
  Theorem~\ref{thm-ht-rui-strong} on the \emph{strong} variation of NHNNF
  interpolation eliminates formulas such as $B^{*\prime}$ that are not
  equivalent to the HT interpolant already at the stage of the underlying
  classical right-uniform interpolation. If the classical formula is free of
  certain redundancies that can be characterized syntactically, then, by
  Prop.~\ref{prop-dnf-tautred}, entailment on the classical layer implies
  plain entailment for the respective NHNNF decodings, not just 1-entailment.
  According to Prop.~\ref{prop-dnf-tautred}, a suitable classical form without
  these redundancies is DNF with no contradicting conjunctive clauses.
\end{examp}

The right-uniform HT interpolant of Example~\ref{examp-rui-layers} is also the
classical right-uniform interpolant if the given formula is read as a formula
of classical propositional logic. In the following example, the right-uniform
interpolant for HT actually depends on understanding the given formula
nonclassically as an HT formula.

\begin{examp}[Right-Uniform HT Interpolation: A Nonclassical Aspect]
  Let \[
  \begin{array}{ccc}
    A = (\fp \imp \fq) \land (\lnot \fp \imp \fq) & \text{ and let } &
    S = \{\fq\}.
  \end{array}\]
  As right-uniform HT $S$-interpolant we obtain $\lnot \lnot q$.

  If $A$ is read as a classical propositional formula, then $A \equiv \fq$ and
  $\fq$ is the right-uniform $S$-interpolant. For HT, however, we have the
  following entailments, neither of which holds in the converse direction.
  \[\fq\; \entails\; A\; \entails\; \lnot \lnot \fq.\]
\end{examp}

\subsection{Left-Uniform Interpolation in HT}

Also \name{left-uniform interpolant}, the third considered notion of
\name{interpolant}, has for HT a straightforward definition.

\begin{defn}[Left-Uniform HT Interpolant]
  \subdef{def-ht-lui}  
  If $A$ is HT and $S \subseteq \voc(A)$, then a \defname{left-uniform
    HT $S$-interpolant for $A$} is an HT $B$ such that
  \begin{enumerate}
  \item $B \entails A$,
  \item $\voc(B) \subseteq S$,
  \item If $C$ is HT, $C \entails A$ and $\voc(C) \subseteq S$, then $C
    \entails B$.
  \end{enumerate}
\end{defn}

Left-uniform HT interpolants are semantically unique:

\begin{prop}
  \label{prop-ht-lui-unique} If $A$ is HT, $S \subseteq A$ and $B, B'$
  are both left-uniform HT $S$-interpolants for $A$, then $B \equiv B'$.
\end{prop}

\begin{proof}
  Easy to see from Def.~\ref{def-ht-lui}.
\end{proof}

By Proposition~\ref{prop-ht-lui-unique}, we may speak of \name{the}
left-uniform HT $S$-interpolant.
The following theorem shows a construction of the left-uniform HT interpolant
in terms of the left-uniform NHNNF interpolant and the $\NHtoHT$ formula
transformation, akin to the construction of HT Craig interpolants.

\begin{thm}[Left-Uniform Interpolation in HT]
  \label{thm-ht-lui}
  Let $A,S$ be as in Definition~\ref{def-ht-lui}. Let $A'$ be NHNNF such that $A'
  \equiv A$ and $\voc(A') \subseteq \voc(A)$. If $B'$ is a left-uniform NHNNF
  $S$-interpolant (Definition~\ref{def-nh-rui}) for $A'$, then $\NHtoHT(B')$ is the
  left-uniform HT $S$-interpolant (Definition~\ref{def-ht-lui}) for $A$.
\end{thm}
\begin{proof}%
  We verify the three items of Def.~\ref{def-ht-lui}. By
  Def.~\ref{def-nh-lui}, $B' \entails_1 A'$. Since, $A \equiv A'$ and, by
  Prop.~\ref{prop-nhtoht-entails}, $B \entails B'$ it follows that $B
  \entails_1 A$. And since $B$ is HT, by Prop.~\ref{prop-deduction-ht-ht}, it
  follows that $B \entails A$ (item 1). By Def.~\ref{def-nh-lui}, $\voc(B')
  \subseteq S$. Hence, by Prop.~\ref{prop-nhtoht-voc} $\voc(B) \subseteq S$
  (item~2). To show item~3 we assume $C$ is HT, $C \entails A$ and $\voc(C)
  \subseteq S$. Since $C$ is HT, by Prop~\ref{prop-ht-semnhnnf} it is
  SEMNHNNF, i.e., there is an NHNNF $C'$ such that $C' \equiv C$ and $\voc(C')
  \subseteq \voc(C)$. With Prop.~\ref{prop-entails-entailsone} and item~3 of
  Def.~\ref{def-nh-lui} we can conclude $C' \entails_1 B'$, and thus $C
  \entails_1 B'$. By Theorem~\ref{thm-nhtoht} it follows that $C \entails B$,
  concluding the proof of item~3 of Def.~\ref{def-ht-lui}.
\end{proof}

\begin{figure}

  \fbox{%
    \begin{minipage}{\dimexpr\textwidth-2\fboxsep-2\fboxrule\relax}
      \centering  
      \begin{tabular}{c@{\hspace{1em}}c@{\hspace{1em}}c@{\hspace{1em}}c@{\hspace{1em}}c}
        $\nh(\fp)$ & $\entails$  & $\lnot \fp$
        & $\entails$ & $\fp \imp (\fr \lor \lnot \fr)$\\[1ex]
        \textit{NHNNF} && \textit{HT}\\
        \textit{interpolant} && \textit{interpolant}
      \end{tabular}
    \end{minipage}%
  }

\caption{Left-uniform interpolation in HT: Entailment relationships between
  formulas of Example~\ref{examp-ht-lui}.}
\label{fig-examp-ht-lui}
\end{figure}

The following example takes as given formula the second argument to Craig
interpolation in HT from Example~\ref{examp-ht-ci}.

\Rpagebreak
\begin{examp}[Left-Uniform Interpolation in HT]
  \label{examp-ht-lui}
  Let
  \[\begin{array}{ccc}
  A =  \fp \imp (\fr \lor \lnot \fr) & \text{ and let} &
  S =  \{\fp\}.
  \end{array}\]
  Formula $A$ is HT and is equivalent to the NHNNF $A' = \nh(\fp) \lor \fr
  \lor \lnot \fr$ in the same vocabulary. With $B' = \nh(\fp)$ we find an
  left-uniform NHNNF $S$-interpolant for $A'$. As ensured by
  Theorem~\ref{thm-ht-lui}, $B = \NHtoHT(B') = \lnot \fp$ is the left-uniform
  HT $S$-interpolant for~$A$. The HT interpolant $B$ is strictly stronger than
  the NHNNF interpolant $B'$: $\lnot \fp \entails \nh(\fp)$ but $\nh(\fp)
  \not\entails \lnot \fp$, and even $\nh(\fp) \not\entails_1 \lnot \fp$.
  Figure~\ref{fig-examp-ht-lui} depicts the entailment relationships between
  the involved formulas.
  
  The formulas of the underlying classical layer to construct the left-uniform
  NHNNF interpolant~$B'$ are as follows.
  \[
  \begin{array}{rcl}
    \tr(A) & = & \lnot \fp\h \lor \fr\h  \lor \lnot \fr\t.\\
    \CONS_{\tr(A)} & = & (\lnot \fp\h \lor \fp\t) \land (\lnot \fr\h \lor \fr\t).\\
  \end{array}
  \]
  The classical left-uniform $\{\fp\h, \fp\t\}$-interpolant for $\tr(A)$ is
  $\forall \fr\h \forall \fr\t\, (\lnot \CONS_{\tr(A)} \lor A) \equiv \lnot
  \fp\h \lor \lnot \fp\t$. The left-uniform NHNNF $\{\fp\}$-interpolant is
  then $\rt(\lnot \fp\h \lor \lnot \fp) = \rt(\lnot \fp\h) \lor \rt(\lnot \fp)
  = \nh(\fp) \lor \lnot \fp \equiv \nh(\fp)$.
\end{examp}

A prototypical application of left-uniform interpolation is the computation of
a certain form of abductive explanation, the \name{weakest sufficient
  condition} \citep{lin:snc,dls:snc}. Let $S$ be a set of atoms, the
\defname{abducibles}, let $A$ represent the background theory and let $C$
represent the observation. The $S$-uniform interpolant $B$ for $A \imp C$ is
the weakest (with respect to entailment) formula expressible in terms of the
abducibles such that $A \land B \entails C$. That is, the right-uniform
interpolant $B$ is the weakest abductive explanation for observation~$C$,
given the background theory $A$.

\section{Conclusion}
\label{sec-conclusion}

We have proven three forms of interpolation for HT, namely Craig
interpolation, right-uniform interpolation and left-uniform interpolation,
with constructive proofs that straightforwardly can be read as formula
transformations to implement interpolation for HT on the basis of given
implementations of the respective forms for classical logic. To establish
these proofs, we introduced a three-layer framework that bridges HT and
classical logic via a three-valued mediator logic, NHNNF. Beyond
interpolation, this framework may be generally useful for meta-level
investigations of HT and related logics, as well as for specifying and
implementing advanced reasoning tasks.

The paper focused on core aspects for enabling interpolation in logic
programming with the stable model semantics, leaving to future work the study
of two natural generalizations that seem important for practice. First, taking
logic programs with forms of first-order quantification into account. Second,
refining the notion of vocabulary in two respects: taking \emph{polarity} of
atom occurrences into account (related to \name{Craig-Lyndon} interpolation
and \name{polarity-sensitive predicate quantification}
\citep[Definition~3]{taci:chapter:automated} or \name{literal forgetting}
\citep{llm:2003}), and distinguishing between the \name{here} and the
\name{there} world. For Craig interpolation in HT both generalizations were
addressed in \citep{hw:2024}.

Logic programs with first-order variables that are constructed as interpolant
typically should meet \emph{safety} properties. For Craig interpolation, it
may be expected that this can be achieved by adapting interpolation techniques
targeted at database query rewriting which ensure domain independence
\citep{benedikt:book,cw:range:2023}.

The scope of this paper is the monotonic core of answer set programming, or,
in other words, programs are considered semantically up to strong equivalence.
This already has interesting applications on its own, such as synthesizing
strongly equivalent programs \citep{hw:2024}, or notions of forgetting that
respect strong equivalence. Nevertheless, the interplay with different
entailment relations, e.g., \citep[Section~5]{aguado:denotational:2015}, and
the interplay with minimization remains to be studied. This includes
revisiting results from \citep{gpv:interpolable:2011}. Novel insights may
arise from the aforementioned vocabulary refinement, which explicitly accounts
for the asymmetry between ``positive'' information (which is to be minimized)
and ``negative'' information.
It allows to compare facts entailed with respect to the stable model semantics
but not with respect to HT. The weakest sufficient condition for the facts in
HT in terms of a purely ``negative'' vocabulary makes explicit the negative
information implicitly used for the entailment under stable model semantics.

The uniqueness of uniform interpolants and -- in classical logic -- their
immediate correspondence to second-order quantification suggest to provide
uniform interpolants as logic operators, say $\f{RUI}(S,A)$ and
$\f{LUI}(S,A)$. This could provide a convenient user interface to
interpolation, expected to be suitable for expressing various tasks in a
natural way. Computing a uniform interpolant then becomes \emph{eliminating}
the logic operator, i.e., finding an equivalent and syntactically constrained
expression in the underlying basic logic. In some application contexts, the
elimination has not even to be performed. Recall, for example, the entailment
(\ref{eq-definable}) on page~\pageref{eq-definable}, $A \land B \entails A'
\imp B$, where $A',B'$ are $A,B$, respectively, with all atoms not in $S$
systematically replaced by fresh atoms. At least for classical logic this can
be expressed with second-order quantification as
\[\exists p_1 \ldots \exists p_n\, (A \land B) \entails
\forall p_1 \ldots \forall p_n\, (A \imp B),\] where $\{p_1,\ldots,p_n\} =
(\voc(A) \cup \voc(B)) \setminus S$. To determine whether this statement
holds, it can be just reduced to (\ref{eq-definable}), without actually
eliminating the second-order quantifiers. As indicated with this example, the
operator view on uniform interpolation facilitates to express tasks that
involve the interplay of different invocations of interpolation. A case for
coupling Craig interpolation with right-uniform interpolation is synthesis of
an \name{$S$-definition $C$} of $\f{RUI}(S',B)$ within $A$, where $S'$
excludes auxiliary atoms that occur in the given $B$ but are irrelevant for
the application.

\name{ASP with Quantifiers} \citep{aspq:2019} and \name{quantified answer set
  programming} \citep{qasp:2021} are practically explored extensions of answer
set programming by forms of second-order quantifiers. Processing the
second-order quantification is embedded into answer set computation, for
example via compilation for a QBF solver, without making formulas resulting
from elimination such as uniform interpolants explicit. A recent
implementation approach \citep{cegar:asp:2026} uses
\name{counterexample-guided abstraction refinement (CEGAR)}, a technique from
program verification, where it is known to be particularly useful in
combination with Craig interpolation \citep{taci:chapter:verification}.

The \name{partial stable model semantics}
\citep{Przymusinski:90:well-founded,partialstable:2006} provides a
three-valued framework for answer set programming that is also useful for
program analysis and debugging targeted at the traditional two-valued setting
\citep{partialstable:2006}. So far, we considered tree-valued logics mainly as
a meta-layer framework for characterizing and constructing interpolants, where
the knowledge engineer works in the traditional two-valued setting and
three-valued aspects only shine through in form of the notion of strong
equivalence. Our three-valued setting with the $\nh$ operator may be explored
from this point of view as \emph{practical meta layer} for program analysis
and debugging, or even as a syntax extension for logic programs.

Our proofs allow to read off implementations of interpolation for HT on the
basis of classical reasoners, essentially by formula transformations and
simplifications. The approach to Craig interpolation in HT via direct
classical encoding \citep{hw:2024} has been implemented in this way with a
small SWI-Prolog \citep{swiprolog} program \citep{cw:synasp:website}. The
underlying first-order reasoner is the \name{PIE} (\name{Proving,
  Interpolating, Eliminating}) environment \citep{cw:pie:2016,cw:pie:2020},
which supports extracting Craig interpolants from proofs by the classical
first-order theorem provers \CMProver, which comes with \PIE, and \ProverN
\citep{prover9}. \PIE also includes an implementation of the \name{DLS}
algorithm \citep{dls:1997,dls:conradie:2006} for second-order quantifier
elimination. Another implemented algorithm for second-order quantifier
elimination is \name{SCAN} \citep{scan,scan:system:1996}.

This paper has laid a foundation for applications of interpolation in answer
set programming, bringing together theory- and implementation-oriented
perspectives. Prior work on interpolation in answer set programming
\citep{gpv:interpolable:2011,pearce:valverde:synonymous:2012,hw:2024},
research on forgetting in answer set programming
\citep{forgetting:delgrande,forgetting:survey}, and chapters in the recent
volume on interpolation \citep{taci} -- covering verification
\citep{taci:chapter:verification}, query rewriting
\citep{taci:chapter:queryrewriting}, knowledge representation
\citep{taci:chapter:kr}, and philosophy \citep{taci:chapter:philosophy} --
suggest that interpolation in answer set programming is a rich research field
in its own right, with substantial scope for further exploration.

\bibliographystyle{tlplike-doi}
\bibliography{bibcraig,taci_crossref}

\providecommand{\noopsort}[1]{}\providecommand{\noopsort}[1]{}
\begin{thebibliography}{}

\bibitem[Aguado et~al., 2019]{forks:2019}
{\sc Aguado, F.}, {\sc Cabalar, P.}, {\sc Fandinno, J.}, {\sc Pearce, D.}, {\sc
  P{\'{e}}rez, G.}, {\sc and} {\sc Vidal, C.} 2019.
\newblock Forgetting auxiliary atoms in forks.
\newblock {\em AI}, {\it 275}, 575--601.

\bibitem[Aguado et~al., 2015]{aguado:denotational:2015}
{\sc Aguado, F.}, {\sc Cabalar, P.}, {\sc Pearce, D.}, {\sc P{\'{e}}rez, G.},
  {\sc and} {\sc Vidal, C.} 2015.
\newblock A denotational semantics for equilibrium logic.
\newblock {\em Theory Pract. Log. Program.}, {\it 15}, 4--5, 620--634.
\newblock
  \href{https://doi.org/10.1017/S1471068415000277}{doi:\nolinkurl{10.1017/S1471068415000277}}.

\bibitem[Amendola et~al., 2019]{aspq:2019}
{\sc Amendola, G.}, {\sc Ricca, F.}, {\sc and} {\sc Truszczynski, M.} 2019.
\newblock Beyond {NP:} quantifying over answer sets.
\newblock {\em Theory Pract. Log. Program.}, {\it 19}, 5-6, 705--721.
\newblock
  \href{https://doi.org/10.1017/S1471068419000140}{doi:\nolinkurl{10.1017/S1471068419000140}}.

\bibitem[Baaz and Veith, 1999]{baaz:veith:fuzzy:1999}
{\sc Baaz, M.} {\sc and} {\sc Veith, H.} 1999.
\newblock Interpolation in fuzzy logic.
\newblock {\em Arch. Math. Logic}, {\it 38}, 461--489.
\newblock
  \href{https://doi.org/10.1007/s001530050151}{doi:\nolinkurl{10.1007/s001530050151}}.

\bibitem[Bendov{\'{a}}, 2005]{bendova:2005}
{\sc Bendov{\'{a}}, K.} 2005.
\newblock Interpolation and three-valued logics.
\newblock {\em Reports Math. Log.}, {\it 39}, 127--131.
\newblock
  \href{https://rml.tcs.uj.edu.pl/rml-39/bendova.pdf}{\nolinkurl{https://rml.tcs.uj.edu.pl/rml-39/bendova.pdf}}.

\bibitem[Benedikt, 2026]{taci:chapter:queryrewriting}
{\sc Benedikt, M.}
\newblock Interpolation and query rewriting.
\newblock In \cite{taci}, chapter~14.
\newblock \href{https://doi.org/10.5334/bdg.n}{doi:\nolinkurl{10.5334/bdg.n}}.

\bibitem[Benedikt et~al., 2016]{benedikt:book}
{\sc Benedikt, M.}, {\sc Leblay, J.}, {\sc ten Cate, B.}, {\sc and} {\sc
  Tsamoura, E.} 2016.
\newblock {\em Generating Plans from Proofs: The Interpolation-based Approach
  to Query Reformulation}.
\newblock Morgan \& Claypool.
\newblock
  \href{https://doi.org/10.1007/978-3-031-01856-5}{doi:\nolinkurl{10.1007/978-3-031-01856-5}}.

\bibitem[{\noopsort{Benthem}{van Benthem}}, 2026]{taci:chapter:philosophy}
{\sc {\noopsort{Benthem}{van Benthem}}, J.}
\newblock Definability and interpolation in philosophy.
\newblock In \cite{taci}, chapter~16.
\newblock \href{https://doi.org/10.5334/bdg.p}{doi:\nolinkurl{10.5334/bdg.p}}.

\bibitem[Beth, 1953]{beth:1953}
{\sc Beth, E.~W.} 1953.
\newblock On {P}adoa's method in the theory of definition.
\newblock {\em Indagationes mathematicae}, {\it 15}, 330--339.

\bibitem[Cabalar and Ferraris, 2007]{cabalar:ferraris:propositional:2007}
{\sc Cabalar, P.} {\sc and} {\sc Ferraris, P.} 2007.
\newblock Propositional theories are strongly equivalent to logic programs.
\newblock {\em Theory Pract. Log. Program.}, {\it 7}, 6, 745--759.
\newblock
  \href{https://doi.org/10.1017/S1471068407003110}{doi:\nolinkurl{10.1017/S1471068407003110}}.

\bibitem[{\noopsort{Cate}{ten Cate}} and Comer, 2026]{taci:chapter:firstorder}
{\sc {\noopsort{Cate}{ten Cate}}, B.} {\sc and} {\sc Comer, J.}
\newblock Interpolation in first-order logic.
\newblock In \cite{taci}, chapter~2.
\newblock \href{https://doi.org/10.5334/bdg.b}{doi:\nolinkurl{10.5334/bdg.b}}.

\bibitem[{\noopsort{Cate}{ten Cate}} et~al., 2026]{taci}
{\sc {\noopsort{Cate}{ten Cate}}, B.}, {\sc Jung, J.~C.}, {\sc Koopmann, P.},
  {\sc Wernhard, C.}, {\sc and} {\sc Wolter, F.}, editors 2026.
\newblock {\em Theory and Applications of {C}raig Interpolation}.
\newblock Ubiquity Press.
\newblock \href{https://doi.org/10.5334/bdg}{doi:\nolinkurl{10.5334/bdg}}.

\bibitem[Conradie, 2006]{dls:conradie:2006}
{\sc Conradie, W.} 2006.
\newblock On the strength and scope of {DLS}.
\newblock {\em J. Applied Non-Classical Logic}, {\it 16}, 3--4, 279--296.
\newblock
  \href{https://doi.org/10.3166/jancl.16.279-296}{doi:\nolinkurl{10.3166/jancl.16.279-296}}.

\bibitem[Craig, 1957a]{craig:linear}
{\sc Craig, W.} 1957a.
\newblock Linear reasoning. {A} new form of the {H}erbrand-{G}entzen theorem.
\newblock {\em J. Symb. Log.}, {\it 22}a, 3, 250--268.
\newblock
  \href{https://doi.org/10.2307/2963593}{doi:\nolinkurl{10.2307/2963593}}.

\bibitem[Craig, 1957b]{craig:uses}
{\sc Craig, W.} 1957b.
\newblock Three uses of the {H}erbrand-{G}entzen theorem in relating model
  theory and proof theory.
\newblock {\em J. Symb. Log.}, {\it 22}b, 3, 269--285.
\newblock
  \href{https://doi.org/10.2307/2963594}{doi:\nolinkurl{10.2307/2963594}}.

\bibitem[Cuteri et~al., 2026]{cegar:asp:2026}
{\sc Cuteri, A.}, {\sc Mazzotta, G.}, {\sc and} {\sc Ricca, F.}
\newblock {2-ASP(Q)} solving based on {CEGAR}.
\newblock In {\em AAAI} 2026, volume~40, pp. 19030--19038.
\newblock
  \href{https://doi.org/10.1609/aaai.v40i23.38975}{doi:\nolinkurl{10.1609/aaai.v40i23.38975}}.

\bibitem[Delgrande, 2017]{forgetting:delgrande}
{\sc Delgrande, J.~P.} 2017.
\newblock A knowledge level account of forgetting.
\newblock {\em J. Artif. Intell. Res.}, {\it 60}, 1165--1213.
\newblock
  \href{https://doi.org/10.1613/JAIR.5530}{doi:\nolinkurl{10.1613/JAIR.5530}}.

\bibitem[Doherty et~al., 1997]{dls:1997}
{\sc Doherty, P.}, {\sc {\L}ukaszewicz, W.}, {\sc and} {\sc Sza{\l}as, A.}
  1997.
\newblock Computing circumscription revisited: A reduction algorithm.
\newblock {\em J. Autom. Reasoning}, {\it 18}, 3, 297--338.
\newblock
  \href{https://doi.org/10.1023/A:1005722130532}{doi:\nolinkurl{10.1023/A:1005722130532}}.

\bibitem[Doherty et~al., 2001]{dls:snc}
{\sc Doherty, P.}, {\sc {\L}ukaszewicz, W.}, {\sc and} {\sc Sza{\l}as, A.}
\newblock Computing strongest necessary and weakest sufficient conditions of
  first-order formulas.
\newblock In {\sc Nebel, B.}, editor, {\em IJCAI-01} 2001, pp. 145--151. Morgan
  Kaufmann.

\bibitem[Fandinno et~al., 2021]{qasp:2021}
{\sc Fandinno, J.}, {\sc Laferri{\`{e}}re, F.}, {\sc Romero, J.}, {\sc Schaub,
  T.}, {\sc and} {\sc Son, T.~C.} 2021.
\newblock Planning with incomplete information in quantified answer set
  programming.
\newblock {\em Theory Pract. Log. Program.}, {\it 21}, 5, 663--679.
\newblock
  \href{https://doi.org/10.1017/S1471068421000259}{doi:\nolinkurl{10.1017/S1471068421000259}}.

\bibitem[Gabbay and Ohlbach, 1992]{scan}
{\sc Gabbay, D.} {\sc and} {\sc Ohlbach, H.~J.}
\newblock Quantifier elimination in second-order predicate logic.
\newblock In {\sc Nebel, B.}, {\sc Rich, C.}, {\sc and} {\sc Swartout, W.~R.},
  editors, {\em {KR}'92} 1992, pp. 425--435. Morgan Kaufmann.

\bibitem[Gabbay and Maksimova, 2005]{gabbay:maximova:book}
{\sc Gabbay, D.~M.} {\sc and} {\sc Maksimova, L.~L.} 2005.
\newblock {\em Interpolation and Definability: Modal and Intuitionistic
  Logics}.
\newblock Oxford Univ. Press.
\newblock
  \href{https://doi.org/10.1093/acprof:oso/9780198511748.001.0001}{doi:\nolinkurl{10.1093/acprof:oso/9780198511748.001.0001}}.

\bibitem[Gabbay et~al., 2011]{gpv:interpolable:2011}
{\sc Gabbay, D.~M.}, {\sc Pearce, D.}, {\sc and} {\sc Valverde, A.} 2011.
\newblock Interpolable formulas in equilibrium logic and answer set
  programming.
\newblock {\em J. Artif. Intell. Res.}, {\it 42}, 917--943.

\bibitem[Gabbay et~al., 2008]{soqe:book:2008}
{\sc Gabbay, D.~M.}, {\sc Schmidt, R.~A.}, {\sc and} {\sc Sza{\l}as, A.} 2008.
\newblock {\em Second-Order Quantifier Elimination: Foundations, Computational
  Aspects and Applications}.
\newblock College Publications.

\bibitem[Gelfond and Lifschitz, 1988]{gelfond:lifschitz:1988}
{\sc Gelfond, M.} {\sc and} {\sc Lifschitz, V.}
\newblock The stable model semantics for logic programming.
\newblock In {\sc Kowalski, R.~A.} {\sc and} {\sc Bowen, K.~A.}, editors, {\em
  ICLP/SLP} 1988, pp. 1070--1080, Cambridge, MA. MIT Press.

\bibitem[{\noopsort{Giessen}{van der Giessen}} et~al.,
  2026]{taci:chapter:prooftheory}
{\sc {\noopsort{Giessen}{van der Giessen}}, I.}, {\sc Jalali, R.}, {\sc and}
  {\sc Kuznets, R.}
\newblock Interpolation in proof theory.
\newblock In \cite{taci}, chapter~5.
\newblock \href{https://doi.org/10.5334/bdg.e}{doi:\nolinkurl{10.5334/bdg.e}}.

\bibitem[Gon{\c{c}}alves et~al., 2023]{forgetting:survey}
{\sc Gon{\c{c}}alves, R.}, {\sc Knorr, M.}, {\sc and} {\sc Leite, J.} 2023.
\newblock Forgetting in answer set programming - {A} survey.
\newblock {\em Theory Pract. Log. Program.}, {\it 23}, 1, 111--156.
\newblock
  \href{https://doi.org/10.1017/S1471068421000570}{doi:\nolinkurl{10.1017/S1471068421000570}}.

\bibitem[Heuer and Wernhard, 2024]{hw:2024}
{\sc Heuer, J.} {\sc and} {\sc Wernhard, C.}
\newblock Synthesizing strongly equivalent logic programs: {B}eth definability
  for answer set programs via {C}raig interpolation in first-order logic.
\newblock In {\sc Benzm{\"u}ller, C.}, {\sc Heule, M.}, {\sc and} {\sc Schmidt,
  R.}, editors, {\em IJCAR 2024} 2024, volume 14739 of {\em LNCS (LNAI)}, pp.
  172--193. Springer.
\newblock
  \href{https://doi.org/10.1007/978-3-031-63498-7_11}{doi:\nolinkurl{10.1007/978-3-031-63498-7_11}}.

\bibitem[Heyting, 1930]{heyting:1930}
{\sc Heyting, A.}
\newblock Die formalen {Regeln} der intuitionistischen {Logik}.
\newblock In {\em Sitzungsberichte der Preu{\ss}ischen Akademie der
  Wissenschaften, Physikalisch-Mathematische Klasse} 1930, pp. 42--56.

\bibitem[Janhunen et~al., 2006]{partialstable:2006}
{\sc Janhunen, T.}, {\sc Niemel{\"{a}}, I.}, {\sc Seipel, D.}, {\sc Simons,
  P.}, {\sc and} {\sc You, J.} 2006.
\newblock Unfolding partiality and disjunctions in stable model semantics.
\newblock {\em {ACM} Trans. Comput. Log.}, {\it 7}, 1, 1--37.
\newblock
  \href{https://doi.org/10.1145/1119439.1119440}{doi:\nolinkurl{10.1145/1119439.1119440}}.

\bibitem[Jung et~al., 2026]{taci:chapter:kr}
{\sc Jung, J.~C.}, {\sc Koopmann, P.}, {\sc and} {\sc Knorr, M.}
\newblock Interpolation in knowledge representation.
\newblock In \cite{taci}, chapter~15.
\newblock \href{https://doi.org/10.5334/bdg.o}{doi:\nolinkurl{10.5334/bdg.o}}.

\bibitem[Koopmann et~al., 2026]{taci:chapter:propositional}
{\sc Koopmann, P.}, {\sc Wernhard, C.}, {\sc and} {\sc Wolter, F.}
\newblock Interpolation in classical propositional logic.
\newblock In \cite{taci}, chapter~1.
\newblock \href{https://doi.org/10.5334/bdg.a}{doi:\nolinkurl{10.5334/bdg.a}}.

\bibitem[Lang et~al., 2003]{llm:2003}
{\sc Lang, J.}, {\sc Liberatore, P.}, {\sc and} {\sc Marquis, P.} 2003.
\newblock Propositional independence: Formula-variable independence and
  forgetting.
\newblock {\em J. Artif. Intell. Res.}, {\it 18}, 391--443.
\newblock
  \href{https://doi.org/10.1613/jair.1113}{doi:\nolinkurl{10.1613/jair.1113}}.

\bibitem[Lifschitz, 2010]{lifschitz:13:2010}
{\sc Lifschitz, V.}
\newblock Thirteen definitions of a stable model.
\newblock In {\sc Blass, A.}, {\sc Dershowitz, N.}, {\sc and} {\sc Reisig, W.},
  editors, {\em Fields of Logic and Computation, Essays Dedicated to Yuri
  Gurevich on the Occasion of His 70th Birthday} 2010, volume 6300 of {\em
  LNCS}, pp. 488--503. Springer.
\newblock
  \href{https://doi.org/10.1007/978-3-642-15025-8\_24}{doi:\nolinkurl{10.1007/978-3-642-15025-8\_24}}.

\bibitem[Lifschitz et~al., 2001]{LifschitzEtAl2001}
{\sc Lifschitz, V.}, {\sc Pearce, D.}, {\sc and} {\sc Valverde, A.} 2001.
\newblock Strongly equivalent logic programs.
\newblock {\em ACM Trans. Comp. Log.}, {\it 2}, 4, 526--541.
\newblock
  \href{https://doi.org/10.1145/383779.383783}{doi:\nolinkurl{10.1145/383779.383783}}.

\bibitem[Lin, 2001]{lin:snc}
{\sc Lin, F.} 2001.
\newblock On strongest necessary and weakest sufficient conditions.
\newblock {\em AI}, {\it 128}, 143--159.
\newblock
  \href{https://doi.org/10.1016/S0004-3702(01)00070-4}{doi:\nolinkurl{10.1016/S0004-3702(01)00070-4}}.

\bibitem[Lin, 2002]{lin:equivalence:2002}
{\sc Lin, F.}
\newblock Reducing strong equivalence of logic programs to entailment in
  classical propositional logic.
\newblock In {\em KR-02} 2002, pp. 170--176. Morgan Kaufmann.

\bibitem[Maksimova, 1977]{maksimova:superintutionistic:1977}
{\sc Maksimova, L.~L.} 1977.
\newblock {C}raig's theorem in superintuitionistic logics and amalgamable
  varieties of pseudo-{B}oolean algebras.
\newblock {\em Algebra and Logic}, {\it 16}, 6, 427--455.
\newblock
  \href{https://doi.org/10.1007/BF01670006}{doi:\nolinkurl{10.1007/BF01670006}}.

\bibitem[McCune, 2005]{prover9}
{\sc McCune, W.} 2005.
\newblock Prover9 and {Mace4}.
\newblock \url{http://www.cs.unm.edu/~mccune/prover9}, accessed Jun 12, 2026.

\bibitem[Mints, 2010]{mints}
{\sc Mints, G.} 2010.
\newblock Cut-free formulations for a quantified logic of here and there.
\newblock {\em Ann. Pure Appl. Log.}, {\it 162}, 3, 237--242.
\newblock
  \href{https://doi.org/10.1016/J.APAL.2010.09.009}{doi:\nolinkurl{10.1016/J.APAL.2010.09.009}}.

\bibitem[Ohlbach, 1996]{scan:system:1996}
{\sc Ohlbach, H.~J.}
\newblock {SCAN} -- {E}limination of predicate quantifiers: System description.
\newblock In {\sc McRobbie, M.~A.} {\sc and} {\sc Slaney, J.~K.}, editors, {\em
  CADE-13} 1996, volume 1104 of {\em LNCS (LNAI)}, pp. 161--165. Springer.
\newblock
  \href{https://doi.org/10.1007/3-540-61511-3_77}{doi:\nolinkurl{10.1007/3-540-61511-3_77}}.

\bibitem[Pearce, 1996]{pearce:new:96}
{\sc Pearce, D.}
\newblock A new logical characterisation of stable models and answer sets.
\newblock In {\sc Dix, J.}, {\sc Pereira, L.~M.}, {\sc and} {\sc Przymusinski,
  T.~C.}, editors, {\em NMELP '96} 1996, volume 1216 of {\em LNCS}, pp. 57--70.
\newblock
  \href{https://doi.org/10.1007/BFB0023801}{doi:\nolinkurl{10.1007/BFB0023801}}.

\bibitem[Pearce and Valverde, 2012]{pearce:valverde:synonymous:2012}
{\sc Pearce, D.} {\sc and} {\sc Valverde, A.} 2012.
\newblock Synonymous theories and knowledge representations in answer set
  programming.
\newblock {\em J. Comput. Syst. Sci.}, {\it 78}, 1, 86--104.
\newblock
  \href{https://doi.org/10.1016/J.JCSS.2011.02.013}{doi:\nolinkurl{10.1016/J.JCSS.2011.02.013}}.

\bibitem[Przymusinski, 1990]{Przymusinski:90:well-founded}
{\sc Przymusinski, T.~C.} 1990.
\newblock The well-founded semantics coincides with the three-valued stable
  semantics.
\newblock {\em Fundam. Inform.}, {\it 13}, 4, 445--463.

\bibitem[R\"{u}mmer, 2026]{taci:chapter:verification}
{\sc R\"{u}mmer, P.}
\newblock Interpolation in program verification.
\newblock In \cite{taci}, chapter~13.
\newblock \href{https://doi.org/10.5334/bdg.m}{doi:\nolinkurl{10.5334/bdg.m}}.

\bibitem[Troelstra and Schwichtenberg, 2000]{troelstra:schwichtenberg:2000}
{\sc Troelstra, A.~S.} {\sc and} {\sc Schwichtenberg, H.} 2000.
\newblock {\em Basic Proof Theory}.
\newblock Cambridge University Press, second edition.

\bibitem[Wernhard, 2013]{cw:abduction:2013}
{\sc Wernhard, C.}
\newblock Abduction in logic programming as second-order quantifier
  elimination.
\newblock In {\em FroCoS 2013} 2013, volume 8152 of {\em LNCS (LNAI)}, pp.
  103--119.

\bibitem[Wernhard, 2016]{cw:pie:2016}
{\sc Wernhard, C.}
\newblock The {PIE} system for proving, interpolating and eliminating.
\newblock In {\sc Fontaine, P.}, {\sc Schulz, S.}, {\sc and} {\sc Urban, J.},
  editors, {\em PAAR~2016} 2016, volume 1635 of {\em CEUR Workshop Proc.}, pp.
  125--138. CEUR-WS.org.
\newblock
  \href{http://ceur-ws.org/Vol-1635/paper-11.pdf}{\nolinkurl{http://ceur-ws.org/Vol-1635/paper-11.pdf}}.

\bibitem[Wernhard, 2020]{cw:pie:2020}
{\sc Wernhard, C.}
\newblock Facets of the {PIE} environment for proving, interpolating and
  eliminating on the basis of first-order logic.
\newblock In {\sc Hofstedt, P.} {\sc and} {\sc others}, editors, {\em DECLARE
  2019, Revised Selected Papers} 2020, volume 12057 of {\em LNCS (LNAI)}, pp.
  160--177. Springer.
\newblock
  \href{https://doi.org/10.1007/978-3-030-46714-2_11}{doi:\nolinkurl{10.1007/978-3-030-46714-2_11}}.

\bibitem[Wernhard, 2023]{cw:range:2023}
{\sc Wernhard, C.}
\newblock Range-restricted and {H}orn interpolation through clausal tableaux.
\newblock In {\sc Ramanayake, R.} {\sc and} {\sc Urban, J.}, editors, {\em
  TABLEAUX 2023} 2023, volume 14278 of {\em LNCS (LNAI)}, pp. 3--23. Springer.
\newblock
  \href{https://doi.org/10.1007/978-3-031-43513-3_1}{doi:\nolinkurl{10.1007/978-3-031-43513-3_1}}.

\bibitem[Wernhard, 2024]{cw:synasp:website}
{\sc Wernhard, C.} 2024.
\newblock {SYNASP} -- {S}ynthesizing {A}nswer {S}et {P}rograms.
\newblock Online: \url{http://cs.christophwernhard.com/pie/asp/}, accessed Sep
  29, 2026.

\bibitem[Wernhard, 2026a]{cw:ht:2026}
{\sc Wernhard, C.}
\newblock {C}raig-{L}yndon interpolation for the logic of here and there with a
  variation of {M}ints' sequent system.
\newblock In {\sc Hetzl, S.}, {\sc Jung, J.~C.}, {\sc Schmidt, R.~A.}, {\sc
  and} {\sc Wernhard, C.}, editors, {\em Proceedings of the Workshop on Craig
  Interpolation, Beth Definability, and Second-Order Elimination (CI-BD-SOQE
  2026)} 2026a, volume 4228 of {\em CEUR Workshop Proceedings}, pp. 75--85.
  CEUR-WS.org.
\newblock
  \href{https://ceur-ws.org/Vol-4228/short4.pdf}{\nolinkurl{https://ceur-ws.org/Vol-4228/short4.pdf}}.

\bibitem[Wernhard, 2026b]{taci:chapter:automated}
{\sc Wernhard, C.}
\newblock Interpolation with automated first-order reasoning.
\newblock In \cite{taci}, chapter~12.
\newblock \href{https://doi.org/10.5334/bdg.l}{doi:\nolinkurl{10.5334/bdg.l}}.

\bibitem[Wielemaker et~al., 2012]{swiprolog}
{\sc Wielemaker, J.}, {\sc Schrijvers, T.}, {\sc Triska, M.}, {\sc and} {\sc
  Lager, T.} 2012.
\newblock {SWI-Prolog}.
\newblock {\em Theory and Practice of Logic Programming}, {\it 12}, 1-2,
  67--96.
\newblock
  \href{https://doi.org/10.1017/S1471068411000494}{doi:\nolinkurl{10.1017/S1471068411000494}}.

\end{thebibliography}

\clearpage
\appendix

\section{From NHNNF to HT by Weakening}
\label{app-nhtoht-d}
In this appendix we introduce $\NHtoHTD$, an additional transformation from
NHNNF to HT, alongside $\NHtoHT$, which was discussed in
Section~\ref{sec-nhtoht}.
The body of the paper is independent of this appendix, except that it provides
a proof of Proposition~\ref{prop-semht-topdownclosed}, which states that an
NHNNF (or, equivalently, a down-closed formula) that is total-closed is
SEMHT.\footnote{As indicated in \citep[Section~4]{aguado:denotational:2015},
this was also proven with
\citep[Theorem~2]{cabalar:ferraris:propositional:2007} on the basis of the
representation of countermodels
\citep[Definition~3]{cabalar:ferraris:propositional:2007}, which we discuss in
Section~\ref{sec-nhcdnf}.}

The $\NHtoHT$ transformation from Section~\ref{sec-nhtoht} yields for a given
NHNNF a possibly \emph{stronger} HT. From a semantic point of view, this
transformation establishes the total-closed property by, so-to-speak,
\emph{removing} from the set of models~$I$ of the given NHNNF (i.e.,
interpretations~$I$ under which the value of the NHNNF is greater than 0) those
$\HI$ for which $\total(\HI)$ is not contained in the set. Conversely, the
$\NHtoHTD$ transformation corresponds to \emph{adding} models $\total(\HI)$
for all models $\HI$ of the given NHNNF. The result is an HT that is possibly
\emph{weaker} than the given NHNNF.
As will be shown, the value of the $\NHtoHTD$ transformation also has a
semantic characterization (Theorem~\ref{thm-dnf-main}).
The core of the transformation is a construction of an HT from an NHDNF and
generalizes $c_{X,Y}$ of \citep[Definition~4]{cabalar:ferraris:propositional:2007}.
The $\NHtoHTD$ formula transformation is defined as follows.
\begin{defn}[$\NHtoHTD$ Formula Transformation]
  \label{def-nhtohtd}
  For SEMNHNNF $A$ and finite sets of atoms $S \supseteq \voc(A)$ define
  $\NHtoHTD_S(A)$ as an HT~$B$ such that $\voc(B) \subseteq S$ constructed as
  follows.
  \begin{enumerate}
  \item Convert $A$ to an equivalent STD-NHDNF (Section~\ref{sec-nhcdnf}).
  \item Let $A'$ be $A$ with all conjunctive clauses that have a subformula
    (modulo commutativity and associativity) of form $p \land \nh(p)$ removed.
  \item Arrange $A'$ as a disjunction of conjunctive clauses of the form
    \begin{equation}
      \label{eq-dnf-ht-input}
    \bigwedge_{i=1}^{k} p_{i} \land \bigwedge_{i=1}^{l} \lnot q_{i} \land
    \bigwedge_{i=1}^{m} (\lnot \lnot r_{i} \land \nh(r_{i})),
    \end{equation}
    where $k, l, m \geq 0$. For such a conjunctive clause, let
    \[\{s_{i},\ldots,s_{n}\} = S \setminus
    \{p_{i},\ldots,p_{k},q_{1},\ldots,q_{l},r_{1},\ldots,r_{m}\}.\] As $B$
    return the conjunction of the following formulas for all conjunctive
    clauses of~$A'$.
    \begin{equation}
      \label{eq-dnf-ht-output}
    \bigwedge_{i=1}^{k} p_i \land \bigwedge_{i=1}^{l} \lnot q_i
    \land
    \lnot \lnot r_1 \land \bigwedge_{i=1}^{m-1} (r_i \imp r_{i+1})
    \land (r_m \imp r_1) \land
    (r_1 \imp \bigwedge_{i=1}^{n} (s_i \lor \lnot s_i)).
    \end{equation}
  \end{enumerate}
\end{defn}

\medskip
As we will see with Theorem~\ref{thm-dnf-main} below, the value of $\NHtoHTD$
can be characterized semantically, as \ystrongest, defined as follows.

\Rpagebreak

\begin{defn}[\Ystrongest]
  \label{def-ystrongest}
  Let $A$ be NHNNF and let $S \supseteq \voc(A)$ be finite. A
  \defname{\ystrongestv{$S$} for $A$} is an HT $B$ such that
  \begin{enumerate}
    \item \label{item-ystrongest-ab} $A \entailsone B$.
    \item \label{item-ystrongest-voc} $\voc(B) \subseteq S$.
    \item \label{item-ystrongest-ac} If $C$ is HT and $A \entailsone C$, then $B \entails C$.
  \end{enumerate}
\end{defn}

Semantic uniqueness of \ystrongests is expressed by the following proposition.

\begin{prop}
  \label{prop-ystrongest-uniqueness}
  If $A$ is NHNNF, $S \supseteq \voc(A)$ is finite, and $B, B'$ are both
  \ystrongestvs{$S$} for $A$, then $B \equiv B'$.
\end{prop}

\begin{proof}
  Easy to see from the definition of \ystrongest (Def.~\ref{def-ystrongest}).
\end{proof}

Justified by Proposition~\ref{prop-ystrongest-uniqueness}, we may speak of
\emph{the} \ystrongestv{$S$}. The following proposition captures an essential
semantic aspect of the $\NHtoHTD$ transformation.

\begin{prop}
  \label{prop-dnf-ht-lemma}
  If $A$ is SEMNHNNF and $\VocAll$ is finite, then the following statements
  are equivalent.
  \begin{enumerate}
  \item $\xval(\HI, \NHtoHTD_\VocAll(A)) = 1$.
  \item $\xval(\HI, A) = 1$ or there exists a $\HJ$ such that $(\xval(\HJ, A) =
    1$ and $\HI = \total(\HJ))$.
  \end{enumerate}
\end{prop}

\begin{proof}%
  If $C$ is a conjunctive clause with a subformula (modulo commutativity and
  associativity) of form $p \land \nh(p)$, then for all interpretations $\HI$
  it holds that $\xval(\HI, C) \leq 0.5$, implying $\xval(\HI, C) \neq 1$.
  Hence, if $A'$ denotes $A$ with all such clauses removed, as in
  Def.~\ref{def-nhtohtd}, it holds that $A \equiv_1 A'$. This allows to
  rephrase the right side of the proposition as follows: \textit{$\xval(\HI,
    A') = 1$ or there exists a $\HJ$ such that $(\xval(\HJ, A') = 1$ and $\HI
    = \total(\HJ)))$}. Let $D_1, D_2$ be formulas of
  forms~(\ref{eq-dnf-ht-input}) and~(\ref{eq-dnf-ht-output}), respectively, of
  Def.~\ref{def-nhtohtd}, for $S = \VocAll$. The proposition follows since
  $\xval(\HI, D_2) = 1$ iff $\xval(\HI, D_1) = 1$ or there exists a $\HJ$ such
  that $(\xval(\HJ, D_1) = 1$ and $\HI = \total(\HJ))$, which can be read-off
  from the following explications.
  \[
  \begin{array}{rcl}
  \xval(\HI, D_1) = 1 &
  \text{ iff } & \xdirect{\HI}{p_i} = 1 \text{, for all } i \in \{1,\ldots,k\},\\
  && \xdirect{\HI}{q_i} = 0 \text{, for all } i \in
    \{1,\ldots,l\},
    \text{ and}\\
    && \xdirect{\HI}{r_i} = 0.5 \text{, for all } i \in \{1,\ldots,m\}.\\
  \end{array}
  \]

  \[
    \begin{array}{rcl}
  \xval(\HI, D_2) = 1 & \text{ iff } & \xval(\HI, D_1) = 1 \text{ or}\\
  && (\xdirect{\HI}{p_i} =  1 \text{, for all } i \in
  \{1,\ldots,k\},\\
  && \;\xdirect{\HI}{q_i} = 0 \text{, for all } i \in
  \{1,\ldots,l\},\\
  && \; \xdirect{\HI}{r_i} = 1 \text{, for all } i \in
     \{1,\ldots,m\}, \text{ and}\\
    && \; \xdirect{\HI}{s_i} \in \{0, 1\} \text{, for all } i \in
     \{1,\ldots,n\}).\\  
    \end{array}
    \]
\qed
\end{proof}

On the basis of Proposition~\ref{prop-dnf-ht-lemma}, it can be shown that
$\NHtoHTD_S(A)$ is the strongest HT that is 1-entailed by $A$.

\begin{prop}%
  \label{prop-dnf-ht-weakest}
  If $A$ is SEMNHNNF, $S \supseteq \voc(A)$ is finite, $C$ is HT and $A \entailsone C$,
  then $\NHtoHTD_S(A) \entails C$.
\end{prop}

\begin{proof}
  Assume the following.

  \prlReset{prdnfht}%
  \smallskip

  \noindent  
  \begin{tabular}{R{2em}@{\hspace{0.5em}}L{22em}l}
   \prl{pda0} & $C$ is HT & assumption\\
   \prl{pda1} & $A \entailsone C$. & assumption\\
   \prl{pda2} & $\xval(\HI, \NHtoHTD_S(A)) = 1$. & assumption\\
   \prl{pda3} & $\xval(\HI, C) \neq 1$. & assumption\\
  \end{tabular} 

  \smallskip
  We derive a contradiction, which proves $\NHtoHTD_S(A) \entails_1 C$.
  \smallskip

  \noindent
  \begin{tabular}{R{2em}@{\hspace{0.5em}}L{22em}l}  
    \prl{pda4} & $\xval(\HI, A) \neq 1$ & by \pref{pda3}, \pref{pda1}\\
   \prl{pda5} & Exists $\HJ$ s.th. $\xval(\HJ, A) = 1$ and $\HI =
    \total(\HJ)$. &  by \pref{pda4}, \pref{pda2}, Prop.~\ref{prop-dnf-ht-lemma}\\
   \prl{pda6} & Exists $\HJ$ s.th. $\xval(\HJ, C) = 1$ and $\HI =
    \total(\HJ)$. & by \pref{pda5} and \pref{pda1}\\
   \prl{pda7} & Exists $\HJ$ s.th. $\xval(\HJ, C) = 1$ and
    $\xval(\total(\HJ)) \neq 1$. & by \pref{pda6} and \pref{pda3}\\
   \prl{pda8} & Contradiction. & by \pref{pda7}, \pref{pda0}, Prop.~\ref{prop-totalclosed-ht}
  \end{tabular}

  \smallskip
  Since $\NHtoHTD_S(A), C$ are HT, by Prop.~\ref{prop-deduction-ht-ht} from
  $\NHtoHTD_S(A) \entails_1 C$ it follows that $\NHtoHTD_S(A) \entails C$.
  \qed
\end{proof}

We are now ready to link the semantic specification of the \ystrongest
with the construction as $\NHtoHTD$.

\begin{thm}[$\NHtoHTD$ Constructs the \Ystrongest]
  \label{thm-dnf-main}
  If $A$ is NHNNF, and $S \supseteq \voc(A)$ is finite, then $\NHtoHTD_S(A)$
  is the \ystrongestv{S} for~$A$.
\end{thm}

\begin{proof}
  From the construction of $\NHtoHTD_S(A)$ it is clear that $\NHtoHTD_S(A)$ is
  HT. We have to verify the three items of the definition of \ystrongest,
  Def.~\ref{def-ystrongest}. Item~\ref{item-ystrongest-ab}, $A \entailsone
  \NHtoHTD_S(A)$, and item~\ref{item-ystrongest-voc}, $\voc(\NHtoHTD_S(A))
  \subseteq S$, are easy to see from the construction of $\NHtoHTD_S(A)$.
  Item~\ref{item-ystrongest-ac}, i.e., \name{if $C$ is HT and $A \entailsone
    C$, then $\NHtoHTD_S(A) \entails C$}, is stated as
  Prop.~\ref{prop-dnf-ht-weakest}.
\end{proof}

The theorem implies the following congruence property of $\NHtoHTD$.

\begin{prop}
  \label{prop-nhtohtd-semanticity}
  If $A,B$ are NHNNF such that $A \equiv_1 B$ and $S \supseteq \voc(A) \cup
  \voc(B)$ is finite, then $\NHtoHTD_S(A) \equiv \NHtoHTD_S(B)$.
\end{prop}

\begin{proof}
  Given $A \equiv_1 B$ it holds that $A \entails_1 B$. By
  Theorem~\ref{thm-dnf-main} applied to $B$, with item~\ref{item-ystrongest-ab} of
  Def.~\ref{def-ystrongest} we can conclude $A \entails_1 \NHtoHTD_S(B)$. By
  Theorem~\ref{thm-dnf-main}, now applied to $A$, item~\ref{item-ystrongest-ac} of
  Def.~\ref{def-ystrongest} gives $\NHtoHTD_S(A) \entails \NHtoHTD_S(B)$. The same
  arguments apply if $A,B$ are switched, so that we can conclude
  $\NHtoHTD_S(A) \equiv \NHtoHTD_S(B)$. \qed
\end{proof}

On the basis of Proposition~\ref{prop-dnf-ht-lemma}, we can prove that for a
SEMNHNNF the total-closed property implies that it is a SEMHT.

\begin{prop}
  \label{prop-nh-total-ht-appendix}
  If $A$ is SEMNHNNF and total-closed, then $A$ is SEMHT.
\end{prop}

\Tpagebreak
\begin{proof}%
  If $A$ is SEMNHNNF and total-closed, then the equivalence stated in
  Prop.~\ref{prop-dnf-ht-lemma} boils down to $\NHtoHTD_\VocAll(A) \equiv_1
  A$, if $\Sigma$ is finite. Hence, independently from $\Sigma$ it holds that
  $\NHtoHTD_{\voc(A)}(A) \equiv_1 A$. Since $\NHtoHTD_{\voc(A)}(A)$ is HT, by
  Prop.~\ref{prop-topdownclosed-ht} it is both total-closed and down-closed.
  By Prop.~\ref{prop-downclosed-nh} $A$ is down-closed and by assumption
  total-closed. Hence, with Prop.~\ref{prop-deduction-determinacy} it follows
  that $\NHtoHTD_{\voc(A)}(A) \equiv A$, which implies the theorem, since
  $\NHtoHTD_{\voc(A)}(A)$ is HT. \qed
\end{proof}

Similarly, it can be shown that $\NHtoHTD$ is for HT formulas a fixpoint.

\begin{prop}
  \label{prop-dnf-ht-on-ht}
  If $A$ is SEMHT, then $\NHtoHTD_{\voc(A)}(A) \equiv A$.
\end{prop}

\begin{proof}%
  Since $A$ is SEMHT it is SEMNHNNF (by Prop.~\ref{prop-semht-semnhnnf}) and
  total-closed (by Prop.~\ref{prop-totalclosed-ht}). By reasoning as in the
  proof of Prop.~\ref{prop-nh-total-ht-appendix} it follows that
  $\NHtoHTD_{\voc(A)}(A) \equiv A$.
  \qed
\end{proof}

The following examples illustrate the $\NHtoHTD$ transformation and highlight
several subtleties.

\begin{examp}[From NHNNF to HT by Weakening]
  \subexamp{examp-dht-1} Let \[A = \lnot \fp\land \fq\land \lnot \lnot
  \fr\land \nh(\fr)\land \lnot \lnot \fs\land \nh(\fs).\]
  Then \[\NHtoHTD_{\voc(A)}(A) =\lnot \fp \land \fq\land \lnot \lnot \fr\land
  (\fs\imp \fr)\land (\fr\imp \fs).\] The following table shows the values of
  $A$ and $\NHtoHTD_{\voc(A)}(A)$, with a row for each interpretation where
  one of these values is greater than 0.
  \[
  \begin{array}{r@{\hspace{1em}}cccc@{\hspace{1em}}cc}
    & \fp & \fq & \fr & \fs & A & \NHtoHTD_{\voc(A)}(A)\\\midrule
 1. & 0 & 1 & 1 & 1 & 0 & 1\\
 2. & 0 & 1 & 1 & 0.5 & 0 & 0.5\\
 3. & 0 & 1 & 0.5 & 1 & 0 & 0.5\\
 4. & 0 & 1 & 0.5 & 0.5 & 1 & 1\\
 5. & 0 & 0.5 & 1 & 1 & 0 & 0.5\\
 6. & 0 & 0.5 & 1 & 0.5 & 0 & 0.5\\
 7. & 0 & 0.5 & 0.5 & 1 & 0 & 0.5\\
 8. & 0 & 0.5 & 0.5 & 0.5 & 0.5 & 0.5\\
  \end{array}
  \]

  \smallskip
  \subexamp{examp-dht-2} In this example, the result of $\NHtoHTD$ is strictly
  stronger than the given formula due to deletion of a disjunctive clause with
  $\fp \land \nh(\fp)$ (step~2 in Def.~\ref{def-nhtohtd}). Let
  \[A = (\fp \land \nh(\fp)) \lor \lnot \fp.\]
  Deleting the disjunctive clause $\fp \land \nh(\fp)$ gives $A' = \lnot
  \fp$. It holds that $A' \equiv_1 A$, and $\NHtoHTD_{\voc(A)}(A) =
  \NHtoHTD_{\voc(A)}(A') = \lnot \fp$. The following table shows the values of
  $A$ and $\NHtoHTD_A(A)$ for all interpretations.
  \[
  \begin{array}{r@{\hspace{1em}}c@{\hspace{1em}}cc}
     & \fp & A & \NHtoHTD_A(A)\\\midrule
   1. & 1 & 0 & 0\\
   2. & 0.5 & 0.5 & 0\\
   3. & 0 & 1 & 1\\
  \end{array}
  \]

  \smallskip
  \subexamp{examp-dht-3} This example illustrates the effect of
  $\NHtoHTD_S(A)$ for an $S$ that is a strict superset of $\voc(A)$. Let
  \[A = \lnot \lnot\fp \land \nh(\fp).\]
  Then \[\NHtoHTD_{\{\fp\}} = \lnot \lnot\fp,\] and \[\NHtoHTD_{\{\fp,\fq\}} =
  \lnot \lnot\fp \land (\fp \imp (\fq \lor \lnot\fq)).\] The following table
  shows for values of $A$, $\NHtoHTD_{\{p\}}(A)$ and $\NHtoHTD_{\{p,q\}}(A)$,
  with a row for each interpretation where one of these values is greater than
  0.
  \[
  \begin{array}{r@{\hspace{1em}}cc@{\hspace{1em}}ccc}
    & \fp & \fq & A & \NHtoHTD_{\{\fp\}}(A) & \NHtoHTD_{\{\fp,\fq\}}(A)\\\midrule
   1. & 1 & 1 & 0 & 1 & 1\\
   2. & 1 & 0.5 & 0 & 1 & 0.5\\
   3. & 1 & 0 & 0 & 1 & 1\\
   4. & 0.5 & 1 & 1 & 1 & 1\\
   5. & 0.5 & 0.5 & 1 & 1 & 1\\
   6. & 0.5 & 0 & 1 & 1 & 1
  \end{array}
  \]
\end{examp}

\bigskip
A conjunctive clause of $\NHtoHTD_S(A)$ (Definition~\ref{def-nhtohtd}
(\ref{eq-dnf-ht-output})) is similar to $c_{X,Y}$ of
\citep[Definition~4]{cabalar:ferraris:propositional:2007}, constructed from the
specification of a \emph{model} of an HT formula. Since our basis are
conjunctive clauses instead of interpretations, and we do not assume the
total-closed property as given, we have to add the component for $s_1, \ldots,
s_n$. Our representation of the components for $r_1, \ldots, r_m$ is slightly
more compact than the corresponding representation for $c_{X,Y}$ (linear
versus quadratic). New here is the application of the construction to formulas
that are not SEMHT but in the more general class SEMNHNNF. We utilize that for
these the construction has the effect of, so-to-speak, adding the minimal set
of models required for being in SEMHT and apply this convert a given NHNNF
formula to the strongest HT formula that is weaker -- with respect to
1-entailment -- than the given formula.

\end{document}